\pdfoutput=1
\documentclass[11pt,a4paper]{article}
\usepackage[T1]{fontenc}
\usepackage[utf8]{inputenc}
\usepackage[british]{babel}
\usepackage{amsmath,newtxtext,newtxmath,mathrsfs}
\usepackage[scaled=0.92]{helvet}
\usepackage{microtype,graphicx,xcolor,booktabs}
\usepackage[a4paper,top=21mm,bottom=21mm,left=22mm,right=22mm,headheight=14pt,headsep=12pt,footskip=26pt]{geometry}
\usepackage[super,comma,sort&compress]{natbib}
\usepackage{fancyhdr,titlesec,needspace}
\definecolor{ink}{HTML}{1A2F3B}
\definecolor{lake}{HTML}{006F6B}
\definecolor{quiet}{HTML}{536571}
\usepackage{hyperref}
\hypersetup{colorlinks=true,linkcolor=lake,citecolor=lake,urlcolor=ink,
  bookmarksopen=true,bookmarksopenlevel=1}
\title{Heat-driven capillarity beyond phase coexistence}
\author{Bonan Xu, Huiyuan Tian and Chihyung Wen}
\date{}
\makeatletter
\newcommand{\paperauthors}{\@author}
\makeatother
\renewenvironment{abstract}{\section*{Abstract}}{\par}
\newcommand{\correspondence}{\textsuperscript{*}Correspondence to \href{mailto:chihyung.wen@polyu.edu.hk}{chihyung.wen@polyu.edu.hk}}
\hypersetup{pdftitle={Heat-driven capillarity beyond phase coexistence},pdfauthor={\paperauthors}}
\titleformat{\section}{\sffamily\color{ink}\fontsize{15}{17.2}\selectfont\bfseries}{}{0pt}{}
\titleformat{\subsection}{\sffamily\color{ink}\fontsize{11.5}{14}\selectfont\bfseries}{}{0pt}{}
\titlespacing*{\section}{0pt}{0pt}{7pt}
\titlespacing*{\subsection}{0pt}{7pt}{2pt}
\newcommand{\textsize}{\fontsize{10.8}{13.32}\selectfont
\setlength{\abovedisplayskip}{6.1pt}\setlength{\belowdisplayskip}{6.1pt}
\setlength{\abovedisplayshortskip}{3pt}\setlength{\belowdisplayshortskip}{4pt}}
\newcommand{\storysize}{\textsize\fontsize{10.45}{12.55}\selectfont
\setlength{\parskip}{3.5pt}\setlength{\abovedisplayskip}{4.6pt}\setlength{\belowdisplayskip}{4.6pt}}
\newcommand{\dd}{\mathrm{d}}

\newcommand{\kp}{\kappa_{\mathrm{eq}}}
\newcommand{\gn}{\Gamma_{\mathrm{NL}}}
\newcommand{\gs}{\Gamma_{\mathrm{SG}}}
\newcommand{\gp}{\Gamma_{\mathrm{pl}}}
\newcommand{\gc}{\Gamma_{\mathrm{conf}}}
\newcommand{\Ctwo}{\mathscr{C}_2}
\newcommand{\bu}{\boldsymbol{u}}
\newcommand{\I}{\boldsymbol{I}}
\newcommand{\PP}{\boldsymbol{P}}
\newcommand{\CO}{CO\textsubscript{2}}
\newcommand{\mmu}{\ensuremath{\,\upmu\mathrm{m}}}
\newcommand{\mus}{\ensuremath{\,\upmu\mathrm{s}}}
\newcommand{\mNm}{\ensuremath{\,\mathrm{mN\,m^{-1}}}}
\newcommand{\gradunit}{\ensuremath{\mathrm{J\,m^5\,kg^{-2}}}}

\newcommand{\paperfigure}[2]{\par\vfill
  \noindent\makebox[\linewidth][c]{\begin{minipage}{180mm}
  \centering#1\par
  \vspace{2.45mm}
  \begin{minipage}{178mm}\parskip=0pt\color{ink}\sffamily\fontsize{9.1}{10.55}\selectfont
  #2\par\end{minipage}
  \end{minipage}}\par}
\newcommand{\bpanel}[1]{\textbf{#1},}
\DeclareMathSizes{12.8}{12.8}{9}{6}
\DeclareMathSizes{11}{11}{8}{6}
\DeclareMathSizes{10.45}{10}{7}{6}
\DeclareMathSizes{10.8}{10.8}{7.8}{6}
\DeclareMathSizes{10}{10}{7.3}{5}
\DeclareMathSizes{9.4}{9.4}{7}{5}
\DeclareMathSizes{9.1}{9.1}{7}{5}
\newcommand{\notelink}[1]{\hyperlink{note#1.1}{#1}}

\begin{document}
\textsize
\pdfbookmark[0]{Main text}{article}
\thispagestyle{plain}
{\sffamily\color{quiet}\fontsize{8.8}{11}\selectfont PREPRINT\hfill \hyperlink{supplement.0}{Supplementary information (pp.~S1--S26)}\par}
\vspace{5.5mm}
{\color{ink}\fontsize{26.5}{28.2}\selectfont\bfseries Heat-driven capillarity\\beyond phase coexistence\par}
\vspace{2.0mm}
{\fontsize{12}{15.2}\selectfont \paperauthors\textsuperscript{*}\par}
{\small Department of Aeronautical and Aviation Engineering, The Hong Kong Polytechnic University,\\
11 Yuk Choi Road, Hong Kong SAR, China.\\
\correspondence\par}
\vspace{3.1mm}
\begin{abstract}
Above its critical pressure, a pure fluid supports steep density gradients without liquid--vapour coexistence. We show that a single-phase density layer can resist stretching and drive finite relative deformation even as its tension tends to zero. In a nonlocal mean-field model, isotropic attraction gives planar layers of monotonically varying density a positive reversible tension. Steady conduction can sustain such layers in the square-gradient limit. After pressure adjustment, the initial capillary acceleration opposes small quadrupolar distortions of a spherical layer. For geometrically similar cold cores, tension falls inversely with diameter but acts for longer. The restoring and thermal diffusion times both grow as diameter squared. At equal fractions of the diffusion time, the reduced zero-gravity model predicts a size-independent change in material aspect ratio due to capillarity. In simulated water, a density contour became oblate while the initially coincident material surface remained prolate. In molecular simulations of argon at fixed temperature difference, warmer baths reduced heat flux but increased the mean integrated configurational stress anisotropy. This inverse ordering suggests comparing two carbon dioxide cores in zero-gravity simulations. At matched fractional density contrast, capillarity reversed which core was rounder. Reconstructing local density from synthetic phase measurements preserved this reversal.
\end{abstract}
\vspace{2.25mm}
{\color{lake}\hrule height .62pt}
\vspace{2.2mm}
Surface tension tends to restore a deformed liquid drop to a sphere. An elongated core of cold water in hotter water can also become rounder, even above the critical pressure where no liquid--vapour interface exists. Imagine marking the fluid particles on a density contour around the core. As heat diffuses, the contour need not follow the marked particles. Can the density gradient itself drive a restoring flow before diffusion erases it?

An elliptical cold core can become rounder without capillarity.\citep{longmire} Thermal diffusion can explain the rounding and temporarily steepen some density profiles.\citep{ly} Under a sustained temperature difference, Fruton et al. inferred stratification from density fluctuations in supercritical carbon dioxide and suggested a weak tension between layers.\citep{fruton} A density layer may resist stretching even as it spreads by diffusion.

At liquid--vapour coexistence, the reversible work per unit increase in area equals the integrated pressure anisotropy.\citep{vdw,rowlinson} Dynamic van der Waals theory includes a reversible gradient stress in heat-conducting fluids.\citep{anderson,onuki} In models of relaxing colloids, stretching work can have either sign.\citep{bier} In transcritical argon simulations, local pressure anisotropy changed sign,\citep{xu} yet the reported fit predicts a positive integral if density gradients vanish at both ends. A positive square-gradient coefficient ensures positive tension.\citep{cahn,yang} In a nonlocal mean-field model of isotropic attraction, we prove positivity for monotone planar density profiles before any gradient expansion. In the square-gradient limit, steady conduction can sustain such a profile in mechanical equilibrium.

A positive tension alone cannot tell us how far the marked particles will move. In a spherical core, pressure can balance the capillary force exactly. For geometrically similar elongated cores, tension decreases with diameter. Yet without capillarity the predicted lifetime grows as the diameter squared.\citep{longmire} Does the time for capillary restoration grow faster still?

In our reduced zero-gravity model, the two times grow in proportion. For a small quadrupolar distortion, an initial restoring acceleration survives pressure adjustment. At matched stages of diffusion, the marked fluid in larger cores can undergo the same relative deformation despite weaker tension. Our optical test requires no particle tracking. It exploits the prediction that a lower heat flux can accompany stronger resistance to stretching. In simulations, capillarity reverses which of two carbon dioxide cores is rounder at the same stage of warming.

\newgeometry{top=19mm,bottom=17mm,left=17mm,right=17mm,headheight=14pt,headsep=12pt,footskip=26pt}
\storysize
\pdfbookmark[1]{Stretching a single-phase layer}{stretching}
\section*{Stretching a single-phase layer}
At a deep-sea vent, hot fluid meets cold seawater (Fig.~1a). We isolate thermal effects in a pure fluid at rest above $p_c$ between neutral walls $H$ apart with temperature difference $\Delta T$ (Fig.~1b). We define tension as the reversible work per unit increase in area~$A$ before the profile relaxes, fixing each fluid element's volume and temperature (Supplementary Note~\notelink{13}).

To first order, a virtual stretch along one tangent lengthens the solid edges in Fig.~1b as much as it shortens the dashed ones. At number densities $n_1,n_2$, tangential pairs carry excess mean-field weight $n_1^2+n_2^2-2n_1n_2=(n_1-n_2)^2$. For an isotropic attractive force, separating tangential pairs costs more energy than normal pairs release as they approach.

Does this imbalance survive the sum over all pair orientations? Treating repulsion locally and factorising the attractive pair density, we derive the same tension from the energy variation and the Irving--Kirkwood pressure tensor\citep{ik,kb} (Methods),
\begin{equation}
 \gn=\frac{\delta W_{\rm rev}}{\delta A}
 =\int(P_N-P_T)_{\rm rev}\,\dd z
 =\iint n'(z)\mathcal M(z-z')n'(z')\,\dd z\,\dd z'.
 \label{eq:gamma}
\end{equation}
Here $z$ is normal to the layer, $P_N=P_{zz}$ and $P_T=(P_{xx}+P_{yy})/2$. For a nonzero, temperature-independent radial potential $w(r)\leq0$ with the moments specified in Methods, we show that the kernel $\mathcal M$ is non-negative and strictly positive near zero, even if $w'$ changes sign. For monotone $n$, $n'(z)n'(z')\geq0$, so $\gn>0$ unless $n$ is uniform. When $\rho=mn$ varies slowly over the interaction range, we recover the square-gradient coefficient\citep{cahn,yang} $\kappa=m^{-2}\int\mathcal M(s)\,\dd s>0$.

Equation~(\ref{eq:gamma}) takes $n(z)$ as given. We now determine it from steady conduction and force balance. At fixed mass and small $\Delta T$, we prove local existence and uniqueness near a uniform state above $p_c$ in the square-gradient model (Methods).

By Fourier's law, $T'>0$ from cold to hot. Differentiating the normal pressure balance gives $-\kappa\rho v''+(\partial_\rho p_b)v=-(\partial_T p_b)T'$ for $v=\rho'$. Positive compressibility and thermal expansion give $\partial_\rho p_b,\partial_T p_b>0$ for the bulk pressure $p_b$. Thus $v$ cannot have a non-negative interior maximum. Since $v=0$ at both walls, density decreases strictly towards the hot wall (Fig.~1c).

At rest, $P_N$ is uniform but $P_N-P_T=\kappa(\rho')^2$. From the linear density response and symmetry under exchange of wall temperatures, we obtain an analytical prediction for the tension shown by the shaded area in Fig.~1c (Methods),
\begin{equation}
 \gs=\kappa\int(\partial_z\rho)^2\,\dd z
 =\frac{\kappa}{H}\left(\frac{\partial\rho}{\partial T}\right)_{\!p,*}^{\!2}
 (\Delta T)^2\,\Phi(H/\ell_K)+O((\Delta T)^4).
 \label{eq:heatweak}
\end{equation}
The walls suppress the density gradient over a distance of order $\ell_K$, reducing the tension to a fraction $\Phi<1$ of the bulk isobaric estimate. Because the density response enters quadratically, the same $\Delta T$ can produce very different tensions.
\paperfigure{%
  \hypertarget{figure1}{}%
  \includegraphics[width=180mm]{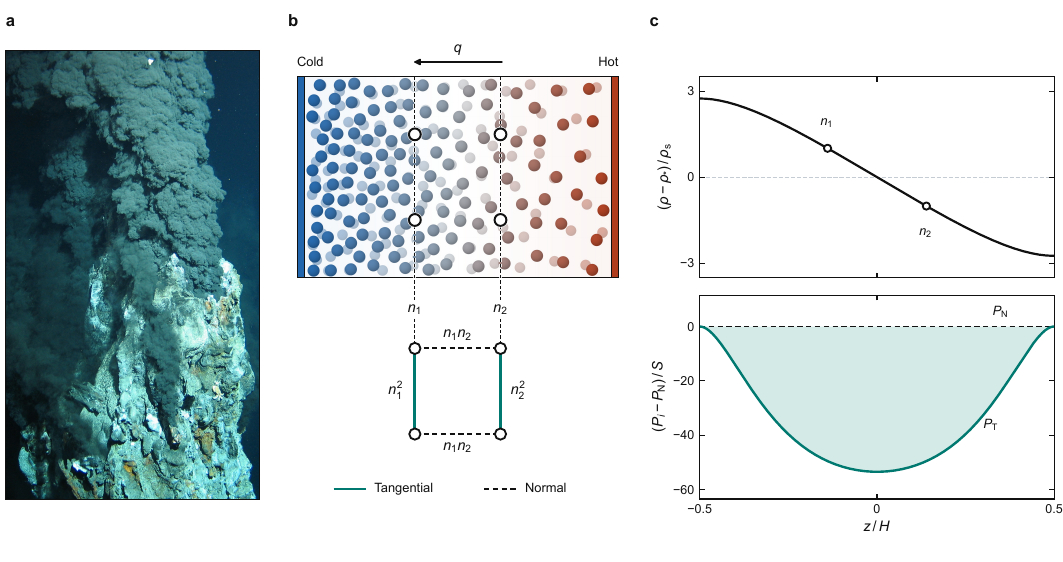}%
}{%
\textbf{Fig. 1 \textbar\enspace}\textbf{Reversible tension in a single-phase conducting layer.}
\bpanel{a} Hydrothermal vent on the Mid-Atlantic Ridge near $5^\circ$\,S (ROV KIEL 6000, cruise M78/2, station 308ROV).
\bpanel{b} Idealised pure fluid above the critical pressure ($P_*>p_{\rm c}$) between neutral walls. Colour indicates temperature and the arrow shows heat flow. The density contrast is exaggerated. Open circles mark a square spanning two planes of number densities $n_1$ and $n_2$. At equal separation, tangential pairs (solid) have greater combined mean-field weight than normal pairs (dashed).
\bpanel{c} Leading-order profiles for a square-gradient van der Waals fluid at small $\Delta T$ about $P_*/p_{\rm c}=1.10$ and $T_*/T_{\rm c}=1$. The subscript~$*$ denotes the uniform state. Circles mark the same planes as in \textbf{b}, with $\rho=mn$ and molecular mass $m$. Here $P_i$ is $P_N$ or $P_T$. The shaded area gives $\gs/(HS)\to34.02$ as $\Delta T\to0$. We use $\rho_{\rm s}=\rho_{\rm c}\Delta T/T_{\rm c}$, $S=\kappa(\rho_{\rm s}/H)^2$, $H=20\ell_0$ and $\ell_0^2=\kappa\rho_{\rm c}^2/(6p_{\rm c})$.
\par\smallskip
Photograph (\textbf{a}) \textcopyright\ GEOMAR, \href{https://medialib.geomar.de/media/bundle/14/116099}{\textit{Black Smoker} (59343)}, \href{https://creativecommons.org/licenses/by/4.0/}{CC BY 4.0}. Cropped to portrait format.%
}
\clearpage\storysize
\pdfbookmark[1]{Heat flow and the work of stretching}{heat}
\section*{Heat flow and the work of stretching}
At fixed pressure and wall spacing, raising both wall temperatures equally preserves the mean temperature gradient. Yet the heat flux can fall while the tension rises.

For a finite interval $T_a<T_b$, we neglect end layers and gradient corrections to the bulk isobar (Methods). The heat flux magnitude $J$ is uniform in steady conduction without sources. Fourier's law gives $\dd z=\lambda\,\dd T/J$, with thermal conductivity $\lambda$. Along the isobar, $\dd\rho=\rho_T\,\dd T$. Changing variables from position to temperature in the square-gradient integral of equation~(\ref{eq:heatweak}), with $\rho_T=(\partial\rho/\partial T)_p$ and constant $\kappa$, we obtain
\begin{equation}
 J=\frac{1}{H}\int_{T_a}^{T_b}\lambda\,\dd T,\qquad
 \Gamma_{\rm out}=\kappa J\int_{T_a}^{T_b}\frac{\rho_T^2}{\lambda}\,\dd T
 \equiv\frac{\kappa G}{H}.
 \label{eq:heat}
\end{equation}
Along an isobar, the temperature interval sets the force scale $\kappa G$. Varying $H$ alone preserves $\Gamma_{\rm out}/J$. If a shift lowers $J$ from $J_1$ to $J_2$, tension rises precisely when the integral of $W=\rho_T^2/\lambda$ increases by a factor exceeding $J_1/J_2$. At fixed flux, low conductivity steepens the temperature gradient, concentrating the stretching work where $|\rho_T|$ is also large. In model argon at 6.30~MPa, a 25~K shift from 120--150 to 145--175~K lowers $J$ by 53\% but increases the integral of $W$ 18.6-fold (Fig.~2a). In the warmer layer, 155--161~K spans 17\% of the thickness yet accounts for nearly half the density drop and 80\% of the work. The work remains localised with finite reservoirs (Fig.~2b).

We first tested whether the gradient coefficient $\kp$ calibrated at coexistence applies to conducting layers. In five earlier molecular dynamics (MD) simulations, we calculated $I_\rho=\int(\partial_z\rho)^2\,\dd z$ from measured density profiles and the configurational stress integral $\gc$ from the potential energy change under a virtual stretch. The fitted slope of $\gc$ against $I_\rho$ was $7.27\pm0.16$, close to $\kp=7.28$ (units of $10^{-18}\,\gradunit$, Fig.~2c). One state carried 70\% of the weight.

We next used independent thermal data and the same $\kp$ to predict $J$ and $\gc$ before simulating any of the eight conditions (Fig.~2d). In the simulations, both rose as we widened the interval about 160~K or narrowed the gap at 145--175~K.

For the 25~K shift at $H=10.7$~nm, the finite-reservoir model predicted a rise of 0.538\mNm{} in $\gc$. In seven accepted 50~ns repeats, mean $J$ fell from 179.2 to 82.3~MW\,m$^{-2}$ while mean $\gc$ rose from 0.105 to 0.434\mNm{}, an increase of 0.329\mNm{} (nominal 95\% interval, 0.014 to 0.645\mNm{}). Intervals for the total stress difference and the interior configurational difference included zero. The warmer layer's density transition was broader than predicted. With $\kp$ unchanged, the measured profiles gave an estimated rise of 0.346\mNm{} (Supplementary Note~\notelink{3}).
\paperfigure{%
  \hypertarget{figure2}{}%
  \includegraphics[width=180mm]{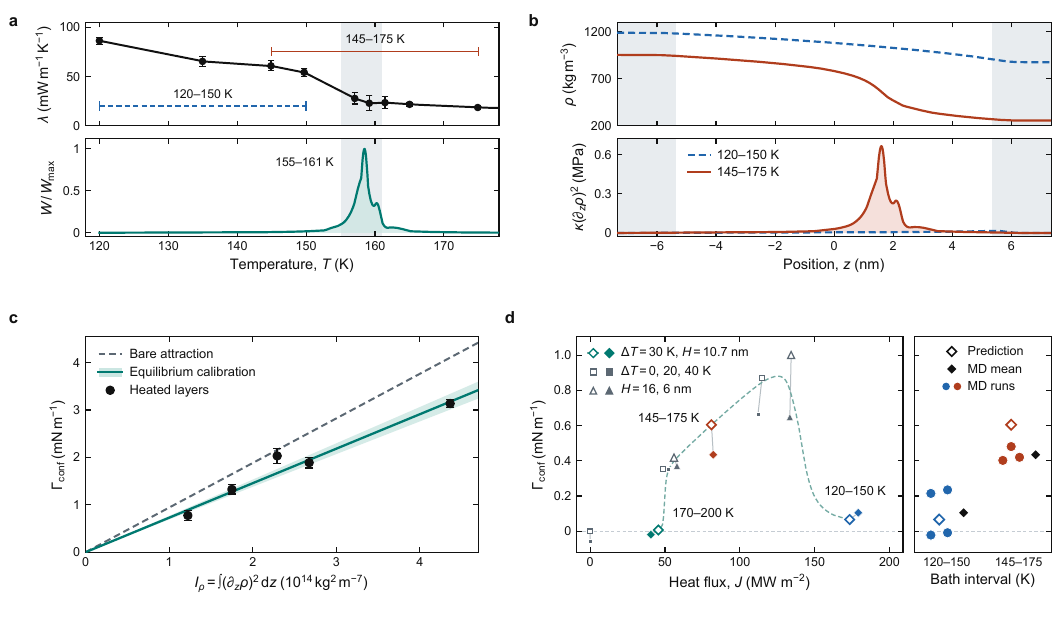}%
}{%
\textbf{Fig. 2 \textbar\enspace}\textbf{Lower heat flux and higher integrated configurational stress in model argon.}
\bpanel{a} Conductivity and normalised stress weight $W/W_{\max}$, where $W=\rho_T^2/\lambda$. Brackets indicate the bath intervals. The grey band marks 155--161~K.
\bpanel{b} Predicted profiles across a 10.7~nm gap and two half-reservoirs (grey, 2~nm each). The stress integrals over 14.7~nm are 0.066 (blue) and 0.604\mNm{} (red).
\bpanel{c} The dashed and solid lines use the bare (9.41) and coexistence (7.28) coefficients in units of $10^{-18}\,\gradunit$. The band shows one standard deviation across four temperatures. Error bars in \textbf{a} and \textbf{c} show one standard error.
\bpanel{d} Left, grey lines link eight predictions (open) to MD means (filled). The dashed curve shows the model response to shifting both baths together (diamonds). Right, circles show accepted 50~ns repeats (4 of 4 and 3 of 4). Stress integrals include the reservoirs (Supplementary Fig.~\hyperlink{figureS1}{1}).%
}
\clearpage\storysize\pdfbookmark[1]{Finite deformation as tension decreases}{deformation}
\section*{Finite deformation as tension decreases}
The planar layers in Figs.~1 and 2 resist stretching at rest. Pressure can balance the capillary force everywhere in a spherical layer. Can it still do so in an elongated core?

Elongation changes the areas of nested density surfaces and may alter their spacing. We displace each level of radius $r$ by $\epsilon a(r,t)P_2(\cos\theta)$, with $\epsilon\ll1$, $P_2(x)=(3x^2-1)/2$, $h=\partial_r\bar\rho$ and $N=\int P_2^2\,\dd\Omega=4\pi/5$. Relative to concentric spheres enclosing the same volume at each density, we obtain the second-order excess gradient energy $\epsilon^2\mathcal A_2$, with
\begin{equation}
 \mathcal A_2=\frac{N\kappa}{2}\int_0^\infty h^2
 \left[4a^2+r^2(\partial_ra)^2\right]\dd r .
 \label{eq:shape}
\end{equation}
The two terms measure the costs of extra area and uneven spacing. Even on a sphere, the density gradient is steeper at the poles if neighbouring levels lie closer there than at the equator (Supplementary Note~\notelink{2}).

For a common initial amplitude $a_i$, the spacing term vanishes and $\mathcal A_2=2N\Gamma_i a_i^2$. The tension of the same profile laid flat, $\Gamma_i=\int\kappa h_i^2\,\dd r$, thus sets the stiffness $4N\Gamma_i$ (Supplementary Note~\notelink{1}). For this elongation, absorbing a gradient term into the pressure leaves a radial capillary force pointing inwards at the poles and outwards at the equator.

\subsection*{The restoring acceleration}
Balancing this force radially would require pressure to vary with angle, creating a tangential pressure gradient. Let $[\,\cdot\,]_K$ denote the change on adding capillarity at fixed initial temperature and velocity fields. We eliminate pressure to obtain
\begin{equation}
 -\frac{[\partial_{tt}a(r,0^+)]_K}{a_i}
 =\frac{24}{r^2}\int_0^\infty\frac{\mathcal G_2(r,s)}{s^2}
            \kappa h_i^2(s)\,\dd s
 \equiv\Omega_{2,K}^2(r)>0 .
 \label{eq:kick}
\end{equation}
In the low-Mach-number limit, the added acceleration is initially divergence-free. We prove that the radial Green function $\mathcal G_2$ is positive, so the initial capillary acceleration opposes the distortion at every regular density level. Angular projections in eight water calculations agree with equation~(\ref{eq:kick}) to within 2.4\% on the finest grids (Methods).

For geometrically similar cores and layers at fixed thermal conditions, $a_i$ scales with diameter $D$ for a given fractional elongation. The tension $\Gamma_i$ falls as $D^{-1}$, leaving the generalised restoring force $-4N\Gamma_i a_i$ unchanged.

\subsection*{The time available for motion}
The effective mass of fluid set in motion on both sides grows as $D^3$ (Supplementary Note~\notelink{2}). At corresponding radii, the initial capillary acceleration falls as $D^{-3}$ and $\Omega_{2,K}^2$ as $D^{-4}$. The restoring time $\Omega_{2,K}^{-1}$ grows as $D^2$, in step with the diffusion time $t_d=D^2/\alpha_r$.\citep{longmire}
To compare capillarity with inertia and viscosity on this time scale, we use the force scale $\kappa G$ from equation~(\ref{eq:heat}) and define
\begin{equation}
 \Pi_{\rm i}=\frac{\kappa G}{\rho_r\alpha_r^2},\qquad
 \Pi_{\rm v}=\frac{\kappa G}{\mu_r\alpha_r},\qquad
 \mathrm{Oh}_c=\frac{\sqrt{\Pi_{\rm i}}}{\Pi_{\rm v}} .
 \label{eq:ratios}
\end{equation}
Subscript $r$ denotes cold reference properties. For similar initial and boundary data and fixed property profiles, $D\mapsto sD$ and $t\mapsto s^2t$ scale all three force densities by $s^{-3}$. In the reduced model without gravity, imposed flow or viscous heating, relative capillary deformation at equal $t/t_d$ is independent of $D$ even as the tension tends to zero (Methods).

In nitrogen at 4~MPa, capillarity reduced the material aspect ratio at 10\mus{} by 0.683 for a 2\mmu{} core but only 0.0024 for a 20\mmu{} core. At equal $t/D^2$ the reduction was 0.683 for 2, 20 and 200\mmu{} cores at 10\mus{}, 1~ms and 100~ms (Fig.~3c). At these times the marked tip lay about $D/4$ closer to the centre with capillarity than without it (0.50, 5.0 and 50\mmu{}, respectively). The scaled histories nearly coincide even with viscous heating (Supplementary Fig.~\hyperlink{figureS4}{4a}).

\subsection*{Motion relative to the fluid}
What would a density contour reveal about this motion? For a slightly distorted warming sphere we find
\begin{equation}
 (\partial_t+U\partial_r-U')a
 =u+\bar\alpha\left[\frac{\partial_r(r^2g^2\partial_ra)}{r^2g^2}-\frac{4a}{r^2}\right],
 \qquad g=\lambda(\bar T)\partial_r\bar T .
 \label{eq:levels}
\end{equation}
Here $U$ is the radial base velocity, $u$ its quadrupolar perturbation and $\bar\alpha$ the local thermal diffusivity. A marked particle follows the fluid, so only $u$ appears on the right for material motion. Diffusion acts directly on the contour. For a common initial distortion, the amplitudes separate linearly at first. Capillarity acts through acceleration, so its contribution to displacement initially grows as $t^2$ (Supplementary Note~\notelink{2}).

In all four tests pairing slightly elongated and flattened water cores, the contour aspect ratios exchanged order later than linear theory predicted (Methods). Even at fixed $\Pi_{\rm i}$, $\Pi_{\rm v}$ and initial dissipation-weighted viscosity, the viscosity profile can affect which linear responses change sign before the central contrast halves (Supplementary Fig.~\hyperlink{figureS6}{6} and Table~\ref{tab:triplet}).

A spherical contour can still have distorted neighbours. Their stored energy alone cannot determine whether the contour continues to flatten. That depends on fluid motion and diffusion.
\clearpage\storysize\pdfbookmark[1]{Which surface reverses?}{surfaces}
\section*{Which surface reverses?}
Return to the particles marked on the cold water core at 24.3~MPa (Fig.~3a). Initially its length was three times its width. We track the axial-to-transverse aspect ratios of the marked surface ($A_m$) and the contour at half the instantaneous central density excess ($A_{1/2}$). Each surface reverses when its ratio falls through unity.

The marked surface became rounder with or without capillarity. Yet over 600\mus{} the particle initially at the pole moved a net 4.30\mmu{} outwards without capillarity ($A_m=2.071$) and 3.12\mmu{} inwards with it ($A_m=1.148$).

With capillarity, $A_{1/2}$ fell through unity at about 335\mus{}, when $A_m\simeq1.35$. It reached a minimum of 0.874 at 576\mus{} before rising to 0.983. At 600\mus{} the long axes were perpendicular (Fig.~3b). The marked surface was prolate, yet all contours at 25--75\% of the central excess were oblate (aspect ratios 0.865--0.894). The marked surface and half-excess contour were prolate at $2\mu(T)$ and oblate at $\mu(T)/2$ (Supplementary Fig.~\hyperlink{figureS5}{5a}). Without capillarity $A_{1/2}$ stayed above 1.21 (Fig.~3d).

Reversal is visible without choosing a contour. At each radius the initial density on the axis equalled or exceeded its equatorial value. Pure isotropic conduction preserves this ordering under the stated symmetries (Methods). Both flow simulations include thermal expansion. At 600\mus{} and 10\mmu{} from the centre, the axial minus transverse density difference normalised by the initial central excess was $+0.323$ without capillarity and $-0.171$ with it.

Size invariance leaves open how strongly different fluids respond. We compared cores when their central density excess halved. Capillarity delayed this point in water from 723 to 801\mus{} (Supplementary Fig.~\hyperlink{figureS5}{5c}). Across nine reference pairs, the reduction in $A_m$ rose with $\Pi_{\rm v}$ from 0.025 in \CO{} at 15~MPa to 0.862 in water at 24.3~MPa (Fig.~3e). When each control reached half contrast, the reduction was 90--99\% as large (Supplementary Table~\ref{tab:fluids}).

Can we detect capillary motion from density contours without tracking the marked particles?
\paperfigure{%
  \hypertarget{figure3}{}%
  \includegraphics[width=180mm]{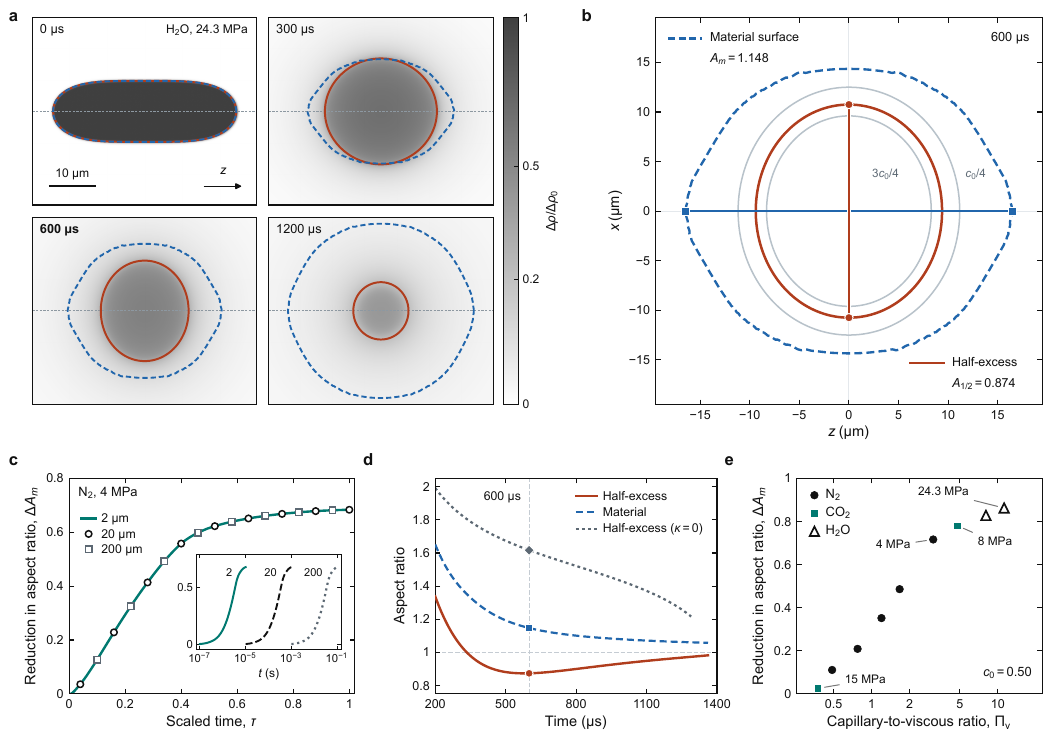}%
}{%
\textbf{Fig. 3 \textbar\enspace}\textbf{Capillary deformation across scales and reversal of a density contour.}
\bpanel{a} A 513~K water core warms in 850~K water at 24.3~MPa. Its initial equivalent diameter is 20\mmu{} and its initial axial-to-transverse aspect ratio is 3. All frames share one spatial scale. Grey levels encode the normalised density excess $c=\Delta\rho/\Delta\rho_0$ with exponent 0.7, where $\Delta\rho$ is the excess over ambient density and $\Delta\rho_0$ its initial central value. The solid line marks $c=c_0(t)/2$, where $c_0(t)$ is the current central value of $c$. The dashed line follows the fluid particles initially on this contour.
\bpanel{b} At 600\mus{}, squares mark the axial span of the material surface and circles the transverse span of the half-excess contour. Thin grey contours mark $c_0/4$ and $3c_0/4$.
\bpanel{c} In separate nitrogen simulations at 4~MPa, the reduction in material aspect ratio due to capillarity, $\Delta A_m=A_{m,0}-A_{m,K}$, is nearly independent of diameter $D$ at fixed $\tau=(t/1\,\mathrm{ms})(20\,\upmu\mathrm{m}/D)^2$. The inset shows the same data for $0.01\leq\tau\leq1$ against physical time, with diameters in $\upmu\mathrm{m}$.
\bpanel{d} Water-core aspect ratios from 200\mus{} onwards. The dotted curve tracks the half-excess contour without capillarity. Symbols mark 600\mus{}.
\bpanel{e} For nine pairs of 20\mmu{} cores, we use the reference $\kappa$ for each fluid and sample $A_m$ as each core reaches $c_0=0.50$. Supplementary Table~\ref{tab:fluids} also reports a test with a larger $\kappa$ for \CO{} at 8~MPa.%
}
\clearpage\storysize\pdfbookmark[1]{An optical test in carbon dioxide}{optical}
\section*{An optical test in carbon dioxide}
Which of two cold \CO{} cores is rounder at the same stage of warming? In water, capillarity reshaped the marked fluid and slowed the loss of density contrast (Fig.~3). We therefore compare cores when each retains the same fraction $c_0$ of its initial central density excess.

An experiment cannot switch off capillarity. Varying the thermal path can shift heat flux and stretching work in opposite directions (Fig.~2). We compare two \CO{} paths centred on 40\,$^\circ$C. For steady layers of equal thickness, equation~(\ref{eq:heat}) predicts that the 8~MPa layer has 59\% of the heat flux but 7.1 times the tension of the 15~MPa layer. The larger $\Pi_{\rm v}$ at 8~MPa (4.76 versus 0.37) suggests a stronger material response (Fig.~3e).

At each pressure we simulated freely warming cores of identical initial shape in zero gravity, with and without square-gradient stress. For half-excess contour aspect ratios $A_8$ and $A_{15}$ at 8 and 15~MPa, we define
\begin{equation}
 \Delta A(c_0)=A_{15}(c_0)-A_8(c_0).
 \label{eq:experimental}
\end{equation}
Both contours remain prolate throughout the comparison, so the smaller ratio identifies the rounder core. At $c_0=0.60$, the 15~MPa core is rounder without capillarity ($\Delta A=-0.129$). Capillarity reduces $A_8$ by 0.939 and $A_{15}$ by only 0.014. The 8~MPa core is now rounder ($\Delta A=+0.796$).

Synthetic shadowgraphs show the stronger response at 8~MPa (Fig.~4a). We separately simulated four-step phase-shifting interferometry and recovered local density by Abel inversion under axial symmetry (Fig.~4b). This field determines when to compare the cores and which contour to trace (Fig.~4c). Side-on projection along straight rays preserves the aspect ratio of similar concentric spheroids, but nested layers can deform unequally. At a reconstructed contrast $\hat c_0=0.60$, the half-height contour of the projected phase makes the 8~MPa core appear rounder even without capillarity ($\Delta A=+0.082$, Fig.~4d). Reconstruction recovers the reversal, giving $-0.118$ without capillarity and $+0.753$ with it (Fig.~4e).
\paperfigure{%
  \hypertarget{figure4}{}%
  \includegraphics[width=180mm]{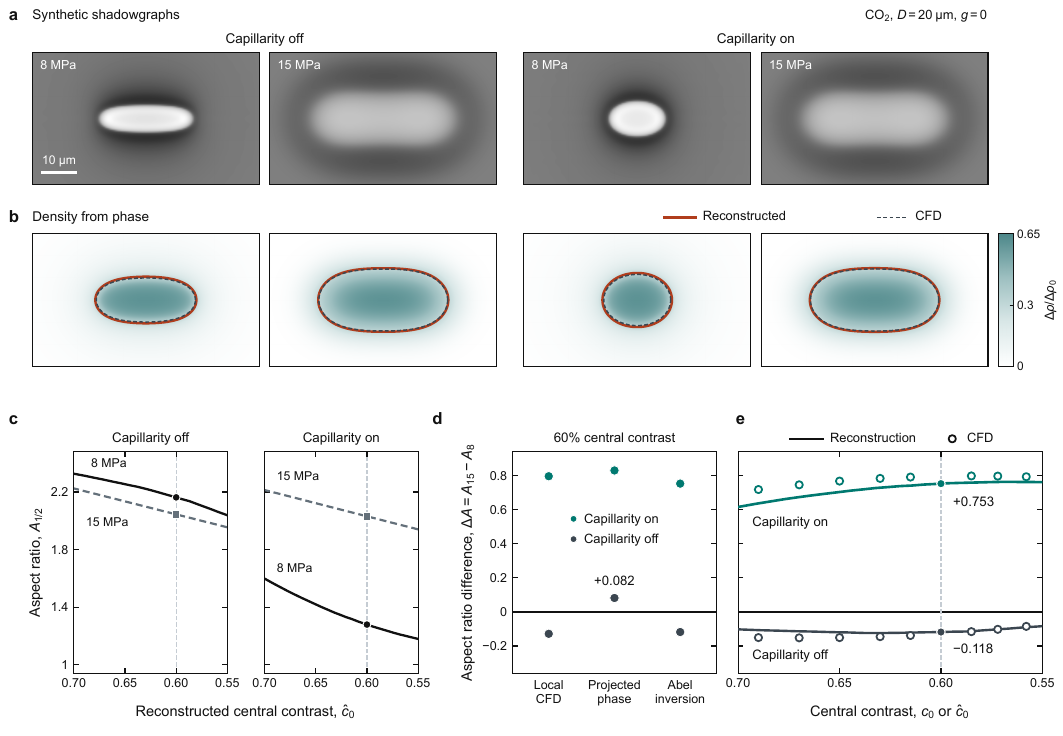}%
}{%
\textbf{Fig. 4 \textbar\enspace}\textbf{Optical reconstruction preserves the reversal of shape ordering in simulated $\mathrm{CO_2}$ cores.}
\bpanel{a} Synthetic shadowgraphs at $+10$\mmu{} defocus. The cores start with the same equivalent diameter (20\mmu{}) and aspect ratio (3) in zero gravity. The two paths span 20--60\,$^\circ$C at 8~MPa and 18--62\,$^\circ$C at 15~MPa. Panels \textbf{a} and \textbf{b} show the saved frames nearest $\hat c_0=0.60$ (from left to right, 1450, 380, 1700 and 380\mus{}) at a common spatial scale.
\bpanel{b} We reconstructed local density from separate in-focus phase measurements. The colour scale shows density excess over the hot surroundings relative to the initial cold--hot difference. Red and dashed grey lines trace the reconstructed and simulated half-excess contours at the same time.
\bpanel{c} Reconstructed aspect ratios as the cores warm. Central contrast decreases from left to right.
\bpanel{d} The local CFD comparison uses $c_0=0.60$. At $\hat c_0=0.60$ we use the same frame pairs and interpolation weights for the projected phase and the density recovered by Abel inversion. Without capillarity, only the projected phase gives $\Delta A>0$.
\bpanel{e} Solid curves compare reconstructed contours at equal $\hat c_0$. Open circles sample local CFD at equal $c_0$. Filled symbols in \textbf{c,e} mark $\hat c_0=0.60$.%
}
\restoregeometry

\clearpage\textsize\pdfbookmark[1]{What a shape measurement can decide}{measurement}
\section*{What a shape measurement can decide}
At $c_0=0.60$, the marked surface is rounder at 8~MPa in both models. Yet without capillarity the density contour is rounder at 15~MPa. Capillarity reduces the material aspect ratio by 0.810 at 8~MPa and only 0.020 at 15~MPa, bringing the two orderings into agreement. We derive a sufficient condition for reversal by bounding changes in contour shape relative to the marked surfaces. The simulated pair satisfies it throughout $0.55\leq c_0\leq0.70$ (Supplementary Note~\notelink{11}).

At $c_0=0.50$ the two control contours have nearly equal aspect ratios ($\Delta A=+0.008$). Earlier in the warming process, the reconstructed differences have opposite signs throughout $0.55\leq\hat c_0\leq0.70$. We selected this window after inspecting the histories. An experiment could specify $\hat c_0=0.60$ in advance.

Using pure \CO{} excludes composition gradients. In fuel--gas mixtures, phases can coexist above the critical pressure of the pure fuel.\citep{jofre} Spray images reveal distinct mixing regimes,\citep{crua} and equilibrium measurements establish interfacial tension in alkane--nitrogen mixtures.\citep{yang2026} An experiment must match the initial shape and relative layer thickness, measure the flow relative to each core and calibrate the refractive index against density.

Under terrestrial gravity, hydrostatic and capillary pressure scales match at diameters of 13.0\mmu{} (8~MPa) and 8.4\mmu{} (15~MPa), both below the simulated diameter of 20\mmu{}. Whether the ordering survives settling remains unresolved (Supplementary Notes~\notelink{7} and \notelink{12}).

At $\hat c_0=0.60$, an uncertainty in $\Delta A$ comparable to 0.118 could obscure the negative signal. Both signs survived separate calibration and noise tests, although experimental precision remains unknown (Supplementary Fig.~\hyperlink{figureS7}{7} and Note~\notelink{12}). A resolved negative difference would favour the model without capillarity, whereas a value near $+0.753$ would favour the capillary model. This paired test requires no particle tracking.
\vspace{10pt}\pdfbookmark[1]{From stretching resistance to fluid motion}{motion}
\section*{From stretching resistance to fluid motion}
The mechanical effect of a density gradient depends both on the work required to stretch the layer and on the time available for motion. Along the 8~MPa path in \CO{}, a steady layer has a lower heat flux yet resists stretching more strongly than at 15~MPa. The freely warming core also retains its density contrast for longer. Even without capillarity, it reaches $c_0=0.60$ in 1.62~ms at 8~MPa and 0.40~ms at 15~MPa (Supplementary Table~\ref{tab:ordering}).

Composition gradients can give miscible liquids a transient interfacial tension.\citep{truzzolillo} In two-dimensional simulations the resulting flow can round an elliptical drop.\citep{kostin} In a pure fluid, molecular attraction can make a density layer resist stretching without liquid--vapour coexistence. Heat conduction can sustain the gradient between walls held at different temperatures or gradually erase it as a cold core warms.

In our nonlocal mean-field model, isotropic attraction gives a monotone planar layer a positive tension. Neglected molecular correlations may affect its magnitude. For the measured argon profiles, the gradient coefficient calibrated at coexistence predicts the integrated configurational stress anisotropy more accurately than the coefficient derived from the bare attraction. How correlations modify the coefficient along different thermal paths remains open.

The kinetic contribution can oppose the configurational stress. In model argon at 6.22~MPa, including it reduced the integrated stress anisotropy from 1.326 to 1.100\mNm{}. Dilute-gas theory predicts a stress quadratic in the temperature gradient.\citep{kim,addenda} For geometrically similar profiles both this stress and the square-gradient stress scale as $D^{-2}$. Size alone cannot distinguish them. Changing the thermal path can alter their relative magnitudes (Supplementary Note~\notelink{8}).

A density layer can exert a restoring force even as fluid crosses its contours. In water, the particles we marked at the outset still enclose a prolate region when the half-excess contour has become oblate (Fig.~3b). In nitrogen, we compared marked surfaces at equal fractions of the diffusion time. The reduction in aspect ratio due to capillarity was nearly the same across a hundredfold range of diameters (Fig.~3c). For geometrically similar cores in the reduced zero-gravity model, doubling the diameter halves the tension but quadruples both the restoring time and the diffusion time. The relative deformation of the marked fluid can thus remain finite even as the tension tends to zero.

\clearpage\textsize\pdfbookmark[0]{Methods}{methods}
\section*{Methods}
\subsection*{Work of stretching a planar layer}
An instantaneous stretch $(x,y,z)\mapsto(e^\gamma x,y,e^{-\gamma}z)$ preserves each fluid element's volume, number density $n$ and temperature $T$ (Supplementary Note~\notelink{13}). All local free-energy terms are invariant. As $A(\gamma)=Ae^\gamma$, the tension is the energy derivative at $\gamma=0$ divided by $A$.

For a smooth radial potential $w$ of finite range, each pair contributes $w'(r)(r_x^2-r_z^2)/r$ to both this derivative and the volume integral of $P_{zz}-P_{xx}$.\citep{ik} The solid edges in Fig.~1b lengthen by $r\,\dd\gamma$ as the dashed edges shorten by the same amount. The weighted derivatives sum to $rw'(r)(n_1-n_2)^2$, positive for $w'(r)>0$ and $n_1\ne n_2$. Since $P_{xx}=P_T$ by symmetry, stretching both tangents by $e^{\gamma/2}$ gives the same tension.

\subsection*{From pair weights to the sign of the work}
The squared difference in Fig.~1b also controls the work of stretching the entire layer. Let $w\leq0$ be radial, temperature independent and nonzero in $L^1(\mathbb R^3)$, with finite absolute second moment. In the mean-field energy $\mathcal F_{\rm a}=\tfrac12\int n(w*n)\,\dd^3x$, the identity $2ab=a^2+b^2-(a-b)^2$ separates an invariant local term. Removing it before integration over the infinite layer gives the excess energy per original area
\begin{equation}
 \mathcal E(\gamma)=-\tfrac14\int_{\mathbb R}\bar w(s)D_n(e^\gamma s)\,\dd s,\qquad
 D_n(s)=\int_{\mathbb R}[n(z+s)-n(z)]^2\,\dd z ,
\end{equation}
where $\bar w(s)=2\pi\int_{|s|}^\infty rw(r)\,\dd r$. The area factor $e^\gamma$ cancels the normal Jacobian $e^{-\gamma}$. A pair with normal separation $s$ after stretching samples planes originally $e^\gamma s$ apart. For monotone $n$, increasing this separation cannot reduce the density difference in magnitude.

Take $n$ locally absolutely continuous with $n'\in L^1\cap L^2$ and write $C(t)=\int n'(z)n'(z+t)\,\dd z$. Since $n(z+s)-n(z)=\int_0^s n'(z+t)\,\dd t$, we have $D_n(s)\leq s^2 C(0)$ and $D_n'(s)=2\int_0^s C(t)\,\dd t$. Thus $|sD_n'(s)|\leq2s^2C(0)$. The second moment justifies differentiation and interchange of the integrals, giving
\begin{equation}
 \gn=\mathcal E'(0)=-\tfrac14\int s\bar w(s)D_n'(s)\,\dd s
 =\int\mathcal M(t)C(t)\,\dd t,\qquad
 \mathcal M(t)=-\tfrac12\int_{|t|}^\infty s\bar w(s)\,\dd s .
\end{equation}
Equation~(\ref{eq:gamma}) follows without assuming $w'\geq0$. For monotone nonuniform $n$, $C\geq0$ and $C(0)=\|n'\|_2^2>0$. Also $\mathcal M\geq0$ and $\mathcal M(0)=-\tfrac{\pi}{2}\int_0^\infty r^3w(r)\,\dd r>0$. By continuity their product is positive near zero, hence $\gn>0$. The bound on $sD_n'$ extends the integrated virial by smooth approximation in both moment norms. Local stresses can differ by boundary terms.\citep{schofield} The same kernel arises in mean-field theory at equilibrium.\citep{tz,blok}

\subsection*{The square-gradient limit}
With $\widehat w(k)=\int\bar w(s)e^{-iks}\dd s$, transforming $\mathcal M'=s\bar w/2$ gives a form analogous to Bier's,\citep{bier}
\begin{equation}
 \gn=\int_{\mathbb R}\frac{\dd k}{2\pi}\,
 \frac{\widehat w'(k)}{2k}\,|\widehat{n'}(k)|^2,\qquad
 \widehat{\mathcal M}(0)=-\tfrac16\int r^2w(r)\,\dd^3r=m^2\kappa.
\end{equation}
For $M_4=\int r^4|w|\dd^3r<\infty$, $\int s^2\mathcal M(s)\dd s=M_4/30$. For $\rho=mn$ with $\rho''\in L^2$, the translation bound $\|\rho'(\cdot+s)-\rho'\|_2\leq|s|\,\|\rho''\|_2$ gives
\begin{equation}
 0\leq\gs-\gn=\frac{1}{2m^2}\int\mathcal M(s)\|\rho'(\cdot+s)-\rho'\|_2^2\,\dd s
 \leq\frac{M_4}{60m^2}\|\rho''\|_2^2 .
 \label{eq:range}
\end{equation}
The bound uses the same bare attraction and profile. For an untruncated $r^{-6}$ tail, $M_4$ diverges.

\subsection*{Stiffness of a spherical layer}
For $h=\bar\rho'$ supported in $[R_-,R_+]$ and range $r_c<2R_-$, subtracting the translation mode gives the quadrupolar stiffness per angular norm $N$ for a common displacement (Supplementary Note~\notelink{1}),
\begin{equation}
 \Ctwo=4\gp-\frac{3}{2m^2}\iint\frac{h(r)h(s)}{rs}\mathcal N(r-s)\,\dd r\,\dd s,\qquad
 \mathcal N(z)=-\frac{\pi}{2}\int_{|z|}^\infty (\xi^2-z^2)^2\xi w(\xi)\,\dd\xi .
\end{equation}
For monotone density and planar tension $\gp>0$, $0\leq\mathcal N\leq r_c^2\mathcal M$ gives $0\leq 1-\Ctwo/(4\gp)\leq3r_c^2/(8R_-^2)$. The bound depends on $r_c/R_-$ and permits thick layers. In the square-gradient limit $\Ctwo=4\gs$.

\clearpage\textsize\pdfbookmark[1]{A density layer sustained by heat conduction}{conduction}
\section*{A density layer sustained by heat conduction}
\subsection*{The stationary state at fixed mass}
Equation~(\ref{eq:gamma}) gives the tension for a prescribed density profile. To find a profile that steady conduction can sustain, we impose mechanical balance. For constant $\kappa>0$ the reversible pressure tensor is\citep{dunn,onuki}
\begin{equation}
 \PP=\left(p_b-\kappa\rho\nabla^2\rho-\tfrac12\kappa|\nabla\rho|^2\right)\I
       +\kappa\nabla\rho\otimes\nabla\rho .
 \label{eq:sgtensor}
\end{equation}
In a planar layer at rest without body forces, $P=P_N$ is constant whereas $p_b(\rho,T)$ can vary. The tensor product gives $P_N-P_T=\kappa(\rho')^2$.

Fix the mass per area $\rho_*H$ and $T(\pm H/2)=T_*\pm\Delta T/2$ on $I=[-H/2,H/2]$. With no wall energy or internal heat source, the balances for $\rho,T$ and the unknown constants $P$ and $q$ (heat flux) are
\begin{equation}
\begin{aligned}
 p_b(\rho,T)-\kappa\rho\rho''+\tfrac12\kappa(\rho')^2 &= P, &
 \rho'(\pm H/2)&=0,\\
 -\lambda(\rho,T)T' &=q, &
 \int_I\rho\,\dd z&=\rho_*H .
\end{aligned}
 \label{eq:balance}
\end{equation}

\subsection*{Local existence and the sign of the gradient}
Take $\rho_*>0$, $P_*=p_b(\rho_*,T_*)>p_c$ and $p_\rho=(\partial_\rho p_b)_*>0$. Assume $p_b$ and $\lambda$ are smooth near this state, with $\lambda>0$. Write $T=T_*+z\Delta T/H+\vartheta$. For $0<\alpha<1$, take $\rho\in C^{2,\alpha}$ with zero end slopes and $\vartheta\in C^{1,\alpha}$ with zero end values. At the uniform state the linearisation in $(\rho,P,\vartheta,q)$ acts on $(u,\delta P,\theta,\delta q)$ as
\begin{equation}
 \big((p_\rho-\kappa\rho_*\partial_z^2)u-\delta P+p_T\theta,\ \int_I u\,\dd z,\
        -\lambda_*\theta'-\delta q\big),
\end{equation}
where $p_T=(\partial_T p_b)_*$. For data $(f,M,h)\in C^{0,\alpha}\times\mathbb R\times C^{0,\alpha}$, integration fixes $\delta q=-H^{-1}\int_I h\,\dd z$ and hence $\theta$. The mass constraint gives $\delta P=[p_\rho M+\int_I(p_T\theta-f)\,\dd z]/H$. The Neumann eigenvalues $p_\rho+\kappa\rho_*(k\pi/H)^2$ are positive for $k=0,1,\ldots$. Elliptic regularity gives a bounded inverse. The implicit-function theorem then yields a locally unique smooth branch for small $|\Delta T|$, with $P>p_c$ by continuity. This argument leaves dynamical stability open.

For $\Delta T>0$, $q=-\Delta T/\int_I\lambda^{-1}\dd z<0$ and $T'>0$. Since $\rho>0$, equation~(\ref{eq:balance}) gives $\rho\in C^{3,\alpha}$. Differentiating cancels the $\rho'\rho''$ terms, so $v=\rho'$ satisfies
\begin{equation}
 -\kappa\rho v''+(\partial_\rho p_b)v=-(\partial_Tp_b)T',\qquad v(\pm H/2)=0 .
 \label{eq:sign}
\end{equation}
For any smooth solution with $\rho,\partial_\rho p_b,\partial_Tp_b>0$ throughout, a non-negative interior maximum of $v$ contradicts equation~(\ref{eq:sign}). Hence $\rho'<0$ in the interior and $\gs>0$. Extending the profile by constants beyond the walls gives $\gn>0$ by equation~(\ref{eq:gamma}).

\subsection*{Weak heating and the effect of the walls}
Exchanging the wall temperatures reflects the locally unique solution. Thus $P$ and $\gs$ are even in $\Delta T$ and $q$ is odd. The base temperature is uniform, so $q=-\lambda_*\Delta T/H+O(\Delta T^3)$ and $T-T_*=z\Delta T/H+O(\Delta T^2)$. With $\rho_T=(\partial\rho/\partial T)_{p_b,*}=-p_T/p_\rho$ and $\ell_K=(\kappa\rho_*/p_\rho)^{1/2}$, the first-order density response is
\begin{equation}
 \rho-\rho_*=\rho_T\frac{\Delta T}{H}
 \left[z-\ell_K\frac{\sinh(z/\ell_K)}{\cosh(H/2\ell_K)}\right]+O(\Delta T^2).
\end{equation}
The second term enforces zero wall slopes. Reflection cancels the cubic term in $\int_I(\rho')^2\dd z$, giving
\begin{equation}
 \gs[I]=\frac{\kappa\rho_T^2\Delta T^2}{H}\Phi(H/\ell_K)+O(\Delta T^4),
 \qquad \Phi(x)=1-\frac{3}{x}\tanh\frac{x}{2}
                    +\frac12\operatorname{sech}^2\frac{x}{2}.
 \label{eq:phi}
\end{equation}
For $x=H/\ell_K$, $\Phi(x)$ is the spatial mean of $[1-\cosh(z/\ell_K)/\cosh(x/2)]^2$, so $0<\Phi(x)<1$. For the van der Waals fluid in Fig.~1c, $p_b/p_c=8d(T/T_c)/(3-d)-3d^2$ with $d=\rho/\rho_c$. At $H=20\ell_0$ we obtain $d_*=1.37812$, $x=6.43141$, $\Phi=0.53825$ and $(T_c\rho_T/\rho_c)^2\Phi=34.02$.

Equation~(\ref{eq:heatweak}) describes weak heating at fixed $H$. Equation~(\ref{eq:heat}) allows finite $\Delta T$ but neglects end layers and gradient pressure. The two estimates agree to leading order for weak heating with $H\gg\ell_K$. A steep gradient can invalidate the isobaric approximation even in a wide cell.

\clearpage\textsize\pdfbookmark[1]{Molecular tests of stretching work in argon}{argon}
\section*{Molecular tests of stretching work in argon}
At fixed pressure, gap and bath temperatures, doubling $\lambda$ throughout doubles $J$ in equation~(\ref{eq:heat}) but leaves $\rho(z)$ and $\Gamma_{\rm out}$ unchanged. Raising both bath temperatures can instead concentrate the density drop (Fig.~2a,b). Figure~2c tests the coexistence coefficient on measured density profiles. Figure~2d uses the same coefficient to predict the stress from independent thermal data.

\subsection*{What a virtual stretch measures}
Each heated periodic cell contains two layers of area $A$. We scaled both tangential lengths by $\sqrt{1\pm e}$ and the normal length by $(1\pm e)^{-1}$, with $e=10^{-4}$. The full potential energies $U(\pm e)$ give the configurational stress integral $\gc\simeq\langle U(+e)-U(-e)\rangle/(4eA)$ per layer. We evaluated the kinetic contribution separately.

The Irving--Kirkwood (IK) convention distributes each pair virial along the line of centres, whereas IK1 splits it equally between endpoints. The symmetrised Harasima convention (H) uses IK for normal and IK1 for tangential stress.\citep{schofield,varnik} All three give the same full integral when pairs crossing periodic boundaries are included. For the factorised attraction, the second-order expressions differ from the square-gradient form (SG) only by a total derivative,
\begin{equation}
 \Delta P_\alpha^{(2)}
 =\kappa(\rho')^2-\eta_\alpha\kappa(\rho\rho')',
 \qquad
 (\eta_{\rm IK},\eta_{\rm IK1},\eta_{\rm H},\eta_{\rm SG})
 =\left(\tfrac23,1,\tfrac12,0\right).
 \label{eq:local}
\end{equation}
The boundary term $-\eta_\alpha\kappa[\rho\rho']_a^b$ vanishes over a period but can survive on a subinterval. Thus IK1 gives $-\kappa\rho\rho''$, which can change sign locally\citep{xu} and still integrate to a positive value.

\subsection*{Calibration at coexistence}
For Lennard--Jones argon ($\sigma=0.3405$~nm, $\varepsilon/k_{\rm B}=119.8$~K), we multiplied the potential by $1-10x^3+15x^4-6x^5$ between $3.6\sigma$ and $4\sigma$, with $x=(r/\sigma-3.6)/0.4$, then set it to zero without a tail correction. Continuing the attraction at its minimum for shorter separations\citep{wca} gives $m^2\kappa/(\varepsilon\sigma^5)=5.47143$, or $\kappa=9.4132\times10^{-18}\,\gradunit$.

We recentred the equilibrium slabs before averaging. For all measured profiles, cubic Savitzky--Golay smoothing (nominal width 0.70~nm) and centred differences gave $I_\rho=\tfrac12\int_{\rm cell}(\rho')^2\,\dd z$. Averaging the ratios of equilibrium tension to $I_\rho$ at 95, 105, 115 and 125~K gave $\kp=7.28\times10^{-18}\,\gradunit$. Using $\kp$ in a conducting layer assumes that density gradients dominate the reversible gradient energy. Additional measurements at 132, 138 and 143~K helped constrain the critical pressure to 4.96~MPa (range 4.70--5.22~MPa).

\subsection*{Testing the coefficient on measured profiles}
We used OpenMM\citep{openmm} with a 5~fs step and sampled the energy derivative every picosecond by a variant of the test-area method.\citep{area} Two unthermostatted gaps separated hot and cold Langevin reservoirs (damping rate 1~ps$^{-1}$). Each reservoir was 4~nm wide except at 6.38~MPa in Fig.~2c (3.6~nm). For signed bath energies $Q_H,Q_C$ over time $t$, the flux per path was $(Q_H-Q_C)/(4At)$. The two paths together gave one observation.

For five earlier runs spanning 120--240~K with mean normal pressure above 5.22~MPa, Fig.~2c compares $\gc$ with $\kp I_\rho$ (solid line). A separate fit through the origin treated $I_\rho$ as fixed and weighted each mean $\gc$ by its inverse variance, estimated from ten 2.5~ns blocks per run.

\subsection*{Predicting both flux and stress from the baths}
At a target pressure of 6.30~MPa we compared 120--150 and 145--175~K across a 10.7~nm gap. Separate runs at small temperature differences gave $\lambda(T)$ and an effective length $b_e=0.579$~nm per end. Dividing the conductivity integral in equation~(\ref{eq:heat}) by $H+2b_e$ gave $J$. We inverted the integral with a cosine taper of the flux in each reservoir, then converted $T(z)$ to $\rho(z)$ along an independently measured isobar. We integrated $\kp(\rho')^2$ over the full 14.7~nm path including both half-reservoirs (Fig.~2b).

We fixed all eight predictions before the first target run. After inspecting eight initial 25~ns runs, we planned four independent 50~ns repeats per interval. The primary comparison uses only repeats passing the pressure checks (four cooler, three warmer, Fig.~2d, right). For nominal 95\% intervals on differences we summed the variances of the means and used Student's $t$ distribution with two degrees of freedom. Substituting measured profiles at fixed $\kp$ was a retrospective check (Supplementary Note~\notelink{3}).

\clearpage\textsize\pdfbookmark[1]{Restoring motion after pressure adjustment}{pressure}
\section*{Restoring motion after pressure adjustment}
\subsection*{The reduced equations}
Pressure can balance the radial capillary force in a sphere. After acoustic adjustment we use a low-Mach-number model at fixed far-field pressure. For $\delta\gg\ell_K$ we neglect the $O(\ell_K^2/\delta^2)$ relative density correction from gradient pressure. Along the isobar set $\psi(T)=\int_{T_C}^T\lambda(s)\,\dd s$, $\alpha=\lambda/(\rho c_p)$, $\beta=-(\partial_T\ln\rho)_p$ and $B=\beta/(\rho c_p)$. With $D_t=\partial_t+\bu\cdot\nabla$, neglecting gravity and viscous heating gives
\begin{align}
 D_t\psi&=\alpha\nabla^2\psi,\qquad \nabla\cdot\bu=B\nabla^2\psi,\\
 \rho D_t\bu&=-\nabla\pi+\nabla\cdot\boldsymbol\tau-\kappa(\nabla^2\rho)\nabla\rho .\label{eq:momentum}
\end{align}
Here $\boldsymbol\tau=\mu[\nabla\bu+(\nabla\bu)^{\mathsf T}-2(\nabla\cdot\bu)\I/3]$. For constant $\kappa>0$ we absorb $\nabla(\kappa\rho\nabla^2\rho)$ from $-\nabla\cdot\PP_K$ into $\pi$. For geometrically similar initial and boundary data, scaling $\boldsymbol x,t,\bu,\pi$ by $s,s^2,s^{-1},s^{-2}$ preserves the balances at corresponding temperatures, with force densities scaling as $s^{-3}$.

\subsection*{A quadrupolar perturbation}
For radial flow $U$ set $D_0=\partial_t+U\partial_r$, $\Delta_\ell=\partial_{rr}+2\partial_r/r-\ell(\ell+1)/r^2$ and $F=\Delta_0\bar\psi$. Then $D_0\bar\psi=\bar\alpha F$ and $(r^2U)'=r^2\bar B F$. Write $Y=P_2(\cos\theta)$, $g=\bar\psi'$ and $h=\bar\rho'$. Perturb $\psi$ by $-\epsilon yY$ and velocity by $\epsilon(uY\boldsymbol e_r+v\nabla_\Omega Y)$. The density change is $\epsilon q_2Y$ with $q_2=-\bar\rho_\psi y$. Subscripts $\psi$ denote isobaric derivatives. Then
\begin{align}
 D_0y&=\bar\alpha\Delta_2y+\bar\alpha_\psi F y+gu,\\
 u'+2u/r-6v/r&=-\bar B\Delta_2y-\bar B_\psi F y,\\
 \bar\rho(D_0u+U'u)+q_2 D_0U&=-p_2'+V_r+F_{2,K},\\
 \bar\rho(D_0v+Uv/r)&=-p_2/r+V_t .
\end{align}
The viscous terms $V_r,V_t$ include the viscosity perturbation $-\mu_\psi yY$. Absorbing $\kappa(\Delta_0\bar\rho)q_2$ into the pressure amplitude $p_2$ leaves the radial capillary term $F_{2,K}=-\kappa[h\Delta_2q_2-(\Delta_0\bar\rho)'q_2]$.

\subsection*{From the planar tension to the initial acceleration}
For the proof, take a smooth positive initial density, constant near the centre and at large radii, with $h_i=\bar\rho_i'\not\equiv0$. A common displacement $a_i$ gives $q_2=-h_i a_i$. Since $\Delta_2 h_i=(\Delta_0\bar\rho_i)'-4h_i/r^2$, we obtain $F_{2,K}=-4\kappa h_i^2a_i/r^2$. Its generalised force is $N\int_0^\infty r^2F_{2,K}\,\dd r=-4N\Gamma_i a_i=-\partial_{a_i}\mathcal A_2$, in agreement with equation~(\ref{eq:shape}).

With identical initial temperature and velocity fields, the heat equation gives $[\partial_t\psi]_K=0$. Differentiating the divergence constraint then gives $\nabla\cdot[\partial_t\bu]_K=0$ for the added acceleration, even in an expanding fluid. Thus $W=r^2[\partial_tu]_K$ satisfies $W'=6r[\partial_tv]_K$. Tangential momentum gives $[p_2]_K=-\bar\rho_iW'/6$, so radial momentum reduces to
\begin{equation}
 \mathcal P_2 W=-(\bar\rho_iW')'+6\bar\rho_i W/r^2=6F_{2,K}(r,0).
\end{equation}
With $W=O(r^3)$ at the centre and $W=O(r^{-2})$ at infinity, the Green function satisfying $\mathcal P_2^{(r)}\mathcal G_2(r,s)=\delta_{\rm D}(r-s)$ is positive for $r,s>0$ by the maximum principle. Hence $W/a_i<0$ for $a_i\ne0$. At regular levels $a=y/g$. As $[y]_K=[\partial_t y]_K=0$ initially, differentiating the linearised heat equation gives $[\partial_{tt}a]_K=W/r^2$, proving equation~(\ref{eq:kick}) (Supplementary Note~\notelink{2}).

\subsection*{Following a density level and the fluid}
The initial sign alone cannot predict reversal. Diffusion can move a density level relative to the fluid (equation~(\ref{eq:levels}), Fig.~3a,b,d). We represented the initial transition by $\bar\rho_i=\rho_H+(\rho_C-\rho_H)\mathrm{erfc}[\sqrt{\pi}(r-R_0)/\delta]/2$ with cold and hot densities $\rho_C,\rho_H$. At half excess, $\bar\rho(R_f)-\rho_H=[\bar\rho(0)-\rho_H]/2$. The marked surface obeys $\dot R_m=U(R_m)$ and $\dot b_m=U'(R_m)b_m+u(R_m)$. Their linear aspect-ratio responses are $3a(R_f,t)/(2R_f)$ and $3b_m/(2R_m)$.

We set $b_m(0)=a_i=R_0$ and projected zero velocity onto the thermal expansion constraint. The staggered radial grid extended to $6R_0$ with 1,536 intervals per $R_0$ near the layer. We required regularity at the centre. At the outer boundary we fixed the temperature and set the pressure perturbation to zero. We advanced the radial base state and its linear perturbations by backward Euler for the first step and variable-step second-order backward differentiation thereafter (maximum step $0.2$\mus{}). At 512 intervals per $R_0$ we varied the step size and outer radius separately.

\clearpage\textsize\pdfbookmark[1]{Testing the shape response}{testing}
\section*{Testing the shape response}
\subsection*{Axisymmetric flow calculations}
To measure how a density contour moves relative to the fluid, we tracked the particles initially on it. In otherwise identical controls we set $\kappa=0$, so thermal expansion could still drive flow.

We fixed $\kappa$ independently of the shape histories (Supplementary Note~\notelink{5}). For nitrogen we rounded Benilov's estimate\citep{benilov} to two significant figures. For water and \CO{} we combined the Peng--Robinson free energy\citep{pr} with subcritical surface tensions from CoolProp\citep{bell} using the correlations of Mulero et al.\citep{mulero} For the dynamics we tabulated thermodynamic and transport properties of water\citep{iapws,wlam,wmu} and \CO{}\citep{span,huber,cmu} along isobars in CoolProp 8.1.0.

The staggered grid was uniform across the core and stretched outwards. We stored temperature and pressure at cell centres and normal velocities at cell faces. We used centred differences for advection. At each interior face we divided the temperature drop by the sum of the two half-cell thermal resistances. Before discretising equation~(\ref{eq:momentum}), we shifted the pressure to $\pi+\tfrac12\kappa|\nabla\rho|^2$ and added $\kappa(|\nabla\rho|^2\I-\nabla\rho\otimes\nabla\rho)$ to the viscous stress. We used fourth-order centred differences for density gradients in the uniform interior.

We treated the constant-coefficient part of diffusion implicitly by directional factorisation. After the first step we extrapolated the explicit residual using the two-step Adams--Bashforth formula for variable steps. A pressure projection with the updated density enforced $\nabla\cdot\bu=\beta D_tT$ (Supplementary Note~\notelink{4}).

\subsection*{The response to opposite distortions}
With identical initial fields, the acceleration increment due to capillarity is divergence-free at $t=0^+$. For water at 24.3~MPa (513~K core, 850~K surroundings), we computed the $P_2$ coefficient $a_2(\epsilon)$ of the projected radial acceleration increment on the perturbed surface. In eight cases we compared $[a_2(-\epsilon)-a_2(+\epsilon)]/(2\epsilon R_0)$ at $\epsilon=0.005$ with $\Omega_{2,K}^2(R_0)$ from equation~(\ref{eq:kick}) (Supplementary Table~\ref{tab:acceleration}).

To test the predicted evolution, we paired slightly elongated and flattened cores ($R_0=10\mmu{}$, $\delta=0.5\mmu{}$, $\epsilon=0.01$). For the half-excess contour and the marked surface we formed
\begin{equation}
 Z_j(t)=\frac{A_j(+\epsilon,t)-A_j(-\epsilon,t)}{2\epsilon},
 \qquad j\in\{1/2,m\}.
 \label{eq:paired}
\end{equation}
For $A_j$ smooth in $\epsilon$, $Z_j=\partial_\epsilon A_j(0,t)+O(\epsilon^2)$. When $Z_j$ changes sign, the common ratio need not be unity.

We recorded radial predictions for the reference case, $2\mu$, $2\lambda$ and $\kappa/2$ before the nonlinear simulations. Both models omitted viscous heating. In all four cases $Z_{1/2}$ changed sign later than predicted. At $2\lambda$, neither grid resolved the predicted late sign change of $Z_m$ within the observation window (Supplementary Tables~\ref{tab:crossings} and~\ref{tab:recovery}).

\subsection*{Reversal of a single elongated core}
A single surface reverses when its axial-to-transverse aspect ratio falls through unity (Fig.~3a,b,d). The initial contour was $s^2/b^2+z^4/a^4=1$ in cylindrical coordinates, with $a=3b$, $b=(5/18)^{1/3}R_0$ and $R_0=D/2$. At signed distance $d$ (positive outwards) the fractional density excess was $\tfrac12\mathrm{erfc}(\sqrt{\pi}\,d/\delta)$ with $\delta=0.05R_0$. We used bulk densities beyond $|d|=4\delta$ and inverted the isobar to obtain temperature.

We advected 513 markers from $d=0$ using bilinear velocity interpolation and a trapezoidal predictor--corrector. Their axial and transverse spans gave $A_m$. For $A_{1/2}$ we used the intercepts at half the current central density excess. Molecular tests in argon and TIP4P/2005 water\citep{tip} used density moments (Supplementary Note~\notelink{6}).

To test orientation independently of the contour threshold, we compared axial and transverse densities at equal radii. Pure conduction preserves their initial ordering under the conditions of Supplementary Note~\notelink{10}.

\subsection*{Comparing sizes and stages of warming}
Simulations of elongated cores began from rest and included viscous heating, which breaks exact similarity. For nitrogen at 4~MPa and 100--200~K we used Peng--Robinson thermodynamics\citep{pr} and the transport correlations of Chung et al.\citep{chung} Figure~3c compares $\Delta A_m$ at equal $t/D^2$. A stress quadratic in the temperature gradient shares the capillary scaling (Supplementary Note~\notelink{8}).

We interpolated each history to its first crossing of $c_0=0.50$ (Fig.~3e). To check the effect of different warming rates, we also compared each pair at the control's crossing time (Supplementary Notes~\notelink{5} and~\notelink{9}).

\clearpage\textsize\pdfbookmark[1]{Optical test in carbon dioxide}{reconstruction}
\section*{Optical test in carbon dioxide}
\subsection*{What the images must determine}
A test of equation~(\ref{eq:experimental}) must establish when to compare the cores and which core is rounder. We used the reconstructed density for both decisions, assuming a known centre, symmetry axis and endpoint densities.

At 8 and 15~MPa we simulated the cores of Fig.~4 with and without capillarity ($D=20$\mmu{}, $\delta=0.5$\mmu{}, initial aspect ratio three). We used a $456^2$ grid at zero gravity and retained viscous heating. For imaging we converted 144 meridional temperature fields to density along the respective isobars.

\subsection*{Shadowgraphs and phase measurements}
For a side view of each axisymmetric core, we obtained the refractive index from the Lorentz--Lorenz relation
\begin{equation}
 \frac{n_{\rm opt}^2-1}{n_{\rm opt}^2+2}=\frac{A_R\rho}{M},\qquad
 A_R=6.644\,{\rm cm^3\,mol^{-1}},\quad M=44.0095\,{\rm g\,mol^{-1}}.
 \label{eq:opticalindex}
\end{equation}
We used the gas-phase value of $A_R$ reported near 633~nm by Achtermann et al.\citep{ach} and tabulated by Egan et al.\citep{egan} The relation between index and density requires independent calibration in dense \CO{}.

At a vacuum wavelength of 632.99~nm, each slice of the core acted as a phase screen relative to the hot surroundings.\citep{lim} We propagated the scalar field between slices by the angular-spectrum method, refocused at the central plane and applied a circular pupil of numerical aperture 0.45.

For Fig.~4a we propagated the field a further $+10$\mmu{} without a reference beam. For Fig.~4b we simulated four in-focus interferograms of the same instantaneous field $U$ with a unit-amplitude reference wave at phases $\theta=0,\pi/2,\pi,3\pi/2$. The pixel-averaged intensities $I_\theta=\langle|U+e^{i\theta}|^2\rangle$ give
\begin{equation}
 \langle U\rangle=\tfrac14[I_0-I_\pi+i(I_{\pi/2}-I_{3\pi/2})].
\end{equation}

\subsection*{Density reconstruction and shape comparison}
Assuming axial and equatorial symmetry, we averaged the complex field over four quadrants, unwrapped its phase towards the axis and divided by the vacuum wavenumber. After Gaussian smoothing ($\sigma=0.50$\mmu{}), we treated the optical path excess as a straight-ray projection\citep{vest} and recovered the index excess by Abel inversion in concentric annuli.\citep{dasch} Adding the ambient index and inverting equation~(\ref{eq:opticalindex}) gave $\hat\rho$ (Supplementary Note~\notelink{12}).

For initial cold and ambient densities $\rho_C,\rho_H$, we set $\hat c_0(t)=[\hat\rho(0,t)-\rho_H]/(\rho_C-\rho_H)$. We interpolated the first outward crossings of $[\hat\rho(0,t)+\rho_H]/2$ and divided the axial radius by the transverse radius to obtain $\widehat A$.

For Fig.~4a,b we chose the frames nearest $\hat c_0=0.60$. For Fig.~4c--e we interpolated $\widehat A$ linearly at the first downward crossing of each target $\hat c_0$ and formed $\widehat{\Delta A}=\widehat A_{15}-\widehat A_8$. We used the same frame pairs and weights for the half-height contour of the filtered phase (Fig.~4d).

Throughout $0.55\leq\hat c_0\leq0.70$, the sum of absolute aspect-ratio errors against local CFD at matched nominal contrast, including timing errors, was below $|\Delta A|$ in both models, preserving the sign (Supplementary Note~\notelink{12}).

\subsection*{Use of artificial intelligence}
We used GPT (OpenAI) and Gemini (Google) to help derive equations, write code, analyse data and draft the paper. B.X.\ independently checked the derivations, code and results. All authors take full responsibility.

\subsection*{Data availability}
The data underlying the figures and tables include argon trajectory statistics, shape histories and synthetic interferograms. We will provide these data on request during peer review and release them on Zenodo upon publication. The University of Brighton hosts the spray data used in Supplementary Fig.~\hyperlink{figureS3}{3b}.\citep{cruadata}

\subsection*{Code availability}
The simulation code and scripts for data analysis, optical reconstruction and plotting are available from the authors on request during peer review. We will release them with the data.

\newgeometry{top=19mm,bottom=17mm,left=18mm,right=18mm,headheight=14pt,headsep=12pt,footskip=26pt}
\fontsize{10}{12.1}\selectfont\renewcommand{\bibnumfmt}[1]{#1.}
\setlength{\bibsep}{2.6pt}
\pdfbookmark[0]{References}{refs}

\vspace{5pt}
\pdfbookmark[0]{Funding and author statements}{funding}
\section*{Funding}
We acknowledge support from The Hong Kong Polytechnic University (projects 1-BDWN and 1-WZDV).
\vspace{6pt}
\section*{Author contributions}
B.X.\ and C.W.\ conceived the study, developed the theory and wrote the manuscript. B.X.\ performed the molecular dynamics and continuum simulations and analysed the data. B.X.\ and H.T.\ discussed the results and prepared the figures together. H.T.\ also contributed to code development and edited the manuscript.
\vspace{6pt}
\section*{Competing interests}
The authors declare no competing interests.

\restoregeometry
\textsize
\setcounter{page}{1}
\renewcommand{\thepage}{S\arabic{page}}
\setcounter{equation}{0}
\renewcommand{\theequation}{S\arabic{equation}}
\renewcommand{\theHequation}{S.\arabic{equation}}
\setcounter{table}{0}
\renewcommand{\theHtable}{S.\arabic{table}}
\fancyhead[R]{\sffamily\fontsize{8.4}{10}\selectfont\hyperlink{article.0}{Back to main text}}
\pdfbookmark[0]{Supplementary information}{supplement}
\newcommand{\sitable}[2]{\refstepcounter{table}\label{tab:#1}%
  \subsection*{Supplementary Table \thetable. #2}}
\fancyhead[L]{\sffamily\fontsize{8.4}{10}\selectfont\color{quiet}Supplementary notes\enspace\textbar\enspace Heat-driven capillarity beyond phase coexistence}
{\sffamily\color{lake}\small\bfseries SUPPLEMENTARY INFORMATION\par}
{\fontsize{20}{22.8}\selectfont\bfseries\color{ink} Heat-driven capillarity beyond phase coexistence\par}
{\large \paperauthors\textsuperscript{*}\hfill{\small\correspondence}\par}
\vspace{3mm}
\storysize\pdfbookmark[1]{Note 1. Bending the layer}{note1}
\section*{Supplementary Note 1. Bending the layer}
\subsection*{The role of translation}
Here $n$ is number density, related to mass density by $\rho=mn$. In an unbounded, translation-invariant fluid, let $h=n'(r)$ be smooth and supported on $[R_-,R_+]$, $R_->0$. For a real spherical harmonic $Y_\ell$, $\ell\ge1$, use the volume-preserving flow of a field $\boldsymbol\xi$ with radial component $Y_\ell$ and tangential component $2\nabla_\Omega Y_\ell/[\ell(\ell+1)]$ across the layer. Extend the field smoothly with a radial cut-off and a tangential correction to preserve zero divergence. For a displacement amplitude $\eta$ of dimension length, define $\mathscr C_\ell=(\int Y_\ell^2\dd\Omega)^{-1}\dd^2\mathcal F/\dd\eta^2|_0$.

The first two density variations are $-hY_\ell$ and $\boldsymbol\xi\cdot\nabla(\boldsymbol\xi\cdot\nabla n)$. Integrating by parts against the radial first functional derivative $\mu(r)$, the latter contributes $-\int\mu'h r^2\dd r$ to $\mathscr C_\ell$, independently of $\ell$. The $\ell=1$ displacement translates the profile at zero cost. Subtracting this mode cancels both the first-derivative term and the local Hessian without assuming stationarity. For a fixed isotropic pair kernel, the Funk--Hecke formula gives, with $t$ the dot product of the two radial unit vectors,
\begin{equation}
 \mathscr C_\ell=2\pi\!\int\!\!\int r^2s^2h(r)h(s)
 \int_{-1}^1 [P_\ell(t)-P_1(t)]\,w\!\left(\sqrt{r^2+s^2-2rst}\right)\dd t\,\dd r\,\dd s .
\end{equation}

\subsection*{Matching separations}
Set $b^2=2rs(1-t)$, so the squared distance between the pair is $(r-s)^2+b^2$ both on the sphere and in the unrolled layer. Write
\begin{equation}
 \mathcal J[K]=\frac{\pi}{2}\int\!\!\int h(r)h(s)\int_0^\infty b^3K(r,s,b)\dd b\,\dd r\,\dd s .
\end{equation}
With $K=-w(\sqrt{(r-s)^2+b^2})$ and $K_s=K\boldsymbol{1}_{b\leq 2\sqrt{rs}}$, direct substitution gives
\begin{equation}
 \gp=\mathcal J[K],\qquad
 \frac{\Ctwo}{4}=\mathcal J[K_s]-\frac{3}{8}\mathcal J\!\left[\frac{b^2}{rs}K_s\right].
\end{equation}
For an attraction of range $r_c<2R_-$ the sphere includes every interacting pair. For monotone $n$, $w\le0$ and $\gp>0$, normalise $h(r)h(s)b^3K\,\dd r\,\dd s\,\dd b$ to unit mass. Then
\[
 1-\frac{\Ctwo}{4\gp}=\frac38\left\langle\frac{b^2}{rs}\right\rangle_{\rm pair}
 \le\frac{3r_c^2}{8R_-^2}.
\]
The bound guarantees positive stiffness for $r_c/R_-<\sqrt{8/3}$. It compares the interaction range with the inner radius and requires no thin layer. Substituting $\xi^2=(r-s)^2+b^2$ recovers $\mathcal N$ in Methods.

\subsection*{Force and energy checks}
We set $h\propto u^5(1-u)^5$ for $u=(r-R_-)/(R_+-R_-)\in[0,1]$. We combined six inner radii $(2,4,8,16,32,64)$, four widths $(0.5,1,2,4)$ and $\ell=1,2,4$ with three kernels. Length units were the step radius, $4\sigma$ for the modified Lennard--Jones attraction and four standard deviations for the Gaussian (integrated to twelve). We treated the step derivative as a distribution. Across 216 comparisons the largest absolute difference between force and energy curvatures divided by $4\gp$ was $4.263\times10^{-6}$. We checked the bound for the 48 finite-range quadrupoles. For a step with inner radius 2 and width 1, the correction was 3.8901\%, below the 9.375\% bound.

\subsection*{Where the bound ends}
For a twice differentiable isothermal functional, the negative nonlocal Hessian can depend on its environment. If the long-wavelength tilt cost equals the area work of the plane layer, write that work as $\mathcal J[K_p]$. The difference $\Ctwo/4-\gp$ then contains $\mathcal J[K_s-K_p]$ in addition to the geometric correction. Equal radial and planar profiles do not ensure equality of these kernels. The finite-range bound assumes a fixed, non-positive radial attraction. In a square-gradient model the angular contribution scales as $\ell(\ell+1)$. Subtracting translation gives $\mathscr C_\ell=(\ell-1)(\ell+2)\gs$ for a common displacement across the layer.

\clearpage\storysize\pdfbookmark[1]{Note 2. Acceleration and displacement}{note2}
\section*{Supplementary Note 2. Acceleration and displacement}
\subsection*{Motion of a temperature level}
Let $D_0=\partial_t+U\partial_r$, $g=\partial_r\bar\psi$ and $F=\Delta_0\bar\psi$. The derivative of the base heat equation is $D_0 g=\bar\alpha_\psi gF+\bar\alpha F'-U'g$. Set $y=ga$ in the linearised heat equation in the Methods. Terms proportional to $\bar\alpha_\psi$ cancel. For the quadrupole,
\begin{equation}
 (D_0-U')a=u-\bar\alpha\mathcal K_g a,\qquad
 \mathcal K_w a=-\frac{(r^2w^2a')'}{r^2w^2}+\frac{4a}{r^2}.
\end{equation}
The corresponding force after removing a pressure gradient is $F_{2,K}=-\kappa h^2\mathcal K_h a$, with $h=\partial_r\bar\rho$. These expressions apply where the level is defined. The evolution can be integrated in $y$ and velocity, avoiding division by a vanishing gradient. For uniform $a_i$ both operators yield $4a_i/r^2$. Thermal diffusion enters the level velocity immediately, whereas the force first changes the momentum.

\subsection*{Pressure elimination}
At $t=0^+$ the two solutions have identical thermal and velocity fields. The difference of their thermal time derivatives vanishes. Hence the difference of their accelerations has zero divergence. Let $U_2=[\partial_tu]_K$, $V_2=[\partial_tv]_K$, and $p$ denote the difference of pressure perturbations. The initial equations reduce to
\begin{equation}
 (r^2U_2)'=6rV_2,\qquad \bar\rho_i U_2=-p'+F_{2,K},\qquad \bar\rho_i V_2=-p/r.
\end{equation}
With $W=r^2U_2$, the last equation gives $p=-\bar\rho_iW'/6$. Substitution into the radial equation gives $\mathcal P_2 W=6F_{2,K}$. For a regular decaying test field $f$ its quadratic form is
\begin{equation}
 \int f\mathcal P_2 f\,\dd r=\int \bar\rho_i\left[(f')^2+6f^2/r^2\right]\dd r .
\end{equation}
Testing with the negative part gives a non-negative inverse. The strong maximum principle gives strict positivity for non-negative sources that are not identically zero. Apply this to $-W/a_i$ for a common $a_i\ne0$ and a non-uniform layer. Since the two initial displacements and velocities agree, $\Omega_{2,K}^2=-[\partial_{tt}a]_K/a_i=-U_2/a_i>0$. The added acceleration opposes the distortion.

\subsection*{Recovering the planar tension}
Let $\Gamma_i=\int_0^\infty\kappa(\bar\rho_i')^2\dd r$, $Y=P_2$ and $N=\int Y^2\dd\Omega$. Test with the solenoidal field $Y\boldsymbol e_r+\nabla_\Omega Y/3$ and use $6rV_2=(r^2U_2)'$. Integration by parts gives
\begin{align}
 \int_0^\infty \bar\rho_i r^2(U_2+2V_2)\dd r&=-4a_i\Gamma_i ,\\
 \int_0^\infty (2\bar\rho_i-r\bar\rho_i')r^2\Omega_{2,K}^2(r)\,\dd r&=12\Gamma_i .
\end{align}
Equivalently, test $\mathcal P_2 W=6F_{2,K}$ with $r^2$ and integrate twice by parts. Both arguments allow smooth cut-offs since $W=O(r^3)$ at the centre and $O(r^{-2})$ at infinity. A finite boundary can contribute a surface term.

\subsection*{Two limits}
For a thin spherical layer at $R$, with constant inner and outer densities $\rho_-$ and $\rho_+$, the homogeneous Green functions scale as $r^3$ inside and $r^{-2}$ outside. The jump $-[\bar\rho_i\partial_r\mathcal G_2]_{R^-}^{R^+}=1$ gives $\mathcal G_2(R,R)=R/(3\rho_-+2\rho_+)$. Concentrating the stress at $R$ gives
\begin{equation}
 \Omega^2_{2,K}(R)=\frac{24\Gamma_i}{(3\rho_-+2\rho_+)R^3}.
\end{equation}
For a diffuse layer enlarged by a factor $s$ at fixed relative thickness, $\Gamma_i$ scales as $s^{-1}$ and the Green function as $s$. The acceleration per unit displacement therefore scales as $s^{-4}$ without invoking the thin-layer approximation. The aspect ratio of a surface $R+\epsilon aP_2$ is $1+3\epsilon a/(2R)+O(\epsilon^2)$. For a half-density radius $R_i$ the early difference is $[Z_{1/2}]_K=-3a_i\Omega_{2,K}^2(R_i)t^2/(4R_i)+o(t^2)$ in the linear limit. Its sign alone does not imply a zero crossing.
\clearpage\textsize\pdfbookmark[2]{Energy of distortion}{subSupplementaryNote2continuedEnergyofdistortion}
\section*{Supplementary Note 2 continued. Energy of distortion}
\subsection*{Area work and energy}
The attraction in the Methods has force density $\boldsymbol f_{\rm a}=-n\nabla(w*n)$. Number conservation gives $\dot{\mathcal F}_{\rm a}=-\int\bu\cdot\boldsymbol f_{\rm a}\,\dd V$ for a decaying perturbation with vanishing boundary terms. In the local limit the gradient energy is $E_g[\rho]=\tfrac12\kappa\int|\nabla\rho|^2\dd V$. Under the volume-preserving planar stretch used in the Methods, $A(\gamma)=A(0)e^\gamma$ and each normal gradient is multiplied by $e^\gamma$. Hence
\begin{equation}
 E_g(\gamma)=E_g(0)e^{2\gamma},\qquad
 \left.\frac{\dd E_g}{\dd A}\right|_0=\frac{2E_g(0)}{A(0)}=\gs .
\end{equation}
The factor of two arises because the stretch also compresses the layer in the normal direction.

\subsection*{A spherical reference with the same density distribution}
For a smooth isolated core with $\rho\ge\rho_H$ and finite gradient energy, let $V(s)$ be the volume where $\rho>s$. Replace each regular level $\Sigma_s$ by a sphere enclosing $V(s)$, defining a decreasing radial rearrangement $\rho_*$. Write $S(s)$ and $S_*(s)$ for the two areas, $j=|\nabla\rho|$ and $M(s)=-V'(s)$. We assume regular nested levels in the transition and take limits at the endpoints. The coarea formula gives $M=\int_{\Sigma_s}\dd S/j$ and $E_g=(\kappa/2)\int\dd s\int_{\Sigma_s}j\,\dd S$. The reference sphere has $j_*=S_*/M$. Completing the square gives
\begin{equation}
 \mathcal A=E_g[\rho]-E_g[\rho_*]
 =\frac{\kappa}{2}\int\left[\frac{S^2-S_*^2}{M}
 +\int_{\Sigma_s}\frac{(j-S/M)^2}{j}\,\dd S\right]\dd s .
 \label{eq:excess}
\end{equation}
The first term is non-negative by the isoperimetric inequality. The second vanishes when the gradient magnitude is uniform on that level. A spherical contour with unevenly spaced neighbours can therefore carry a positive contribution. This use of spherical rearrangement follows the coarea proof of the P\'olya--Szeg\H{o} inequality (A. Burchard, \href{https://www.math.toronto.edu/almut/rearrange.pdf}{\emph{A Short Course on Rearrangement Inequalities}}, 2009, Sect.~4.2).

\subsection*{Small distortions}
At fixed enclosed volume write the radius of a level as $r+\epsilon a(r)Y+\epsilon^2 b(r,\theta,\varphi)$. For $Y=P_2$ and $N=\int Y^2\dd\Omega$, the volume constraint gives $\int b\,\dd\Omega=-Na^2/r$. Since $\int|\nabla_\Omega Y|^2\dd\Omega=6N$, expansion of the area element yields $S-S_*=2N\epsilon^2 a^2+o(\epsilon^2)$. The first variation of $j$ on that moving level, divided by its unperturbed value, is $-a'Y$. Substitution in equation~(\ref{eq:excess}) with $|\dd s|=|h|\dd r$ gives
\begin{equation}
 \mathcal A=\epsilon^2\mathcal A_2+o(\epsilon^2),\qquad
 \mathcal A_2=\frac{N\kappa}{2}\int h^2[4a^2+r^2(a')^2]\dd r,\qquad
 -\frac{1}{Nr^2}\frac{\delta\mathcal A_2}{\delta a}=F_{2,K}.
\end{equation}
The last identity follows by integration by parts. It recovers the radial force obtained directly from the stress, for fixed instantaneous $h$. Stored energy alone does not fix the direction of motion. The reference profile itself evolves as heat diffuses.

\subsection*{Crossing, recovery and a second crossing}
For a moving half-excess radius $R_f$, $Z_{1/2}=3a(R_f,t)/(2R_f)$ in the linear limit. Its derivative is
\[
 \dot Z_{1/2}=\frac{3}{2R_f}\left[\partial_ta+\dot R_f\,\partial_ra
 -\frac{\dot R_f}{R_f}a\right]_{R_f}.
\]
A negative minimum followed by an increase constitutes recovery. A second crossing requires the response to become positive again. 
\clearpage\textsize\pdfbookmark[2]{Inertia and motion}{subSupplementaryNote2continuedInertiaandmotion}
\section*{Supplementary Note 2 continued. Inertia and motion}
\subsection*{A mass for a specified velocity}
Use the initial stress weight $w_i=\kappa h_i^2/\Gamma_i$ and write $Q[b]=\int w_i b\,\dd r$. For a divergence-free test field $\boldsymbol Z[b]=bY\boldsymbol e_r+c_b\nabla_\Omega Y$ with $c_b=(r^2b)'/(6r)$, the initial capillary power at a common displacement $a_i$ is $-4N\Gamma_i a_i Q[b]$. This fixes the velocity that is conjugate to the initial restoring force. Define three bilinear forms, with $\boldsymbol E^d$ the trace-free symmetric velocity gradient,
\begin{align}
 \mathsf M(b,z)&=N\int\bar\rho r^2(bz+6c_bc_z)\dd r,\\
 \mathsf C(b,z)&=\int 2\bar\mu\,\boldsymbol E^d(\boldsymbol Z[b]):\boldsymbol E^d(\boldsymbol Z[z])\dd V,\\
 \mathsf K(b,a)&=N\kappa\int h^2[r^2b'a'+4ba]\dd r .
\end{align}
Minimise $\mathsf M(f,f)$ at the initial time with $Q[f]=1$. The minimiser satisfies $\mathsf M(f,b)=M_{\rm eff}Q[b]$ for all $b$. With $p=w_i/r^2$ and the operator $\mathcal P_2$ defined in Methods, the kinetic energy is $\langle r^2 b,\mathcal P_2(r^2b)\rangle/12$ times $N$, using measure $\dd r$. Thus
\begin{equation}
 M_{\rm eff}=\frac{N}{6\langle p,\mathcal P_2^{-1}p\rangle},\qquad
 M_{\rm eff}\,Q\big[[\partial_{tt}a]_K\big]=-4N\Gamma_i a_i .
\end{equation}
The second identity follows either by testing the initial momentum balance with $\boldsymbol Z[f]$ or by averaging the Green function solution above. Thus $Q[\Omega_{2,K}^2]=4N\Gamma_i/M_{\rm eff}$ with the initial stress weight. In the thin-layer limit $M_{\rm eff}=NR^3(\rho_-/2+\rho_+/3)$. A surface defined by density need not move at the weighted fluid velocity.

\subsection*{Time-dependent base state}
Let $d_0=(r^2U)'/r^2$ and $\boldsymbol U=U\boldsymbol e_r$. The heat and divergence equations in the Methods imply $u=\partial_t a+\ell_a$, $\ell_a=Ua'-U'a+\bar\alpha\mathcal K_g a$ and $d=-a d_0'+\bar B g\mathcal K_g a$, where $dY$ is the velocity divergence to first order in $\epsilon$. Thus the velocity perturbation is $\boldsymbol w=\boldsymbol Z[\partial_ta]+\boldsymbol B_t[a]$, with $\boldsymbol B_t[a]=\ell_aY\boldsymbol e_r+(c_{\ell_a}-rd/6)\nabla_\Omega Y$. Test the momentum equation with $\boldsymbol Z[b]$. With vanishing boundary terms the pressure drops out, giving
\begin{equation}
 \mathsf M(b,\partial_{tt}a)+\mathsf C(b,\partial_ta)+\mathsf K(b,a)
 +\mathcal H_t(b)=0 ,
 \label{eq:weak-motion}
\end{equation}
\begin{align*}
 \mathcal H_t(b)={}&\int\boldsymbol Z[b]\cdot
 \left\{\bar\rho[\partial_t(\boldsymbol B_t[a])+(\boldsymbol U\cdot\nabla)\boldsymbol w
 +(\boldsymbol w\cdot\nabla)\boldsymbol U]-haY D_0U\boldsymbol e_r\right\}\dd V\\
 &+2\int\boldsymbol E^d(\boldsymbol Z[b]):
 [\bar\mu\boldsymbol E^d(\boldsymbol B_t[a])-\bar\mu_\psi gaY\boldsymbol E^d(\boldsymbol U)]\dd V .
\end{align*}
The derivative acts on the coefficients and on $a$. Where $g$ vanishes, we retain the thermal and velocity variables. The simulations solve that full radial system with the stated outer boundary conditions.

\subsection*{Initial separation of the two surfaces}
Let $a_f(t)=a(R_f(t),t)$ and $R_f(0)=R_m(0)=R_i$. For a common initial displacement $a_i$, the term $\dot R_f\,\partial_ra$ vanishes initially. Subtracting the material displacement equation gives
\[
 \dot a_f(0)-\dot b_m(0)=-\frac{4\bar\alpha(R_i,0)a_i}{R_i^2}.
\]
Diffusion separates the two displacements at first order in time. The added capillary displacement is $[a_f(t)]_K=-a_i\Omega_{2,K}^2(R_i)t^2/2+o(t^2)$, even when thermal expansion moves the fluid at first order. The aspect ratios also depend on the two radii. Their linear responses have initial slope difference
$\frac{3}{2R_i}[\dot a_f-\dot b_m-a_i(\dot R_f-\dot R_m)/R_i]_{t=0}$. The first identity alone cannot establish the order in which the two aspect ratios cross unity.

\clearpage\textsize\pdfbookmark[2]{Effective viscosity}{subSupplementaryNote2continuedEffectiveviscosity}
\section*{Supplementary Note 2 continued. Effective viscosity}
\subsection*{A short-time result}
Consider the mechanical limit with a static base state, no thermal diffusion and pure advection of the density. Equation~(\ref{eq:weak-motion}) then has $\mathcal H_t=0$. Setting $b=\dot a$ gives
\begin{equation}
 \frac{\dd}{\dd t}\left[\tfrac12\mathsf M(\dot a,\dot a)+\mathcal A_2\right]
 =-\mathsf C(\dot a,\dot a)\le0 .
\end{equation}
Heat flow changes the profile and permits relative motion of density levels. The inequality need not hold for the evolving thermal problem.

Put $K_0=4N\Gamma_i$ and $C_{\rm eff}=\mathsf C(f,f)$. The normal strain of $\boldsymbol Z[f]$ is $f'Y$. The mixed strain is $(rc_f'+f-c_f)\nabla_\Omega Y/(2r)$ and the tangential block is $(fY\boldsymbol I_\Omega+c_f\nabla_\Omega^2Y)/r$, where $\nabla_\Omega^2$ denotes the covariant Hessian on the unit sphere. Incompressibility gives $2f-6c_f=-rf'$. Integration by parts on the unit sphere gives
\[
 \int|\nabla_\Omega Y|^2\dd\Omega=6N,\qquad
 \int|\nabla_\Omega^2Y|^2\dd\Omega=\int[(\Delta_\Omega Y)^2-|\nabla_\Omega Y|^2]\dd\Omega=30N .
\]
Combining these terms in the viscous dissipation gives
\begin{equation}
 W_f=3(rf')^2+6(rc_f'+f-c_f)^2+24c_f^2,\quad
 \mu_{\rm eff}=\frac{\int\bar\mu W_f\dd r}{\int W_f\dd r},\quad
 C_{\rm eff}=N\mu_{\rm eff}\int W_f\dd r .
\end{equation}
For common initial displacement $a_i$ and zero initial velocity, $\mathsf K(b,a_i)=K_0a_iQ[b]$. It follows that $\ddot a(0)=-\omega_K^2a_i f$, where $\omega_K^2=K_0/M_{\rm eff}$. Differentiate the weak equation once and test with $f$. For sufficiently smooth solutions, writing $Q(t)=Q[a(\cdot,t)]$, this gives
\begin{equation}
 \ddot Q(0)=-\omega_K^2a_i,\qquad
 Q^{(3)}(0)=\frac{C_{\rm eff}}{M_{\rm eff}}\omega_K^2a_i .
\end{equation}
Thus $\mu_{\rm eff}$ determines the cubic term for this preparation. The initial velocity in the conducting problem also contains a contribution from thermal expansion.

\subsection*{An equal-energy counterexample}
Testing the same mechanical problem with $f$ for arbitrary $a$ yields
\begin{equation}
 M_{\rm eff}\ddot Q+C_{\rm eff}\dot Q+K_0Q
 =-\mathsf C(f,\dot a-f\dot Q)-\mathsf K(f,a-Q).
\end{equation}
Even when both residual fields have zero weighted mean, they can exert a generalised force. On the support of the gradient let $\eta=f-1$ and $\delta_K=\mathsf K(\eta,\eta)/K_0$. Then $Q[\eta]=0$ and $\mathsf K(1,\eta)=0$. The two initial profiles $a_\pm=a_i(1\pm s\eta)$ at rest have the same $Q(0)$ and stored energy but different accelerations whenever $\delta_K>0$ and $sa_i\ne0$,
\begin{equation}
 \mathcal A_{2,\pm}(0)=\tfrac12 K_0a_i^2(1+s^2\delta_K),\qquad
 \ddot Q_\pm(0)=-\omega_K^2a_i(1\pm s\delta_K).
\end{equation}
Extend the displacement regularly outside the layer. For a smooth non-trivial compact gradient layer, $\delta_K=0$ would imply $f=1$ wherever $h_i\ne0$. But the minimiser satisfies $\mathcal P_2(r^2f)=(6M_{\rm eff}/N)\kappa h_i^2/(\Gamma_i r^2)$. Approaching an edge at finite positive radius from within, the left side would tend to $4\bar\rho_i>0$ and the right side to zero. Thus $\delta_K>0$. The two profiles illustrate how internal displacements affect the acceleration. The water tests start from a common displacement.
\clearpage\textsize\pdfbookmark[2]{Projection checks}{subSupplementaryNote2continuedProjectionchecks}
\section*{Supplementary Note 2 continued. Projection checks}
\sitable{acceleration}{Initial restoring coefficients in water}
We used the volume-preserving initial radius $R_\epsilon=R_0[1+\epsilon P_2(\cos\theta)]/(1+3\epsilon^2/5+2\epsilon^3/35)^{1/3}$ in these tests and in Supplementary Note~\notelink{4}. The initial profile in Methods uses the radial offset $r-R_\epsilon$ in place of $r-R_0$. At fixed thermal and velocity fields only the acceleration increment due to capillarity was projected to zero divergence. We sampled its radial component on $R_\epsilon$ by bilinear interpolation and computed the $P_2$ coefficient by midpoint quadrature at 4,096 equally spaced values of $\cos\theta$ on $[0,1]$.

The paired $\epsilon=\pm0.005$ estimates and $\Omega_{2,K}^2(R_0)$ are in $10^8\,\mathrm{s}^{-2}$. The reference has $(R_0,\delta)=(10,0.5)$\mmu{}. The last column gives the signed relative error on the finest grid.
\begin{center}\small
\begin{tabular*}{.94\linewidth}{@{\extracolsep{\fill}}llrrr@{}}
\toprule
Test & Change from I1 & Theory & Projection & Error (\%)\\\midrule
I1 & Reference & 6.0436 & 5.8997 & $-2.38$\\
I2 & $2\delta$ & 3.0035 & 2.9952 & $-0.28$\\
I3 & $2R_0$ & 0.7569 & 0.7429 & $-1.86$\\
I4 & $2R_0$, $2\delta$ & 0.3777 & 0.3687 & $-2.38$\\
I5 & $\kappa/2$ & 3.0218 & 2.9498 & $-2.38$\\
I6 & $2\kappa$ & 12.0873 & 11.7993 & $-2.38$\\
I7 & $2\mu$ & 6.0436 & 5.8997 & $-2.38$\\
I8 & $2\lambda$ & 6.0436 & 5.8997 & $-2.38$\\\bottomrule
\end{tabular*}
\end{center}
Doubling both lengths divides the coefficient by 16. Doubling viscosity or conductivity leaves the initial increment unchanged. The finest grids were $1,152^2$ except for I3 ($2,688^2$). In I3 the projection had the wrong sign at $384^2$ and recovered the restoring sign at $768^2$ and above. The extent of the uniform region changed on the finer grids, precluding a single convergence-order estimate.

\sitable{viscosity}{Crossing outcomes at matched effective viscosity}
For the reference water core we prescribed nine viscosity laws at fixed initial conditions, density, conductivity, heat capacity and $\kappa$. Each uniform multiplier $m_\mu$ defines a reference $m_\mu\mu(T)$. We enhanced viscosity on either the cold or hot side while preserving both endpoint values and the initial dissipation-weighted mean.

Let $\xi=\psi/\psi(T_H)$ with $\psi(T_C)=0$. Define $S(x)=x^3(10-15x+6x^2)$ on $[0,1]$, extended by zero and one, respectively. Set
\begin{align*}
 E&=S((\xi-0.01)/0.04)S((0.99-\xi)/0.05),\quad L=1-S((\xi-0.69)/0.18),\\
 c&=\frac{\int\mu W_f E L\,\dd r}{\int\mu W_f E\,\dd r},\qquad
 \mu_{\pm}=m_\mu\mu\left(1\pm0.8\,\frac{E(L-c)}{\max|E(L-c)|}\right).
\end{align*}
The definition of $c$ ensures $\int\mu W_f E(L-c)\dd r=0$. Both changes therefore leave $\mu_{\rm eff}$ unchanged, and $E=0$ at either endpoint preserves the endpoint viscosities. We computed $c$ with the same tabulated interpolation and radial quadrature used for the initial unbounded mode. For each law the principal radial calculation used 2,048 cells per radius, a maximum step of 0.2\mus{} and an outer radius of $6R_0$. We counted crossings up to $c_0=0.50$, separately for the contour (C) and material surface (M). A dash denotes neither crossing. This window is shorter than that of the reference histories in Supplementary Note~\notelink{4}.
\begin{center}\small
\renewcommand{\arraystretch}{1.12}
\begin{tabular*}{.96\linewidth}{@{\extracolsep{\fill}}rrccc@{}}
\toprule
$m_\mu$ & $\mu_{\rm eff}$ ($\upmu$Pa\,s) & Cold side enhanced & Uniform & Hot side enhanced\\\midrule
1.10 & 44.94 & C & C and M & C and M\\
1.80 & 73.54 & --- & C & C and M\\
3.20 & 130.74 & --- & --- & C and M\\\bottomrule
\end{tabular*}
\end{center}
Panels b and c of Supplementary Fig.~\hyperlink{figureS6}{6} show the middle triplet. The uniform-law classification was specified in advance for each triplet. Four of the six modified laws departed from that prediction. All signs agreed at 1,536 cells per radius. Equal initial dissipation for the chosen mode leaves the subsequent distribution of strain unconstrained.
\clearpage\storysize\pdfbookmark[1]{Note 3. Molecular measurements in argon}{note3}
\section*{Supplementary Note 3. Molecular measurements in argon}
\begingroup
\fontsize{10}{11.35}\selectfont\setlength{\parskip}{2pt}
\titlespacing*{\subsection}{0pt}{5pt}{1pt}
\setlength{\abovedisplayskip}{3pt}\setlength{\belowdisplayskip}{3pt}
\setlength{\topsep}{2pt}\setlength{\partopsep}{0pt}
\subsection*{What the virtual deformation measures}
Under $(x,y,z)\mapsto(e^{\gamma/2}x,e^{\gamma/2}y,e^{-\gamma}z)$, each of the two layers in the periodic cell gains area $A\,\dd\gamma$ at $\gamma=0$. Let $\theta_{ij}$ be the angle between the pair separation and the layer normal, and let $u$ denote the full pair potential. Differentiation of the distance gives $\partial_\gamma r_{ij}|_0=-r_{ij}P_2(\cos\theta_{ij})$. The configurational integral per layer is
\begin{equation}
 \gc=\frac{1}{2A}\left\langle\left.\frac{\partial U}{\partial\gamma}\right|_0\right\rangle
 =-\frac{1}{2A}\left\langle\sum_{i<j}r_{ij}u'(r_{ij})P_2(\cos\theta_{ij})\right\rangle,
 \qquad P_2(x)=\tfrac12(3x^2-1).
\end{equation}
The same angular factor enters the equilibrium and conducting averages, although the pair distributions can differ. This instantaneous measurement excludes kinetic pressure anisotropy, which we evaluate separately.

\subsection*{A full period and a subinterval}
The work estimate sums over the entire periodic cell and is divided by two for its two layers. In a free interval $[a,b]$, the line-of-centres convention apportions the pair virial by the fraction of the intermolecular line inside the interval. Its second-order expansion in the fixed-kernel model gives
\begin{equation}
 \Gamma_{\rm IK}^{[a,b]}\simeq
 \kappa\left(\int_a^b(\rho')^2\dd z-\frac{2}{3}[\rho\rho']_a^b\right).
\end{equation}
The boundary term vanishes over a period. Moving the ends of the window changes both terms. The final row of Supplementary Table~\ref{tab:primary} therefore uses the measured line stress inside the window.

For normal pair separation $s$, the Irving--Kirkwood assignment averages $n(z-ts)n(z+(1-t)s)$ over $0\leq t\leq1$. The endpoint assignment uses $n(z)[n(z-s)+n(z+s)]/2$. Their respective coefficients of $s^2$ are $nn''/3-(n')^2/6$ and $nn''/2$. The normal and tangential virial weights follow from the angular averages of $\cos^4\theta$ and $\cos^2\theta\sin^2\theta/2$. Integration by parts gives $-(2\pi/5)\int_0^\infty r^5w'(r)\dd r=-3m^2\kappa$ for the normal multiplier and $-m^2\kappa$ for the tangential one.

For a thin endpoint bin of width $\Delta z$, the leading term is $-\kappa\Delta z\,\rho(z_j)\rho''(z_j)$. The normal stress from endpoint binning need not be spatially constant. The integrated second-order boundary term vanishes over a period or at ends with zero density gradient. The range bound in Methods applies to the same complete profile and bare attraction.

For the 50~ns comparison (B1, 120--150~K and A2, 145--175~K), a 0.50~nm inset and 0.70~nm smoothing gave gradient and boundary terms of 0.049 and $+0.120$\mNm{} for B1, and 0.394 and $-0.024$\mNm{} for A2. The sums before rounding were 0.170 and 0.370\mNm{}, compared with measured line stresses of 0.193 and 0.372\mNm{}. The boundary term changes by $-0.145$\mNm{}, accounting for much of the smaller interior difference. The interval for the measured difference includes zero.

\subsection*{Transfer of the equilibrium coefficient}
In units of $10^{-18}\,\gradunit$, the ratios of equilibrium tension to $I_\rho$ at 95, 105, 115 and 125 K were 6.74, 7.29, 7.50 and 7.59. Their mean of 7.280 (standard deviation 0.381) fixes the solid line in Fig.~2c. The measurements at 132, 138 and 143~K constrained the critical pressure and did not enter this average. The five earlier 120--240~K runs span 6.22--17.61~MPa. Each reservoir was 3.6~nm wide at 6.38~MPa and 4~nm wide in the other four runs. The through-origin estimate weights each ratio $\gc/I_\rho$ by $I_\rho^2/s_\Gamma^2$, where $s_\Gamma$ is the standard error of $\gc$. The fit gives $7.267\pm0.157$ (one standard error treating $I_\rho$ as fixed). The 6.38 MPa point contributes 70\% of this weight. Omitting it changes the slope from 7.27 to 7.44. The mean normal pressures in the two halves of a run differed by more than 0.15~MPa in three cases (6.22, 7.10 and 17.61~MPa). We retained all five runs. Applying the later drift criterion retrospectively leaves two points with a slope of 7.31 and 93\% of the weight at 6.38~MPa.

At 180 K the two isothermal controls gave $0.016$ and $-0.111$\mNm{}, both consistent with zero (95\% half-widths of 0.085 and 0.157\mNm{} from ten 2.5 ns blocks).

Correlations and finite interaction range can both affect $\kp$. Additional terms proportional to $\rho'T'$ and $(T')^2$ would vanish at coexistence and are not separately determined here.

\subsection*{An independent check from density fluctuations}
At fixed temperature the linearised normal pressure is $p_\rho(1+\ell_K^2k^2)\delta\rho_k$. For the quadratic isothermal free energy, a density mode has stiffness $p_\rho/\rho+\kappa k^2$ per unit volume per squared density amplitude. With particle structure factor $S(k)$, the Gaussian response gives $S^{-1}(k)=m(p_\rho+\rho\kappa k^2)/(k_{\rm B}T)$. The slope at zero thus estimates $\kappa_S=(k_{\rm B}T/m\rho)\,\partial_{k^2}S^{-1}(0)$.

At 158 K and $602.738$ kg\,m$^{-3}$, we used three independent 20 ns records for each transverse width and modes $k_j=2\pi j/(29.4~\mathrm{nm})$, $j=1,\ldots,4$. For widths $16\sigma$ and $20\sigma$ the slopes converted to coefficients of 5.01 and 5.71 in units of $10^{-18}\,\gradunit$. Separate 10 ns fits shifted from 8.04 to 0.67 and from 7.66 to 3.16. These records do not discriminate between 7.28 and 9.41. We used neither slope in the predictions. Even an exact isothermal slope would leave terms involving temperature gradients undetermined.

\endgroup
\clearpage\storysize\pdfbookmark[2]{Predictions and independent tests}{subSupplementaryNote3continuedPredictionsandindependenttests}
\section*{Supplementary Note 3 continued. Predictions and independent tests}
\begingroup
\fontsize{10}{11.35}\selectfont\setlength{\parskip}{2pt}
\titlespacing*{\subsection}{0pt}{5pt}{1pt}
\setlength{\abovedisplayskip}{3pt}\setlength{\belowdisplayskip}{3pt}
\setlength{\topsep}{2pt}\setlength{\partopsep}{0pt}
\subsection*{Heat flow and stretching work}
At 6.30~MPa the ideal layer in main-text equation~(3) gives A2/B1 ratios of 0.467 for the conductivity integral $L$, 18.59 for the stress weight integral $R$ and 8.69 for the work. The interval 155--161~K accounts for 16.73\% of the thickness, 49.04\% of the density drop and 80.47\% of the work in A2.

For the ideal layer at fixed bulk pressure, gap, $\Delta T>0$ and $\kappa>0$, let $T_\pm=T_m\pm\Delta T/2$, $L=\int_{T_-}^{T_+}\lambda\,\dd T$ and $R=\int_{T_-}^{T_+}W\,\dd T>0$, where $W=\rho_T^2/\lambda$ and $\rho_T=(\partial\rho/\partial T)_p$. With $[f]=f(T_+)-f(T_-)$, differentiating $J=L/H$ and $\Gamma_{\rm out}=\kappa LR/H$ gives
\[
 \frac{\dd\ln J}{\dd T_m}=\frac{[\lambda]}{L},\qquad
 \frac{\dd\ln\Gamma_{\rm out}}{\dd T_m}=\frac{[\lambda]}{L}+\frac{[W]}{R}.
\]
Thus $\dd J/\dd T_m<0$ and $\dd\Gamma_{\rm out}/\dd T_m>0$ if and only if $[W]/R>-[\lambda]/L>0$. The ordering of two finite intervals does not require this inequality at every intermediate $T_m$. Gradient pressure can change this criterion.

In the reservoir extension used for the stress prediction, $b_e=0.579$ nm per end. At depth $x$ into either reservoir measured from the free region, the ratio of flux magnitude to the free-region value was $[1+\cos(\pi x/(2b_e))]/2$ up to $2b_e$ and zero farther in. Integrating gives the effective length $H+2b_e$ for a gap of width $H$. Inverting the conductivity integral and integrating the squared density gradient over the full path (3,500 intervals) gives an A2/B1 work ratio of 9.12.

\sitable{argon}{Fixed predictions and molecular measurements}
The cell had a $(16\sigma)^2$ cross-section and two 4~nm reservoirs. Counts are accepted/completed trajectories. The last five columns give heat fluxes (MW\,m$^{-2}$) and stress integrals (mN\,m$^{-1}$). We fixed the predictions (p) before the first target run. The measured profile estimate $\kp I_{\rm MD}$ is retrospective.
\begin{center}\fontsize{9.4}{10.8}\selectfont
\begin{tabular*}{.995\linewidth}{@{\extracolsep{\fill}}lrrrrrrrrrr@{}}
\toprule
Case & Baths (K) & $H$ (nm) & Initial & Added & $n$ & $J_{\rm p}$ & $J_{\rm MD}$ & $\Gamma_{\rm p}$ & $\kp I_{\rm MD}$ & $\gc$\\\midrule
A0 & 160--160 & 10.7 & 2/2 & 2/2 & 4 & 0 & 0.06 & 0 & 0.002 & $-0.059$\\
A1 & 150--170 & 10.7 & 1/2 & 1/1 & 2 & 48.74 & 52.11 & 0.352 & 0.269 & 0.350\\
A2 & 145--175 & 10.7 & 1/1 & 3/4 & 3 & 81.07 & 82.28 & 0.604 & 0.409 & 0.434\\
A3 & 140--180 & 10.7 & 1/2 & 1/1 & 2 & 114.85 & 112.11 & 0.871 & 0.557 & 0.663\\
B1 & 120--150 & 10.7 & 0/2 & 4/4 & 4 & 173.42 & 179.18 & 0.066 & 0.063 & 0.105\\
B2 & 170--200 & 10.7 & 2/2 & --- & 2 & 45.62 & 40.62 & 0.007 & 0.007 & $-0.019$\\
C1 & 145--175 & 6.0 & 1/1 & 1/1 & 2 & 134.31 & 133.44 & 1.000 & 0.623 & 0.648\\
C2 & 145--175 & 16.0 & 0/2 & 2/2 & 2 & 56.03 & 58.01 & 0.418 & 0.301 & 0.370\\\bottomrule
\end{tabular*}
\end{center}
We required mean normal pressure within 0.10~MPa of target and half-run means within 0.15~MPa of each other. We checked flux direction, energy balance and reservoir agreement within 5\% where applicable. Two of 16 initial runs failed during preparation. After inspecting eight completed runs, we planned four independent repeats each for A2 and B1 without changing the predictions.

Of 29 completed trajectories (Supplementary Fig.~\hyperlink{figureS1}{1a}), 22 passed (8/14 initial, 14/15 additional). Runs lasted 25~ns except for additional A0, A2 and B1 runs (50~ns). Figure~2d uses 21 trajectories ($n$ per row, both layers combined). Only repeats enter for A2 and B1, excluding the accepted initial A2 result ($J=80.97$, $\gc=0.428$).

\sitable{primary}{Independent 50~ns tests of A2 minus B1}
For A2 and B1 let $s_A$ and $s_B$ be the sample standard deviations across independent trajectories. The nominal 95\% half-width is $t_{0.975,2}\sqrt{s_A^2/3+s_B^2/4}$. We summed kinetic and configurational contributions within each trajectory before estimating the total variance.
\begin{center}\small
\begin{tabular*}{.975\linewidth}{@{\extracolsep{\fill}}lrrrr@{}}
\toprule
Quantity & 120--150 K & 145--175 K & Difference & Interval \\
\midrule
Heat flux (MW\,m$^{-2}$) & 179.18 & 82.28 & $-96.90$ & $[-98.34,-95.46]$\\
Configurational (mN\,m$^{-1}$) & 0.105 & 0.434 & 0.329 & $[0.014,0.645]$\\
Kinetic (mN\,m$^{-1}$) & $-0.015$ & $-0.029$ & $-0.014$ & $[-0.135,0.107]$\\
Total (mN\,m$^{-1}$) & 0.090 & 0.406 & 0.315 & $[-0.051,0.682]$\\
Interior, 0.50 nm inset & 0.193 & 0.372 & 0.178 & $[-0.118,0.474]$\\
\bottomrule
\end{tabular*}
\end{center}
The last row gives interior configurational stresses in mN\,m$^{-1}$. At 0.25 and 0.75~nm the intervals are $[-0.100,0.463]$ and $[-0.123,0.506]$. In B1, $\gc$ spans $-0.022$ to 0.235\mNm{}. Inference uses differences. The fourfold ratio describes sample means.

In the additional cohort, all three accepted A2 runs had lower heat flux and higher $\gc$ than all four B1 runs. The one-sided 97.5\% lower bounds for $J_{\rm B1}-J_{\rm A2}$ and $\gc({\rm A2})-\gc({\rm B1})$ were 95.46~MW\,m$^{-2}$ and 0.0137\mNm{}. Including the flagged A2 repeat shifted the latter mean difference from 0.3294 to 0.3306\mNm{}.
\endgroup
\clearpage\storysize\pdfbookmark[2]{Sensitivity to the density profile}{subSupplementaryNote3continuedSensitivitytothedensityprofile}
\section*{Supplementary Note 3 continued. Sensitivity to the density profile}
\begingroup
\fontsize{10}{11.35}\selectfont\setlength{\parskip}{2pt}
\titlespacing*{\subsection}{0pt}{5pt}{1pt}
\setlength{\abovedisplayskip}{3pt}\setlength{\belowdisplayskip}{3pt}
\setlength{\topsep}{2pt}\setlength{\partopsep}{0pt}
\subsection*{Independent inputs and the temperature scan}
A monotone cubic Hermite interpolant of $\rho(T)$ from isothermal--isobaric runs (4,096 atoms, 6.30~MPa) gave $\rho_T$. We interpolated $\lambda$ linearly between eleven accepted temperatures over 120--200~K. At 155~K the two temperature slopes disagreed, the heat imbalance was 7.59\% and the relative standard error was 23.5\%. The repeat exceeded the pressure tolerance (6.415~MPa). Including all flagged inputs lowered the A2 prediction to 0.553\mNm{} without changing the ordering. The conditional 95\% ranges share 512 joint draws of density, conductivity and $\kp$ across cases, excluding reservoir, pressure, size and interpolation biases and a separate calibration uncertainty of about 7\%.

The retrospective scan in Fig.~2d ($H=10.7$~nm, 30~K span) peaks near 147.8~K (ideal layer, 146.3~K). Only B1, A2 and B2 were fixed tests on this path. Varying $H$ at fixed bath temperatures gives constant $\Gamma/J$ for the ideal layer and nearly constant $\Gamma/J$ for C2, A2 and C1 with reservoirs.

\subsection*{Replacing the predicted profile}
Write $I_\rho=\tfrac12\int_{\rm cell}(\rho')^2\dd z$ and distinguish predicted and measured profiles. For each trajectory,
\[
 \Gamma_{\rm p}-\gc=\kp(I_{\rm p}-I_{\rm MD})+(\kp I_{\rm MD}-\gc).
\]
For A2 minus B1, replacing the profile reduces the estimate from 0.538 to 0.346\mNm{} at smoothing widths of 0.5, 0.7 and 0.9~nm. At 0.7~nm the difference in mean residuals $\gc-\kp I_{\rm MD}$ is $-0.016$\mNm{} (nominal 95\% interval $[-0.328,0.295]$). Both terms use the same runs. Absolute errors decrease by about 85\%, 49\% and 93\% for A2, A3 and C1 but increase for A1 and C2.

The effective width $H_\rho=(\Delta\rho)^2/I_\rho$ distinguishes a large density drop from a steep gradient. For one accepted initial 25~ns run per case we used the same grid, periodic cubic Savitzky--Golay filter and centred differences for both profiles. We averaged densities within 0.20~nm of each bath centre. In A2, A3 and C1 the predicted/measured drops were 698.9/702.4, 780.1/780.8 and 698.9/697.2~kg\,m$^{-3}$. The drops agree within 0.6\%, yet the respective widths were 5.93/8.64, 5.15/8.00 and 3.61/5.74~nm. The measured transitions were 46--59\% broader.

At a 0.50~nm inset, the ratios of the interior gradient integral (0.70~nm smoothing) to $I_F=|J|\int W\,\dd T$ from measured flux and window temperatures averaged 0.977, 0.654, 0.640 and 0.579 for B1, A2, A3 and C1.

\subsection*{Retrospective pressure correction}
For the runs in Supplementary Table~\ref{tab:argon} we used actual particle counts, a locally linearised bulk equation of state and periodic reservoirs with the cosine extension. Starting from these retrospective estimates, gradient pressure (Methods, equation~(15)) raised mean widths from 6.01 to 7.93~nm (A2), 5.20 to 7.37~nm (A3) and 3.62 to 5.41~nm (C1).

The corrected normal pressures were 6.496, 6.538 and 6.550~MPa, exceeding the measured 6.316, 6.283 and 6.320~MPa by 0.18--0.26~MPa. Peak local bulk pressure deviations exceeded the $\pm0.10$~MPa calibration range. Including gradient pressure reduced the interior root-mean-square density errors from 29.02 to 14.87, 33.00 to 18.14 and 40.97 to 15.96~kg\,m$^{-3}$. As the layers broadened, the stress estimates fell from 0.581 to 0.438, 0.837 to 0.586 and 0.962 to 0.637\mNm{}, closer to the measured 0.434, 0.663 and 0.648\mNm{}.
\endgroup
\paperfigure{%
  \hypertarget{figureS1}{}%
  \includegraphics[width=180mm]{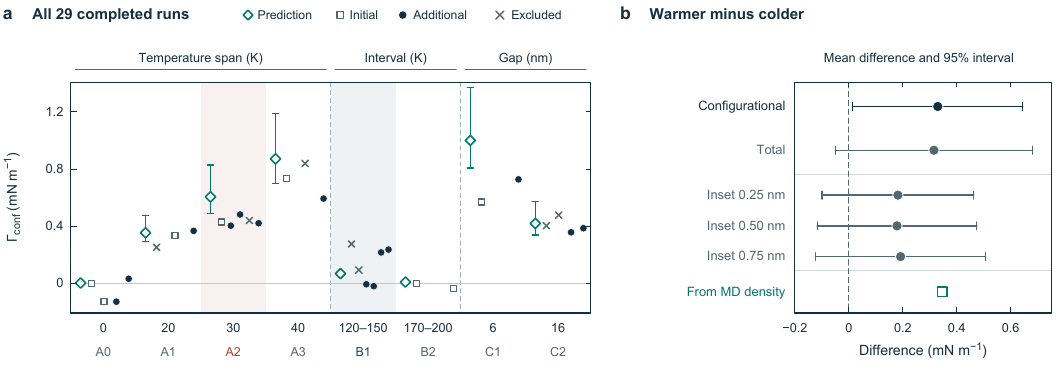}%
}{%
\textbf{Supplementary Fig. 1 \textbar\enspace Individual argon runs and stress contrasts.}
\bpanel{a} A0--A3 vary the temperature span about 160 K. B1 and B2 shift the A2 interval. C1 and C2 vary the gap. Shading marks A2 and B1. Crosses denote pressure or drift exclusions. Prediction bars span the central 95\% of 512 joint input perturbations. They omit reservoir-model and pressure uncertainties.
\bpanel{b} Differences between A2 and B1 in Fig.~2d (Supplementary Table~\ref{tab:primary}). Insets denote distances excluded at both ends when measuring the configurational line stress. The square uses the measured density profiles. Its interval is narrower than the symbol.%
}

\clearpage\textsize\pdfbookmark[1]{Note 4. Timing and resolution}{note4}
\section*{Supplementary Note 4. Timing and resolution}
\sitable{crossings}{First crossings in water}
For $\epsilon=\pm0.01$, $Z_j=0$ marks equal aspect ratios (Methods, equation~(28)). In D1 at $512^2$ the half-excess contours (C) had equal ratios at 130.7\mus{} ($A_{1/2}\simeq1.0006$) but crossed unity at 118.0\mus{} (initially flattened) and 138.5\mus{} (elongated). M denotes the material surface. Supplementary Fig.~\hyperlink{figureS5}{5d} compares D2 and D3.

Times are in microseconds. The last column gives the end time of the radial calculation or the common end time of each CFD pair. A dash indicates no crossing within that interval.

\begin{center}
\small
\renewcommand{\arraystretch}{1.18}
\begin{tabular*}{.985\linewidth}{@{\extracolsep{\fill}}llrrrrr@{}}
\toprule
Case & Calculation & $t_{\rm C}$ & $\min Z_{\rm C}$ & $t_{\rm M}$ & $\min Z_{\rm M}$ & End \\
\midrule
D1 & Radial theory & 121.8 & $-0.428$ & 147.6 & $-0.290$ & 1397.1\\
Reference & CFD $384^2$ & 136.3 & $-0.390$ & 174.9 & $-0.176$ & 1415\\
& CFD $512^2$ & 130.7 & $-0.405$ & 164.2 & $-0.215$ & 1408\\
\addlinespace
D2 & Radial theory & 258.0 & $-0.041$ & --- & $+0.152$ & 1397.1\\
$2\mu$ & CFD $384^2$ & 321.8 & $-0.026$ & --- & $+0.141$ & 1402\\
& CFD $512^2$ & 301.9 & $-0.030$ & --- & $+0.159$ & 1400\\
\addlinespace
D3 & Radial theory & 140.1 & $-0.332$ & 525.9 & $-0.020$ & 698.7\\
$2\lambda$ & CFD $384^2$ & 149.9 & $-0.316$ & --- & $+0.01761$ & 708\\
& CFD $512^2$ & 146.1 & $-0.323$ & --- & $+0.00091$ & 704\\
\addlinespace
D4 & Radial theory & 235.9 & $-0.178$ & --- & $+0.078$ & 1397.1\\
$\kappa/2$ & CFD $384^2$ & 262.4 & $-0.159$ & --- & $+0.117$ & 1415\\
\bottomrule
\end{tabular*}
\end{center}

Linear theory predicted the contour crossing in all four cases. The predicted times were 6.6--19.8\% earlier than those on the $384^2$ grid. On the $512^2$ grid the discrepancy decreased in all three cases tested and ranged from 4.1 to 14.6\% of the simulated crossing time.

In D3, refining the radial grid from 1,024 to 1,536 intervals per radius shifted the predicted material crossing from 492.4 to 525.9\mus{}. On both CFD grids the material response remained positive and reached its minimum at the end of the observation interval.

\subsection*{Initial velocities and sampling}
We projected the fluid velocity from rest onto the thermal expansion constraint. In every case, the 513 material markers started with the projected velocity interpolated to their positions.

Both grids were uniform to $2.1R_0$ and extended to $6R_0$. The $384^2$ step limit was 0.03125\mus{}, halved for D2 and D3. Refinement halved each limit. Only D1 and D4 shared controls. We interpolated crossings between 1\mus{} outputs and sampled minima to $c_0\simeq0.35$. Despite equal initial coefficients (Supplementary Table~\ref{tab:acceleration}, I7 and I8), the D2 and D3 contour crossings were 117.9\mus{} apart in the radial model, 171.9\mus{} at $384^2$ and 155.8\mus{} at $512^2$.

\subsection*{Axisymmetric time integration}
We evaluated normal stresses at cell centres and shear stress at cell corners. For $q=T-T_H$ or a velocity component, write the rate excluding pressure as $F=Lq+E$ with reference diffusion $L=L_s+L_z$ (Supplementary Note~\notelink{5}). For step $h_n$ and pressure acceleration $G_n$ (zero for temperature), the provisional increment satisfies
\[
 (I-\tfrac12 h_n L_s)(I-\tfrac12 h_n L_z)\delta q
 =h_n\left[F_n+G_n+\frac{h_n}{2h_{n-1}}(E_n-E_{n-1})\right].
\]
The first step omits the history term. We updated density and solved for the pressure increment by preconditioned conjugate gradients with a direct Cholesky fallback. We imposed symmetry at the axis and equator, and ambient temperature and zero pressure increment at the outer faces.

For elongated cores, the thermal residual $E$ includes viscous heating. Before projection we evaluated the expansion source with provisional normal strain rates and the previous shear rate. After projection we recomputed stresses and heating from the corrected velocity.

\clearpage\textsize\pdfbookmark[1]{Note 5. Scaling across fluids}{note5}
\section*{Supplementary Note 5. Scaling across fluids}
\sitable{fluids}{Material deformation at half contrast}
We interpolated $A_m$ linearly to the first passage through $c_0=0.50$, giving $A_0=A_{m,0}(t_{50,0})$ and $A_K=A_{m,K}(t_{50,K})$. Figure~3e shows $\Delta A_m=A_0-A_K$ for nine pairs. The starred test increases $\kappa$ and shares the 8~MPa control.
\begin{center}
\small\renewcommand{\arraystretch}{1.18}\setlength{\tabcolsep}{3pt}
\begin{tabular*}{.996\linewidth}{@{\extracolsep{\fill}}lrrrrrrrrrr@{}}
\toprule
Fluid & $p$ (MPa) & $\Pi_{\rm i}$ & $\Pi_{\rm v}$ & $\mathrm{Oh}_c$ & $A_0$ & $A_K$ & $\Delta A_m$ & $E$ (\%) & $\Delta t$ (\%) & Same time (\%) \\
\midrule
N$_2$ & 4 & 6.07 & 3.08 & 0.80 & 2.048 & 1.332 & 0.716 & 68.3 & 15.0 & 93.1 \\
N$_2$ & 5 & 3.28 & 1.67 & 1.09 & 2.243 & 1.757 & 0.486 & 39.1 & 9.4 & 90.0 \\
N$_2$ & 6 & 2.35 & 1.20 & 1.28 & 2.344 & 1.992 & 0.352 & 26.2 & 6.0 & 92.0 \\
N$_2$ & 8 & 1.52 & 0.77 & 1.59 & 2.432 & 2.223 & 0.209 & 14.6 & 3.1 & 94.7 \\
N$_2$ & 11 & 0.97 & 0.49 & 2.02 & 2.507 & 2.396 & 0.111 & 7.4 & 1.5 & 96.4 \\
CO$_2$ & 15 & 0.75 & 0.37 & 2.31 & 2.767 & 2.741 & 0.025 & 1.4 & 0.3 & 98.8 \\
CO$_2$ & 8 & 11.80 & 4.76 & 0.72 & 2.297 & 1.516 & 0.781 & 60.2 & 16.8 & 94.3 \\
CO$_2^*$ & 8 & 26.37 & 10.64 & 0.48 & 2.297 & 1.107 & 1.190 & 91.7 & 21.7 & 98.4 \\
H$_2$O & 26 & 6.62 & 8.05 & 0.32 & 2.077 & 1.249 & 0.828 & 76.9 & 10.8 & 96.3 \\
H$_2$O & 24.3 & 9.23 & 11.21 & 0.27 & 1.963 & 1.101 & 0.862 & 89.5 & 10.8 & 98.4 \\
\bottomrule
\end{tabular*}
\end{center}
The final column gives $100[A_0-A_{m,K}(t_{50,0})]/\Delta A_m$ using unrounded data. At a common time the nine pairs retain 90--99\% of the effect, with thermal and mechanical feedback still coupled. The fraction of control elongation removed is $E=\Delta A_m/(A_0-1)$ and $\Delta t=100(t_{50,K}/t_{50,0}-1)$. Dimensionless groups use cold-side properties. The intervals are 100--200~K for nitrogen and 513--850~K for water (see Fig.~4 for \CO{}). Unweighted least squares for $E=[1+(x_0/x)^b]^{-1}$ on all ten pairs gave $(x_0,b)=(2.511,1.371)$ for $x=\Pi_{\rm v}$ and $(4.168,1.640)$ for $x=\Pi_{\rm i}$.

\subsection*{Changing the comparison}
For 4~MPa nitrogen and 8~MPa \CO{}, $\Delta A_m$ increases from 0.716 to 0.781 while $E$ falls from 68.3\% to 60.2\% because the controls have different elongations. Across the nine reference pairs $\Delta A_m$ increases with $\Pi_{\rm v}$ at $c_0=0.50,0.55,0.60,0.65$. Some ranks exchange at 0.45 and 0.70.

\subsection*{Core sampling}
For the elongated cores the fluid and markers started from rest. We imposed thermal expansion in the first time step and retained viscous heating. Figure~3c uses $304^2$ cells to $5.4R_0$ with 60 inner cells per $R_0$. Figure~3e ($R_0=10$\mmu{}, $\delta=0.5$\mmu{}, aspect ratio 3) uses 90 per $R_0$, with $576^2$ cells to $7R_0$ for nitrogen and $456^2$ to $5.4R_0$ for water and \CO{}. For 4~MPa nitrogen at 20\mmu{}, $\Delta A_m$ at 1~ms was 0.6834 in the size series and 0.6981 in the pressure sweep (0.7163 at half contrast). Rescaling alone cannot establish accuracy.

For water we sampled histories every 2\mus{} to $c_0=0.35$, fields every 50\mus{} and markers every 100\mus{}. In Fig.~3a,b and Supplementary Fig.~\hyperlink{figureS5}{5a} we obtained density along the isobar, mirrored the field and interpolated bilinearly along 181 rays per quadrant. The step limit was 100~ns (50~ns at $2\mu$).

At 24.3~MPa we refined the water grid from $304^2$ to $456^2$ at fixed reference properties and a common 100~ns step limit. The first contour reversal shifted from 341 to 335\mus{}. At 600\mus{}, $(A_{1/2},A_m)$ changed from $(0.879,1.135)$ to $(0.874,1.148)$. The contour was oblate and the marked surface prolate on both grids.

\subsection*{How strongly does a water core overshoot?}
For water at 24.3~MPa, viscosity multipliers $0.5,1,2,4$ gave minimum $A_{1/2}$ of $0.650,0.874,1.018,1.098$ with capillarity and $1.161,1.216,1.300,1.320$ without. At 600\mus{} the $2\mu,\mu,\mu/2$ cores retained central fractions $0.5434,0.5481,0.5427$ (Supplementary Fig.~\hyperlink{figureS5}{5a},b). The three combinations of prolate and oblate shapes persisted at matched fractions 0.60, 0.55 and 0.50. At reference viscosity, halving or doubling $\kappa$ gave minima of $0.993$ and $0.729$. For the starred \CO{} case the minimum was $0.969$.

\clearpage\storysize\pdfbookmark[2]{Gradient coefficients}{subSupplementaryNote5continuedGradientcoefficients}
\section*{Supplementary Note 5 continued. Gradient coefficients}
\subsection*{From coexistence data to a constant gradient coefficient}
For a planar interface at coexistence, let $f(\rho,T)$ be the bulk Helmholtz free energy per unit volume and let $\rho$ denote mass density. The common tangent at the vapour and liquid densities $\rho_v$ and $\rho_l$ has slope $\mu_s$ (specific chemical potential) and intercept $-p_s$. The first integral of the equilibrium profile equation gives $\kappa(\partial_z\rho)^2/2=\Delta\omega$, where $\Delta\omega=f-\mu_s\rho+p_s$. Inverting the mechanical relation $\sigma_{\rm eq}=\int\kappa(\partial_z\rho)^2\dd z$ gives
\[
 \kappa_{\rm fit}(T)=\left[\frac{\sigma_{\rm eq}(T)}
 {\displaystyle\int_{\rho_v}^{\rho_l}\sqrt{2\Delta\omega(\rho,T)}\,\dd\rho}\right]^2 .
\]
We computed the common tangent with the Peng--Robinson equation of state and took $\sigma_{\rm eq}$ from the correlations of Mulero et al.\ in CoolProp 8.1.0. We retained temperatures more than 2~K above the triple point and averaged the resulting $\kappa_{\rm fit}(T)$ with equal weights. The spread reflects the choice of calibration temperature. It does not measure the uncertainty in transferring the coefficient to a single phase.

\sitable{coefficients}{Coexistence estimates and coefficients used for the cores}

\begin{center}
\small
\begin{tabular*}{.99\linewidth}{@{\extracolsep{\fill}}lrrrrrr@{}}
\toprule
& \multicolumn{4}{c}{$T/T_c$ at calibration} & & \\
\cmidrule(lr){2-5}
Fluid & 0.70 & 0.78 & 0.85 & 0.90 & Mean & Core input\\
\midrule
Nitrogen & 1.202 & 1.303 & 1.473 & 1.715 & 1.424 & 1.5\\
Water & 6.265 & 7.280 & 8.639 & 10.349 & 8.133 & 8.133\\
Carbon dioxide & --- & 1.384 & 1.518 & 1.722 & 1.541 & 1.541\\
\bottomrule
\end{tabular*}
\end{center}
All coefficients are in $10^{-17}\,\gradunit$. Means use unrounded estimates. For \CO{}, $0.70T_c$ lies below the triple point. The last column gives the inputs for Figs.~3 and 4.

For nitrogen, the Peng--Robinson estimate enters only the separate property survey in Supplementary Fig.~\hyperlink{figureS4}{4c}. The core calculations use $1.5$ in the units above, rounded from Benilov's diffuse-interface value of $1.5078$ obtained with the Enskog--Vlasov free energy at the triple point. We assume that each reference coefficient carries over to the single-phase layer. We used tabulated isobars for the water and \CO{} dynamics.

At equal gaps the common $\kappa$ cancels from the ratio of the steady \CO{} tensions, $\Gamma_8/\Gamma_{15}=G_8/G_{15}=7.13$ (main text, equation~(3)). The absolute stresses and the transient shape response still depend on $\kappa$.

For the starred entry in Supplementary Table~\ref{tab:fluids}, the attractive tail was the untruncated Lennard--Jones potential for $r\geq\sigma_{\rm LJ}$ and zero at smaller separations. With $\epsilon/k_B=195.2$~K, $\sigma_{\rm LJ}=3.941$~\AA{} and molecular mass $m=44.0095\times10^{-3}\,{\rm kg\,mol}^{-1}/N_A$, its kernel moment gives $\kappa=16\pi\epsilon\sigma_{\rm LJ}^{5}/(7m^2)=3.445\times10^{-17}\,\gradunit$. This sensitivity calculation is separate from the two-pressure test in Fig.~4.

\subsection*{Reference diffusion in the time step}
For nitrogen the reference thermal diffusivity and kinematic viscosity in Supplementary Note~\notelink{4} were $2.4\times10^{-7}$ and $2.0\times10^{-7}$~m$^2$\,s$^{-1}$. For water and \CO{} we used 1.15 times the respective tabulated maxima. The explicit residual restores the variable properties. We limited $h_n\max(|u_s|,|u_z|)/\Delta x_{\min}$ to 0.25 for D1--D4 and 0.36 for the elongated cores.

\subsection*{Predicting across fluids}
Five of the nine reference pairs belong to one nitrogen series. Fitting $E(\Pi_{\rm v})$ to the four water and \CO{} reference pairs and extrapolating to nitrogen gives a maximum discrepancy of about 28 percentage points. The fit in Supplementary Fig.~\hyperlink{figureS4}{4b} describes these paths and does not establish universality.

\subsection*{Property estimates}
At $p/p_c=1.18$, $T_C/T_c=0.792$ and $T_H/T_c=1.585$, the force scales $\kappa G$ underlying Supplementary Fig.~\hyperlink{figureS4}{4c} range from 19.5~pN for nitrogen to 190.6~pN for water. Intermediate values (pN) are 22.4 (argon), 26.3 (oxygen), 29.4 (methane), 55.6 (\CO{}), 80.6 ($n$-heptane) and 127.0 ($n$-dodecane). We used tabulated properties and $\kappa$ from subcritical tensions. Paths and models may differ from those in Supplementary Table~\ref{tab:fluids}.

\clearpage\storysize\pdfbookmark[1]{Note 6. What a density moment measures}{note6}
\section*{Supplementary Note 6. What a density moment measures}

We binned the density in $s$ and $|z|$ at 0.5~nm intervals, where $s$ is the cylindrical radius and $r^2=s^2+z^2$. With $\rho_b$ the volume average over $2.6R_0<r<3.1R_0$, we defined
\[
 \omega_j=\max(\rho-\rho_b,0)^j,\qquad
 w_j^2=\frac{2\int_{r<2.5R_0} z^2\omega_j\,\dd V}{\int_{r<2.5R_0} s^2\omega_j\,\dd V}.
\]
A spherical profile gives $w_j=1$. Increasing $j$ gives more weight to the dense centre.

A 120~K argon core ($R_0=12$~nm, shape as in Methods) warmed in 240~K fluid at a target pressure of 6.30~MPa. Each system contained about 2.12 million atoms. We thermostatted only the outer 5~nm.

\sitable{molecular}{Sensitivity of the argon comparison}
We measured $w_2$ about the fixed box centre in three independent double-precision MD trajectories (Supplementary Fig.~\hyperlink{figureS4}{4d}). The table gives root-mean-square errors of the continuum curves relative to the MD mean at 131 correlated times (0--2.60~ns, every 20~ps). Only capillarity varies within each row. A dash marks an uncomputed case.

\begin{center}
\small\renewcommand{\arraystretch}{1.20}
\begin{tabular*}{.963\linewidth}{@{\extracolsep{\fill}}lrrr@{}}
\toprule
Inputs & No capillarity & Configurational & Total \\
\midrule
Original & 0.240 & 0.273 & 0.217 \\
Revised viscosity & 0.252 & 0.252 & 0.195 \\
Revised viscosity and matched profile & 0.263 & --- & 0.134 \\
\bottomrule
\end{tabular*}
\end{center}
We fixed the original continuum curves before inspecting the MD histories, using properties of the same force field and scaling time by $(24~{\rm nm}/20\mmu{})^2$. The planar coefficients, 7.383 (configurational) and 6.268 (including the opposing kinetic term) in $10^{-18}\,\gradunit$, differ from the coexistence estimate in Fig.~2c. Both retrospective comparisons use an independently measured viscosity of 36.15\,$\upmu$Pa\,s at 155~K. With the total coefficient, projecting the mean initial MD density onto the isobar reduced the error from 0.195 to 0.134.

\subsection*{Water in a molecular model}
We simulated 507~K cores in 840~K water using 0.36--1.37 million rigid TIP4P/2005 molecules, a 2~fs step, particle-mesh Ewald electrostatics and a 4.5~nm thermostatted outer shell. We sampled both moments about the moving core centre every 50~ps. At 16.1~MPa we followed two 16~nm cores for 900~ps and one 20~nm core for 1,300~ps. The single 16~nm trajectory at 45~MPa lasted 650~ps.

Across all four trajectories $w_2$ stayed above unity. Only two trajectories had $w_4<1$, each in its last two samples (one 16~nm core and the 20~nm core at 16.1~MPa, Supplementary Fig.~\hyperlink{figureS2}{2}). The apparent reversal depends on the weight and observation window. These initial states differ from those in Fig.~3, and neither moment tracks a surface.

\paperfigure{%
  \hypertarget{figureS2}{}%
  \includegraphics[width=180mm]{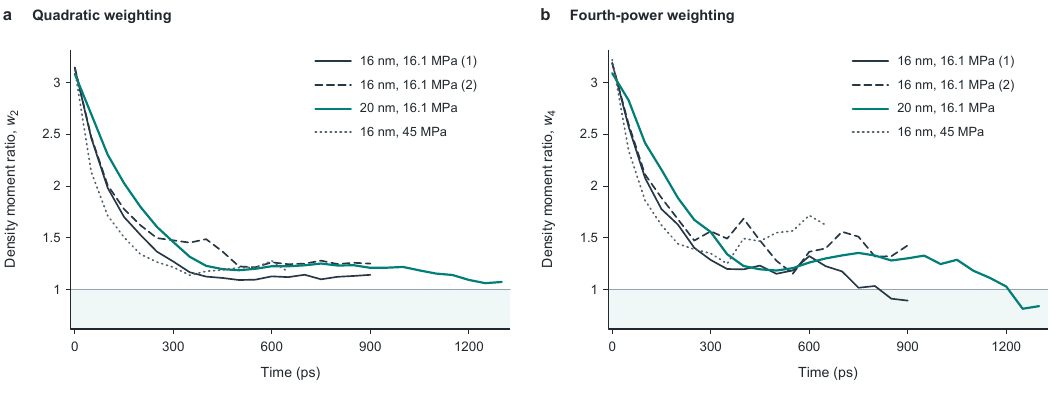}%
}{%
\textbf{Supplementary Fig. 2 \textbar\enspace Molecular shape depends on the density weight.}
The same four water trajectories are shown with quadratic (\textbf{a}) and fourth-power (\textbf{b}) weighting. Lines join successive samples. Shading marks a moment ratio below unity. Numbers in parentheses distinguish the two 16 nm runs at 16.1 MPa.%
}

\newgeometry{top=19mm,bottom=17mm,left=17mm,right=17mm,headheight=14pt,headsep=12pt,footskip=26pt}
\storysize\pdfbookmark[1]{Note 7. Relative motion and composition}{note7}
\section*{Supplementary Note 7. Relative motion and composition}
\subsection*{Gravity and the location of the core}
For nitrogen at 4~MPa (100--200~K, initial width $0.025D$), we compared $\kappa=0$ and $1.50\times10^{-17}\,\gradunit$ at $g_\oplus=9.80665$~m\,s$^{-2}$. We used a tabulated isobar and computed advection relative to a moving $640^2$ grid spanning the full meridional domain. To account for settling we compared shapes at $(\max_{\boldsymbol x}\rho-\rho_H)/(\rho_C-\rho_H)=0.5$.

At diameters of 10, 20, 40 and 80\mmu{}, capillarity reduced material elongation by 60.0, 58.2, 40.2 and 34.4\%, respectively. Times to half contrast changed by $+12.4,+12.3,+7.1,-1.0$\%. For the 80\mmu{} pair, the small time difference is sensitive to numerical error. At 12.8~ms, before either core reached half contrast, adjacent markers were up to $0.47R_0$ apart with capillarity and $0.82R_0$ without, limiting local shape resolution.

\sitable{gravity}{Buoyancy scales for the carbon dioxide test}
For $\Delta\rho=\rho_C-\rho_H$, the ratio of the hydrostatic variation $\Delta\rho\,|\boldsymbol g|D$ to the capillary pressure scale $\kappa G/D^2$ is $B_g=(D/D_g)^3$, where $D_g=[\kappa G/(\Delta\rho\,|\boldsymbol g|)]^{1/3}$. We evaluate $B_g$ at $D=20$\mmu{} (Supplementary Note~\notelink{8}).
\begin{center}\small
\renewcommand{\arraystretch}{1.10}
\begin{tabular*}{.98\linewidth}{@{\extracolsep{\fill}}lrrrrr@{}}
\toprule
Path & $\Delta\rho$ (kg\,m$^{-3}$) & $\kappa G$ (pN) & $D_g(g_\oplus)$ ($\upmu$m) & $B_g(g_\oplus)$ & $B_g(10^{-3}g_\oplus)$\\
\midrule
8 MPa  & 636.09 & 13.62 & 12.97 & 3.66 & 0.00366\\
15 MPa & 330.58 & 1.91 & 8.38 & 13.57 & 0.01357\\
\bottomrule
\end{tabular*}
\end{center}
After subtraction of the ambient hydrostatic pressure, the buoyancy force density is $(\rho-\rho_H)\boldsymbol g$. Under $D\mapsto sD$, $t\mapsto s^2t$, the other force densities in the reduced equations scale as $s^{-3}$, so similarity requires $\boldsymbol g\mapsto\boldsymbol g/s^3$. Increasing $D$ tenfold at $10^{-3}g_\oplus$ restores the terrestrial pressure ratio at the original diameter. This ratio determines neither a settling speed nor a threshold for loss of the ordering.

\subsection*{A transverse flow}
For a 20\mmu{} nitrogen core at 4~MPa in transverse flow (0.0947~m\,s$^{-1}$ after projection), both three-dimensional simulations used identical mesh refinement criteria (minimum spacing 0.107\mmu{}) on a symmetric quarter domain. We measured the rear marker's streamwise indentation from the downstream extremum in the equatorial plane. At 1~ms capillarity reduced this depth from 7.96 to 3.05\mmu{} (Supplementary Fig.~\hyperlink{figureS3}{3a}).

\subsection*{What the pure-fluid comparison excludes}
Of 277 spray records (Supplementary Fig.~\hyperlink{figureS3}{3b}), 258 exceed the pure-fuel critical pressure and span all three reported regimes. The other 19 concern classical evaporation of $n$-heptane. Ambient pressure alone fixes neither local composition nor relative gas speed. The regime labels cannot identify the source of tension. Pure \CO{} removes the compositional ambiguity.
\paperfigure{%
  \hypertarget{figureS3}{}%
  \includegraphics[width=180mm]{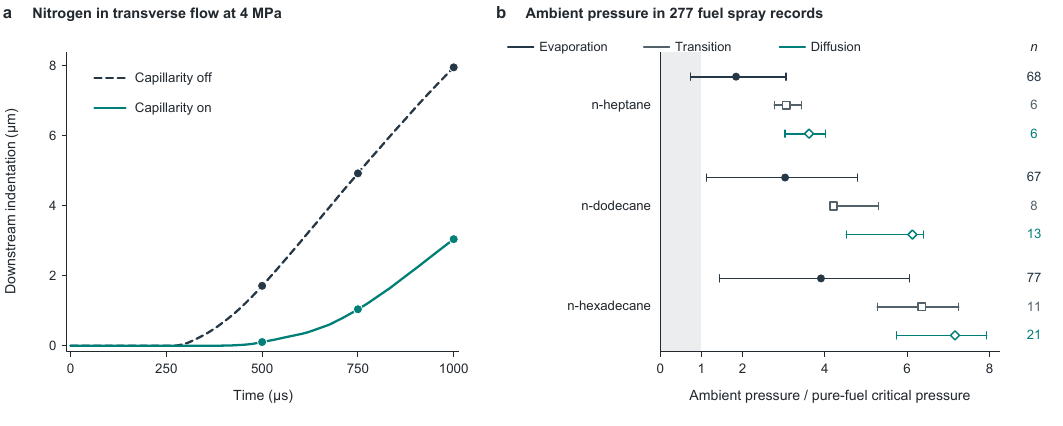}%
}{%
\textbf{Supplementary Fig. 3 \textbar\enspace Flow and composition affect the interpretation of shape.}
\bpanel{a} Downstream indentation in a simulated nitrogen crossflow.
\bpanel{b} Ranges and medians of ambient pressure relative to the pure-fuel critical pressure. Counts use the classifications of Crua, Manin and Pickett, \href{https://doi.org/10.1016/j.fuel.2017.06.091}{\emph{Fuel} \textbf{208}, 535--548 (2017)}. Statistics calculated from their \href{https://researchdata.brighton.ac.uk/id/eprint/29/}{archived data} (CC BY-NC-ND 4.0). Shading marks pressures below the reference value.%
}
\restoregeometry

\clearpage\storysize\pdfbookmark[1]{Note 8. Thermal stress and layer width}{note8}
\section*{Supplementary Note 8. Thermal stress and layer width}
\subsection*{Why a change of size alone cannot separate the stresses}
In a stationary isobaric layer, consider a thermal stress of Burnett order with magnitude $C_B\mu^2(\partial_zT)^2/(\rho T^2)$ and constant dimensionless $C_B$. Denote its integral by $\Gamma_B^{\rm scale}$. For monotone heating from $T_a$ to $T_b$, $\dd z=\lambda\,\dd T/|q|$. The common heat flux cancels in the ratio to the square-gradient prediction (main text, equation~(3)). With $\rho_T=(\partial\rho/\partial T)_p=-\rho\beta$,
\begin{equation}
 \Gamma_B^{\rm scale}=C_B|q|\int_{T_a}^{T_b}\frac{\mu^2}{\rho T^2\lambda}\,\dd T,\qquad
 \frac{\Gamma_B^{\rm scale}}{\Gamma_{\rm out}}=
 \frac{C_B}{\kappa}
 \frac{\displaystyle\int_{T_a}^{T_b}\mu^2/(\rho T^2\lambda)\,\dd T}
      {\displaystyle\int_{T_a}^{T_b}\rho_T^2/\lambda\,\dd T}.
\end{equation}
At fixed endpoint temperatures both local stresses scale as the inverse gap squared and both integrals as the inverse gap. Shifting the temperature interval changes the two weights differently. A large expansion coefficient enhances the capillary weight.

\sitable{thermal}{Illustrative thermal-stress scales}
We chose $C_B=3$ to compare paths on the same scale. The last column is $100\Gamma_B^{\rm scale}/\Gamma_{\rm out}$, evaluated with the property tables of the pure fluids. We used the tabulated expansion coefficient, integrated by the trapezoidal rule on each temperature grid and interpolated the properties linearly at the endpoints. The units of $\kappa$ are $10^{-18}\,\gradunit$.

\begin{center}
\small\renewcommand{\arraystretch}{1.14}
\begin{tabular*}{.95\linewidth}{@{\extracolsep{\fill}}lrrrrr@{}}
\toprule
Fluid & Pressure (MPa) & $T_a$ (K) & $T_b$ (K) & $\kappa$ & Ratio (\%) \\
\midrule
Carbon dioxide & 8.0 & 293.15 & 333.15 & 15.41 & 1.09 \\
Carbon dioxide & 15.0 & 291.15 & 335.15 & 15.41 & 19.22 \\
Water & 24.3 & 513 & 850 & 81.33 & 5.32 \\
Nitrogen & 4.0 & 100 & 200 & 15.00 & 18.82 \\
Argon & 5.2 & 120 & 240 & 6.11 & 13.85 \\
Argon & 5.2 & 120 & 240 & 7.36 & 11.50 \\
\bottomrule
\end{tabular*}
\end{center}

The two argon entries test sensitivity to $\kappa$ along the same isobar. They use reference properties of argon. For Fig.~2 we measured the properties of the truncated molecular model and used its equilibrium coefficient of 7.28 in the same units.

\subsection*{Why the two carbon dioxide paths differ}
For the first two rows, $\int\lambda\,\dd T=H|q|$ is 2.222 and 3.763 W\,m$^{-1}$, respectively. Multiplying by the density integral and the common $\kappa$ yields $H\Gamma_{\rm out}=\kappa G$ of 13.62 and 1.91 pN. In equal gaps the flux ratio (8 MPa to 15 MPa) is 0.590 and the tension ratio is 7.13. The density integral is 12.1 times as large at 8 MPa, outweighing the lower flux. For the imposed error-function profiles of equal initial width, the planar integral is instead $\Gamma_i=\kappa(\Delta\rho)^2/(\sqrt{2}\,\delta)$, giving a ratio of 3.70. Neither ratio determines the transient aspect ratios.

\subsection*{Millimetre-scale cells}
For the three cells of Fruton et al.\ (main text, ref.~3), we inferred a 5~mm depth from the relation between frequency and thermal expansion. With the untruncated tail of Supplementary Note~\notelink{5}, $\int\kappa(\partial_z\rho)^2\,\dd z$ ranged from $1.7\times10^{-11}$ to $1.0\times10^{-9}$~N\,m$^{-1}$. The equilibrium coefficient ($1.695\times10^{-17}\,\gradunit$, mean at 230, 250, 270 and 290~K) reduced each estimate by 51\%. Separate changes in partition, cutoff, depth (4 or 6~mm), pressure ($\pm0.02$~MPa) or mean temperature ($\pm0.1$~K) and a linear temperature profile had smaller effects.

\subsection*{Implications for the proposed experiment}
The ratio in Supplementary Table~\ref{tab:thermal} scales linearly with $C_B$. Its sign and magnitude in a dense fluid require independent information. Other second-order terms can contribute. These estimates cannot bound transient shape errors or identify the kinetic signal in argon. Both flux and density evolve as a core warms. Figure~4 compares two models. Shape alone cannot isolate the reversible stress.

\clearpage\textsize\pdfbookmark[1]{Note 9. Comparing shape histories}{note9}
\section*{Supplementary Note 9. Comparing shape histories}
\subsection*{Size and material properties}
The 2, 20 and 200\mmu{} nitrogen cores gave $A_{m,0}=2.290136$ and $A_{m,K}=1.606761$ at 10\mus{}, 1~ms and 100~ms, respectively. At 10\mus{} the 20\mmu{} reduction was only 0.002387. At equal $t/D^2$, aspect ratios agreed within $10^{-6}$ in each model despite viscous heating. Comparing all 513 corresponding markers with the 20\mmu{} case at $\tau=0,0.25,0.5,0.75,1$ (Fig.~3c) gave a maximum Euclidean separation below $1.3\times10^{-6}$ in $\boldsymbol x/R_0$.

The ten pairs in Supplementary Table~\ref{tab:fluids} give root-mean-square fit residuals of 5.83 and 9.17 percentage points for $\Pi_{\rm v}$ and $\Pi_{\rm i}$ (5.98 and 9.58 excluding the starred pair). The separate property survey in panel \textbf{c} uses no shape trajectories.

\subsection*{Molecular comparison}
For the three argon cores (Supplementary Table~\ref{tab:molecular}) we checked impulse every 5~fs and sampled isotropic and deviatoric pair terms every 20~ps. Across two windows, three time intervals and two smoothing lengths, all twelve paired 95\% intervals for the molecular minus model deviatoric projection included zero. Their widths preclude quantitative attribution of the shape change.

\paperfigure{%
  \hypertarget{figureS4}{}%
  \includegraphics[width=180mm]{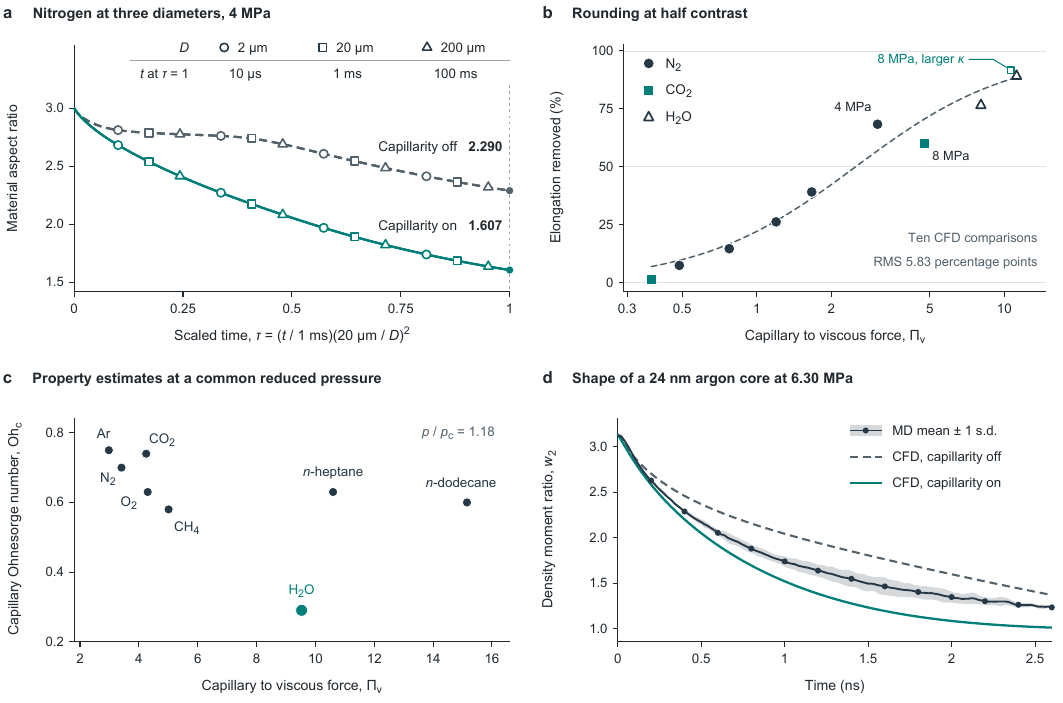}%
}{%
\textbf{Supplementary Fig. 4 \textbar\enspace Geometric similarity and the influence of fluid properties.}
\bpanel{a} Aspect ratio of a material surface. Staggered markers distinguish three superposed nitrogen trajectories for each model.
\bpanel{b} Fraction of control elongation removed at half central contrast. The dashed curve is a descriptive fit. The open square uses the larger of two gradient coefficients for \CO{} at 8 MPa.
\bpanel{c} Separate property estimates for eight fluids at matched reduced pressure and temperature limits. Each symbol describes a thermal path. The horizontal axis is logarithmic in \textbf{b} and linear in \textbf{c}.
\bpanel{d} Shape from the second moments of squared density excess in argon. Shading spans one sample standard deviation about the mean of three MD trajectories. The continuum model uses the original profile and the total planar stress coefficient.%
}

\clearpage\storysize\pdfbookmark[2]{Recovery in water}{subSupplementaryNote9continuedRecoveryinwater}
\section*{Supplementary Note 9 continued. Recovery in water}
At 600\mus{} the control in Fig.~3d gives $A_{1/2}=1.617$. Matching the central contrast of the core with capillarity ($c_0=0.548106$) gives $A_{1/2}=1.652$ at 535.08\mus{} by linear interpolation.
\sitable{recovery}{Timing and extent of recovery}
Entries give theory then $384^2$ results (Supplementary Table~\ref{tab:crossings}). Each $Z_{1/2}$ was higher 50\mus{} before and after its minimum. Recovery was assessed retrospectively. No pair crossed twice. All three controls stayed positive.
\begin{center}\small
\renewcommand{\arraystretch}{1.1}
\begin{tabular*}{.98\linewidth}{@{\extracolsep{\fill}}lrrr@{}}
\toprule
Case & Time of minimum ($\upmu$s) & $\min Z_{1/2}$ & Rise by end of record\\\midrule
D1, reference & 312 / 336 & $-0.428$ / $-0.390$ & 0.415 / 0.376\\
D2, $2\mu$ & 464 / 568 & $-0.041$ / $-0.026$ & 0.035 / 0.021\\
D3, $2\lambda$ & 353 / 368 & $-0.332$ / $-0.316$ & 0.245 / 0.231\\
D4, $\kappa/2$ & 519 / 566 & $-0.178$ / $-0.159$ & 0.147 / 0.128\\\bottomrule
\end{tabular*}
\end{center}
\paperfigure{%
  \hypertarget{figureS5}{}%
  \includegraphics[width=180mm]{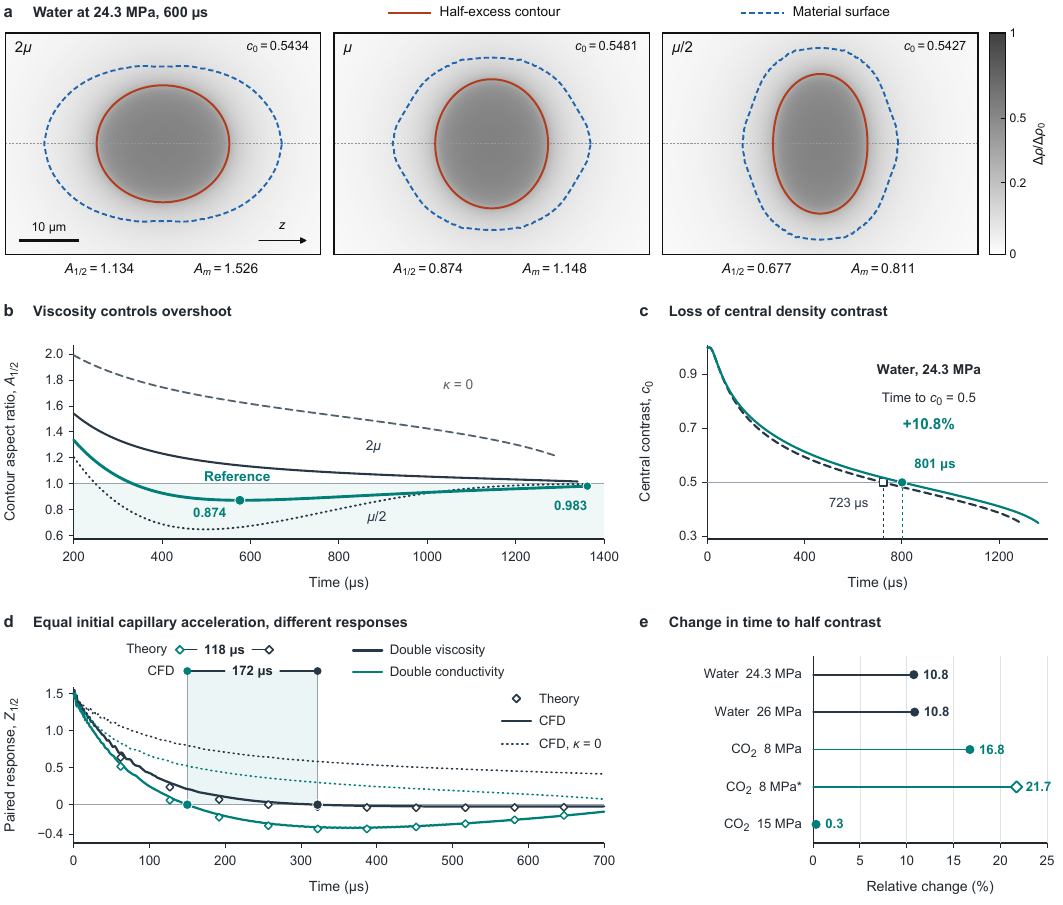}%
}{%
\textbf{Supplementary Fig. 5 \textbar\enspace Shape reversal and thermal evolution in a single phase.}
\bpanel{a} Initially identical water cores at 600\mus{} with viscosities $2\mu(T)$, $\mu(T)$ and $\mu(T)/2$ from left to right. All sections share a spatial scale. Grey levels encode $c^{0.7}$ as in Fig.~3a. The solid line marks $c=c_0(t)/2$ and the dashed line follows the particles initially on this contour. Both surfaces are prolate at $2\mu$ and oblate at $\mu/2$. At $\mu$ only the density contour is oblate.
\bpanel{b} Half-excess contour aspect ratio after the initial contraction. Shading marks oblate shapes. The reference minimum occurs at 576\mus{}.
\bpanel{c} At the reference viscosity, $c_0$ falls to 0.5 at 801\mus{} with capillarity (solid) and 723\mus{} without it (dashed).
\bpanel{d} Separate $\pm1\%$ perturbations of a sphere. Diamonds sample the radial theory. Lines show nonlinear calculations. Spans compare the first sign changes of the paired response.
\bpanel{e} Change relative to each control without capillarity. The asterisk marks the larger \CO{} coefficient.%
}
\newgeometry{top=19mm,bottom=17mm,left=18mm,right=18mm,headheight=14pt,headsep=12pt,footskip=26pt}
\storysize\pdfbookmark[1]{Note 10. Conditions for reversal}{note10}
\section*{Supplementary Note 10. Conditions for reversal}
\subsection*{Which parameters survive the rescaling?}
For the reduced model in Methods, use $D$, $D^2/\alpha_C$, $\alpha_C/D$ and $\rho_C\alpha_C^2/D^2$ as units of length, time, velocity and mechanical pressure. Here $C$ and $H$ denote cold and hot states. With the tension scale $\kappa G/D$, the inertial and viscous time estimates are $t_K=D^2\sqrt{\rho_C/(\kappa G)}$ and $t_\mu=\mu_C D^2/(\kappa G)$. Thus $t_d/t_K=\sqrt{\Pi_{\rm i}}$ and $t_d/t_\mu=\Pi_{\rm v}$. The diameter cancels in each ratio.

Let $\theta=(T-T_C)/(T_H-T_C)$, $d=\rho/\rho_C$, $q=(\rho-\rho_H)/\sqrt G$, $L=\lambda/\lambda_C$, $C_p^*=\rho c_p/(\rho c_p)_C$ and $M=\mu/\mu_C$. Put $\mathsf S=\nabla\bu+(\nabla\bu)^\top-\tfrac23(\nabla\cdot\bu)\I$. In dimensionless variables,
\begin{align}
 C_p^* D_t\theta&=\nabla\cdot(L\nabla\theta),\qquad
 \nabla\cdot\bu=-(\partial_\theta\ln d)D_t\theta,\\
 d D_t\bu&=-\nabla\pi+
 \frac{\Pi_{\rm i}}{\Pi_{\rm v}}\nabla\cdot(M\mathsf S)
 -\Pi_{\rm i}(\nabla^2q)\nabla q .
 \label{eq:scaledregime}
\end{align}
Here $\Pi_{\rm i}/\Pi_{\rm v}=\mu_C/(\rho_C\alpha_C)$, and the capillary term follows by absorbing $\nabla(\kappa\rho\nabla^2\rho)$ into the pressure. Changing the size preserves these equations for fixed functions $d,q,L,C_p^*,M$ and similar initial and boundary conditions. Changing $M(\theta)$ at fixed $\mu_C$ can change both the magnitude and the spatial distribution of viscous stress at the same two control parameters.

A second distinction concerns the initial profile. Let $\rho=\rho_H+\Delta\rho F(z/\delta)$ on a planar cut, where $\Delta\rho=\rho_C-\rho_H$. Substitution into the gradient integral gives
\begin{equation}
 \frac{\Gamma_i D}{\rho_C\alpha_C^2}
 =\Pi_{\rm i}\,\frac{(\Delta\rho)^2}{G}\,\frac D\delta
 \int_{-\infty}^{\infty}[F'(s)]^2\dd s ,
 \qquad
 (\Delta\rho)^2=\left(\int_{T_C}^{T_H}\sqrt{\lambda}\,
 \frac{-\rho_T}{\sqrt{\lambda}}\,\dd T\right)^2\le G .
\end{equation}
The inequality is Cauchy--Schwarz with $G$ defined in the main text. The initial stress also depends on the imposed profile and relative thickness. A steady conducting layer supplies a useful scale for a warming core without fixing its initial tension.

\subsection*{Defining the observation window}
Let $c_0(t)=[\rho(0,t)-\rho_H]/(\rho_C-\rho_H)$ and stop at its first passage through $c_*=0.50$. For each regular surface $j$ of a nearly spherical core, write $A_j=1+\epsilon Z_j+O(\epsilon^2)$, with positive $\epsilon$ denoting initial elongation along the axis. The difference between the axial and equatorial values of $P_2$ gives the factor $3/2$ in $Z_j$. In this note we classify the sign of the linear response. For the elongated water core of Fig.~3a,b,d, we instead use the measured aspect ratio directly.

\subsection*{Directional ordering in a conducting core}
Consider pure conduction with positive isobaric conductivity $\lambda(T)$ and volumetric heat capacity $\rho(T)c_p(T)$. The Kirchhoff variable $\psi=\int_{T_C}^{T}\lambda(s)\,\dd s$ increases with $T$ and satisfies $\partial_t\psi=\alpha(\psi)\nabla^2\psi$, where $\alpha=\lambda/(\rho c_p)$. Let $\mathcal R$ exchange the axial coordinate $z$ and a transverse coordinate $x$. Assume reflection symmetry in each coordinate, a domain and thermal boundary data invariant under $\mathcal R$, and an initially colder axial sector, $\psi\leq\psi_{\mathcal R}\equiv\psi\circ\mathcal R$ for $z\geq |x|$. For smooth solutions the difference $w=\psi_{\mathcal R}-\psi$ obeys
\[
 \partial_t w-\alpha(\psi_{\mathcal R})\nabla^2w
 =\left[\int_0^1\alpha'(\psi+s w)\,\dd s\right](\nabla^2\psi)\,w .
\]
The difference vanishes on $z=\pm x$. With common fixed boundary temperature or a common far-field limit, the parabolic comparison principle preserves $w\geq0$ for uniformly positive diffusivity and bounded coefficients. Where density decreases with temperature, the axial density therefore remains at least as large as the transverse density at equal radius. Thermal expansion can advect heat even at $\kappa=0$.

For the water calculations in Fig.~3a,b,d, we evaluated
\[
 \mathcal D(r,t)=
 \frac{\rho(0,0,r,t)-\rho(r,0,0,t)}{\rho_C-\rho_H}
\]
in Cartesian coordinates $(x,y,z)$, with $\rho_C$ and $\rho_H$ the initial cold and ambient densities. We converted the stored temperatures to density on the 24.3~MPa isobar before linearly interpolating the first row and column of cell centres to the same radius. To check contour thresholds, we normalised each profile by the instantaneous central excess after subtracting $\rho_H$. Between successive knots of the two inverse profiles, both intercepts are affine functions of threshold. Their ratio has no strict interior extremum, so evaluating their combined knots and the two endpoints bounds the ratio over the full 25--75\% interval of the interpolated profiles.

At 600\mus{} and 10\mmu{}, $\mathcal D$ was $+0.323$ without capillarity and $-0.171$ with it. The signs persisted from 8 to 12\mmu{}. The contour ratios spanned 1.484--1.689 and 0.865--0.894, respectively. On a $304^2$ grid with capillarity they spanned 0.870--0.899.
\restoregeometry

\clearpage\textsize\pdfbookmark[2]{Two crossing criteria}{subSupplementaryNote10continuedTwocrossingcriteria}
\section*{Supplementary Note 10 continued. Two crossing criteria}
\subsection*{Material surface}
Write $R_m(t)$ for the base radius of the marked particles and $b_m(t)$ for the amplitude of their quadrupolar displacement. They obey $\dot R_m=U(R_m,t)$ and $\dot b_m=U'(R_m,t)b_m+u(R_m,t)$ with $b_m(0)=a_i>0$. The positive stretch factor $J_m(t)=\exp[\int_0^t U'(R_m(s),s)\dd s]$ gives
\begin{equation}
 \frac{\dd}{\dd t}\left(\frac{b_m}{J_m}\right)=\frac{u(R_m,t)}{J_m},
 \quad I_m(t)=-\frac{1}{a_i}\int_0^t \frac{u(R_m(s),s)}{J_m(s)}\dd s,
 \quad Z_m(t)=\frac{3a_iJ_m(t)}{2R_m(t)}[1-I_m(t)] .
\end{equation}
Thus the relevant velocity is integrated along the marked trajectory, with a weight set by the radial expansion of the base state.

\subsection*{Contour at half the instantaneous central excess}
Use the thermal potential $\psi$ and the amplitude $y=ga$ of Methods, with $g=\partial_r\bar\psi$. For known base profiles the thermal equation has the form
\begin{equation}
 \partial_t y=\mathcal L_t y+gu,\qquad
 \mathcal L_t=\bar\alpha\Delta_2-U\partial_r+
 \bar\alpha_\psi\Delta_0\bar\psi .
\end{equation}
Let $\mathcal U(t,s)$ propagate the homogeneous equation with regularity at the centre and zero perturbation at the far boundary. Variation of constants separates the effect of initial shape from the velocity contribution,
\begin{equation}
 y=y_p+y_u,\qquad
 y_p=\mathcal U(t,0)[g_i a_i],\qquad
 y_u=\int_0^t\mathcal U(t,s)[g(\cdot,s)u(\cdot,s)]\dd s .
\end{equation}
For positive thermal diffusivity bounded away from zero, a regular base state and non-negative, nontrivial $g_i a_i$, the parabolic comparison principle gives $y_p>0$ in the interior for $t>0$. The regular quadrupole vanishes at the centre. Hence there is no first-order perturbation to the threshold set by the central value. At the evolving half-excess radius $R_f(t)>0$, assume $g_f=g(R_f,t)>0$. Evaluating the two terms at this radius gives
\begin{equation}
 I_{1/2}=-\frac{y_u(R_f,t)}{y_p(R_f,t)},\qquad
 Z_{1/2}=\frac{3y_p(R_f,t)}{2R_f g_f}\,[1-I_{1/2}] .
\end{equation}
The response now samples a spatially distributed velocity through the heat propagator. The two surfaces start together but accumulate different contributions.

\subsection*{When does each response change sign?}
On a regular window $[0,t_*]$ with positive initial responses, both prefactors are positive. Continuity then gives
\begin{equation}
 \min_{0\le t\le t_*} Z_j(t)<0
 \quad\Longleftrightarrow\quad
 \max_{0\le t\le t_*} I_j(t)>1,\qquad j\in\{1/2,m\}.
 \label{eq:regimesign}
\end{equation}
Equality of the maximum to one denotes contact with zero. The maxima can occur at different times. These identities diagnose a coupled solution. They do not give an advance prediction from $\Pi_{\rm i}$ and $\Pi_{\rm v}$ alone, establish the order of crossings or imply a subsequent recovery.

\clearpage\textsize\pdfbookmark[2]{A conditional map}{subSupplementaryNote10continuedAconditionalmap}
\section*{Supplementary Note 10 continued. A conditional map}
\subsection*{Scanning two parameters with fixed property profiles}
We used water at 24.3 MPa, $T_C=513$ K, $T_H=850$ K, $R_0=10\mmu{}$ and $\delta/R_0=0.05$ with the radial initial condition in Methods. Multiplying $\kappa$ by $k$ and the entire viscosity curve by $m_\mu$ changes the coordinates to $(k\Pi_{\rm i}^0,k\Pi_{\rm v}^0/m_\mu)$, where the reference pair is $(9.23446,11.20887)$. We sampled 11 by 12 values spaced by factors of $\sqrt 2$. Each point is a solution of the linearised radial problem. At 512 intervals per initial radius the signs from the two cumulative responses agreed with those of the directly computed minima at all 132 points.

We compared 384 and 512 intervals per initial radius (maximum steps 0.6 and 0.4\mus{}, outer radius $6R_0$). At 22 points the classification differed or either minimum had magnitude below 0.05 on either grid. Refinement to 1,024 intervals (0.2\mus{}) identified six sensitive points. Across these grids a minimum changed sign or its magnitude at 1,024 intervals did not exceed the larger of 0.01 and its range. Crosses in Supplementary Fig.~\hyperlink{figureS6}{6a} retain these retrospective flags after refinement to 2,048 intervals.

Of the remaining 126 points, 43 showed neither reversal, 13 contour reversal alone and 70 both. This sample cannot exclude material reversal alone elsewhere.

\subsection*{Holding the control parameters and initial dissipation fixed}
For the middle triplet in Supplementary Table~\ref{tab:viscosity}, the scaled law is $1.8\mu_{\rm water}(T)$. The cold and hot endpoint viscosities are 209.87 and 60.44\,$\upmu{\rm Pa\,s}$ in all three laws. Each has $(\Pi_{\rm i},\Pi_{\rm v})=(9.23,6.23)$ and $\mu_{\rm eff}=73.54\,\upmu{\rm Pa\,s}$. We selected this triplet for display after inspecting all nine cases. Its three profiles gave three different outcomes in the same window. We imposed these profiles to isolate the effect of redistributing viscosity.

\sitable{triplet}{Two responses at the same initial effective viscosity}
Minima and first downward crossings use the linear solutions at 2,048 intervals per initial radius. A dash indicates that the response remained positive until $c_0=0.50$. The two minima were taken independently.

\begin{center}\small
\renewcommand{\arraystretch}{1.12}
\begin{tabular*}{.98\linewidth}{@{\extracolsep{\fill}}lrrrr@{}}
\toprule
Viscosity law & $\min Z_{1/2}$ & $\min Z_m$ & Contour ($\upmu$s) & Material ($\upmu$s)\\\midrule
Cold side enhanced & $+0.073$ & $+0.471$ & --- & ---\\
Uniform rescaling & $-0.085$ & $+0.171$ & 204.6 & ---\\
Hot side enhanced & $-0.492$ & $-0.418$ & 105.1 & 122.0\\\bottomrule
\end{tabular*}
\end{center}
\paperfigure{%
  \hypertarget{figureS6}{}%
  \includegraphics[width=180mm]{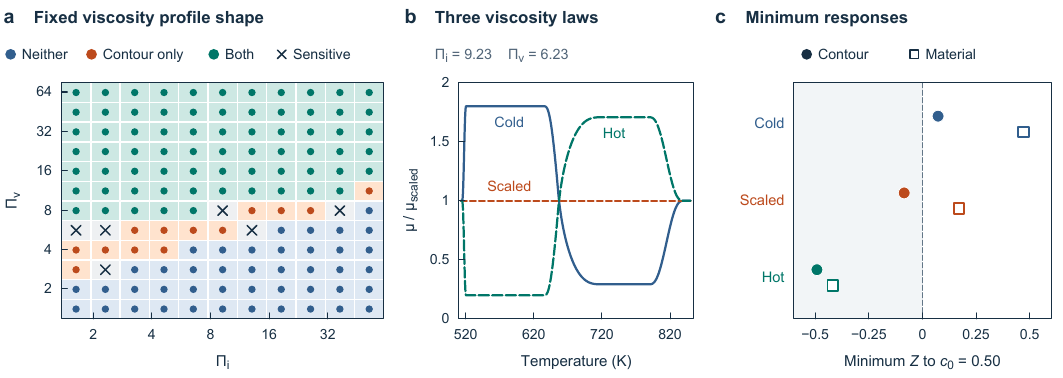}%
}{%
\textbf{Supplementary Fig. 6 \textbar\enspace Reversal depends on the distribution of viscosity.}
\bpanel{a} Near-spherical water cores with fixed normalised property profiles. Colours denote the responses that changed sign before the central contrast halved. Crosses indicate numerical sensitivity. Each cell represents one sampled point.
\bpanel{b} Viscosity relative to the uniformly scaled law. Cold and Hot denote enhancement towards the colder and hotter parts of the interval. Both end values and the initial dissipation-weighted viscosity agree across the three laws.
\bpanel{c} Minima of the contour (circles) and material (squares) responses at 2,048 intervals per radius. The two minima need not be simultaneous. Negative values indicate reversal within the chosen window.%
}

\clearpage\storysize\pdfbookmark[1]{Note 11. Ordering at finite deformation}{note11}
\section*{Supplementary Note 11. Ordering at finite deformation}
\subsection*{Motion of a half-excess intercept}
The half-excess contour can move while fluid particles at the same location remain at rest. For the low-Mach-number equations at fixed thermodynamic pressure, mass conservation and the temperature equation give
\begin{equation}
 Q=D_t\rho=-\frac{\beta}{c_p}
 \left[\nabla\cdot(\lambda\nabla T)+\Phi_\mu\right],\qquad
 \Phi_\mu=\boldsymbol{\tau}\mathbin{:}\nabla\bu .
\end{equation}
The finite-deformation calculations retain viscous heating. Suppose the ambient density $\rho_H$ is constant, the centre is fixed by symmetry, and the contour crosses each positive axis transversely. Write $X_j$ for the crossing on the axial or radial line $j=z,r$. Differentiating $\rho(X_j,t)=[\rho(0,t)+\rho_H]/2$ along that line, where the velocity is tangential to the line by symmetry, gives
\begin{equation}
 \dot X_j=u_j(X_j,t)+\frac{Q(0,t)/2-Q(X_j,t)}{\partial_j\rho(X_j,t)}.
 \label{eq:intercept}
\end{equation}
The centre velocity vanishes. The first term is advection. The second accounts for changes of both the local density and the threshold. The instantaneous logarithmic rate of the contour aspect ratio $A=X_z/X_r$ is $\dot X_z/X_z-\dot X_r/X_r$. For the marked material surface we use the ratio $M$ of maximum axial to radial extent. Equation~(\ref{eq:intercept}) does not require these extrema to coincide with the intercepts.

\subsection*{A sufficient condition for opposite orderings}
Evaluate each trajectory when it first reaches contrast $c$. Let $p=8,15$ label the two thermal paths and let $q=0,K$ denote omission or inclusion of capillarity. The difference $s_p^q=\ln(M_p^q/A_p^q)$ includes the migration of the density contour and the different definitions of extent. Define
\begin{equation}
 B=\ln\frac{A_8^0}{A_{15}^0},\qquad
 \mathcal D_p=\ln\frac{M_p^0}{M_p^K},\qquad
 \delta s_p=s_p^K-s_p^0 .
\end{equation}
Inserting $A=M\exp(-s)$ gives the identity
\begin{equation}
 \ln\frac{A_{15}^K}{A_8^K}
 =-B+\mathcal D_8-\mathcal D_{15}+\delta s_8-\delta s_{15}.
\end{equation}
Thus $B>0$ and $\mathcal D_8-\mathcal D_{15}>B+|\delta s_8|+|\delta s_{15}|$ suffice for $\Delta A^0<0<\Delta A^K$. The inequality allows either sign of the change in contour motion relative to the material surface. It is a diagnostic of the trajectories. The quantity $s_p^q$ alone cannot identify a radial displacement or a force.

\sitable{ordering}{Local contour and material shapes at matched contrast}
We interpolated each history at its first passage through $c_0=0.60$, giving $\Delta A^0=-0.12856$ and $\Delta A^K=+0.79646$. Times are in milliseconds. Logarithms and differences use unrounded data.
\begin{center}\small
\begin{tabular*}{.99\linewidth}{@{\extracolsep{\fill}}lrrrrrrrr@{}}
\toprule
Path & $t^0$ & $t^K$ & $M^0$ & $M^K$ & $A^0$ & $A^K$ & $\mathcal D_p$ & $\delta s_p$\\
\midrule
8 MPa  & 1.6210 & 1.9221 & 2.4171 & 1.6073 & 2.1809 & 1.2418 & 0.40805 & $+0.15513$\\
15 MPa & 0.3992 & 0.4002 & 2.7968 & 2.7764 & 2.0524 & 2.0383 & 0.00734 & $-0.00045$\\
\bottomrule
\end{tabular*}
\end{center}
In the control $M_{15}^0>M_8^0$ but $A_{15}^0<A_8^0$. With capillarity, $s_8^K-s_{15}^K=-0.05109$ offsets part of $\ln(M_{15}^K/M_8^K)=0.54662$. Relative to the control value $-0.20667$, however, the change reinforces the reversal. Hence $\ln(A_{15}^K/A_8^K)\simeq-0.06076+0.40071+0.15558=0.49553$. The logarithmic margin in the sufficient condition is $0.40071-0.21634=0.18437$.

On the retrospectively selected $0.55\le c_0\le0.70$ window, merging interpolation knots and auxiliary points gives 1,240 segments. On each, endpoint ranges bound positive factors in the ratios and total variation of $s_p$ along both histories from the common initial state bounds $|\delta s_p|$. We obtain $0.03673\le B\le0.06823$ to the precision shown, with $\mathcal D_8-\mathcal D_{15}>0.34502$ and variation bounds below 0.17428 and 0.00125. The logarithmic margin therefore exceeds 0.101 throughout the interpolated window. The optical margin in Supplementary Note~\notelink{12} measures a different error.

The control difference crosses zero near $c_0=0.50454$. At 0.50, the control gives $(t_8,t_{15})=(2.2099,0.5620)$~ms, $(A_8,A_{15})=(1.8628,1.8707)$ and $\Delta A=+0.00790$. With capillarity the corresponding values are $(2.5801,0.5637)$~ms, $(1.1007,1.8554)$ and $+0.75469$.

\clearpage\textsize\pdfbookmark[1]{Note 12. Optical recovery of the ordering}{note12}
\section*{Supplementary Note 12. Optical recovery of the ordering}
\subsection*{From a projection to a local density}
Let $z$ be the symmetry axis in the image and $x$ the transverse coordinate. For parallel straight rays let $\eta=n_{\rm opt}-n_H$ be the refractive-index excess. Integration along the viewing direction gives the optical path excess
\begin{equation}
 W(x,z)=2\int_{|x|}^\infty
       \frac{\eta(r,z)\,r}{\sqrt{r^2-x^2}}\dd r .
\end{equation}
For constant excess inside a cylinder of radius $R$, $W(x)/W(0)=\sqrt{1-x^2/R^2}$ inside the cylinder. Even an arbitrarily sharp edge then gives half the central path at $|x|=\sqrt{3}R/2$. The projected half-height need not track the local edge. For the diffuse cores we form the straight-ray inverse using 108 annuli with edges $r_j=jh$ and pixel centres $x_i=(i+1/2)h$, with $h=4/9$\mmu{}. With $(y)_+=\max(y,0)$ we solve
\begin{equation}
 \sum_j L_{ij}\widehat\eta_j(z)=\widehat W_i(z),\qquad
 L_{ij}=2\left[\sqrt{(r_{j+1}^2-x_i^2)_+}-\sqrt{(r_j^2-x_i^2)_+}\right].
\end{equation}
This upper triangular matrix has a positive diagonal. Applying its precomputed inverse is equivalent to solving from the outermost annulus inwards. The inversion is exact for ideal annular projections. Phase errors, refraction and diffraction can affect the recovered density.

\subsection*{Optical sampling and frame times}
We used 0.5\mmu{} slices and a $432^2$ grid spanning 96\mmu{}, neglecting backscattering and polarisation. Each pixel averaged $2\times2$ intensity samples. We averaged the complex field over four quadrants before extracting the phase, unwrapped each transverse profile inwards and divided by the vacuum wavenumber. We applied a Gaussian filter ($\sigma=0.50$\mmu{}) separately to the optical path excess before inversion and to the shadowgraph intensity relative to background. The centre lies between four pixels, so we estimated $\hat\rho(0,t)$ from the innermost pixel of the quadrant-averaged reconstruction. The inverse hyperbolic sine mapping in Fig.~4a was for display only.

The original four histories contain 3,263 records with fields every 250\mus{}. We repeated the runs on the same grid and isobars (maximum step 0.2\mus{}), selecting 39 frames per run at 8~MPa (450--2,350\mus{} every 50\mus{}) and 33 at 15~MPa (180--500\mus{} every 10\mus{}). At common times the changes in aspect ratio and central contrast were below 0.00436 and 0.00017, respectively.

\sitable{optical}{Optical and local aspect ratios}
In Fig.~4d the local histories use $c_0=0.60$. Both optical readouts use the same frame pairs and weights at $\hat c_0=0.60$. Phase ratios use the filtered path at half height. Differences use unrounded values.
\begin{center}\small
\renewcommand{\arraystretch}{1.13}
\begin{tabular*}{.96\linewidth}{@{\extracolsep{\fill}}llrrr@{}}
\toprule
Observable & Capillarity & $A_8$ & $A_{15}$ & $\Delta A$\\
\midrule
Local density & Omitted & 2.1809 & 2.0524 & $-0.1286$\\
 & Included & 1.2418 & 2.0383 & $+0.7965$\\
Projected phase & Omitted & 2.0044 & 2.0861 & $+0.0817$\\
 & Included & 1.2422 & 2.0724 & $+0.8302$\\
Reconstructed density & Omitted & 2.1629 & 2.0448 & $-0.1181$\\
 & Included & 1.2783 & 2.0313 & $+0.7530$\\
\bottomrule
\end{tabular*}
\end{center}
At the optical times the local contrasts at 8 and 15~MPa are 0.625 and 0.614. Times are 1.458 and 0.380~ms without capillarity, and 1.725 and 0.381~ms with it. Figure~4a,b shows single frames.

\subsection*{Why a dark rim is insufficient}
At $\hat c_0=0.60$ we located the darkest pixel within 30\mmu{} of the centre along each axis and fitted a parabola through it and its neighbours. At numerical aperture 0.45 and $+10$\mmu{} defocus, $\Delta A$ was $-0.602$ without capillarity and $+0.647$ with it. At 0.20 and $+20$\mmu{} both values were negative ($-2.185$ and $-0.120$, Supplementary Fig.~\hyperlink{figureS7}{7c}). Neither a threshold nor a dark rim determines the central density.

\clearpage\textsize\pdfbookmark[2]{Error in the ordering}{subSupplementaryNote12continuedErrorintheordering}
\section*{Supplementary Note 12 continued. Error in the ordering}
\subsection*{Position and timing errors}
Let $F$ denote local density excess relative to the ambient fluid. At a given instant let the recovered excess be $F+e$. If both crossings lie on the same branch and $|\partial_jF|\geq m_j>0$ between them, the mean value theorem gives
\begin{equation}
 |\widehat X_j-X_j|\leq b_j=
 \frac{\|e\|_\infty+|e(0)|/2}{m_j},\qquad
 |\widehat A-A|\leq\frac{b_z+A b_r}{X_r-b_r}\quad(b_r<X_r).
\end{equation}
The central error enters because the half-excess threshold changes. If $|A'(c)|\leq L$ and the contrast error is at most $\varepsilon_c$, comparing at the same nominal contrast incurs at most another $L\varepsilon_c$ plus interpolation error. Multiple crossings or a shallow gradient can make the bound uninformative.

For each model let $E_p(s)=|\widehat A_p(s)-A_p(s)|$ compare the reconstructed and local histories at the same numerical value $s$ of their respective contrasts. This definition includes the timing error. The triangle inequality shows that
\begin{equation}
 |\widehat{\Delta A}-\Delta A|\leq E_{15}+E_8,\qquad
 E_{15}+E_8<|\Delta A|\quad\Longrightarrow\quad
 {\rm sgn}\,\widehat{\Delta A}={\rm sgn}\,\Delta A .
\end{equation}
For the two simulated models we evaluated the margin $|\Delta A|-E_{15}-E_8$ at the union of all knots of the piecewise-linear histories in $[0.55,0.70]$. Within each segment, $\Delta A$ has constant sign so that $|\Delta A|$ is affine. The margin is concave there and attains a minimum at an endpoint. The minimum margins were 0.06405 without capillarity and 0.61589 with it. These margins apply to the baseline simulated histories. They provide no bound on the error of a real instrument.

\subsection*{Sensitivity of the reconstruction}
In four representative frames we separately halved the propagation step, halved the transverse grid spacing, increased the field of view and varied the treatment of the outer edge. The changes in reconstructed aspect ratio were below 0.00030 for those tests. With numerical apertures of 0.30, 0.45 and 0.65, the two differences retained opposite signs at 0.60. At 0.20, unreliable phase unwrapping prevented a usable crossing at 8~MPa with capillarity (Supplementary Fig.~\hyperlink{figureS7}{7c}).

We scaled the forward molar refractivity independently at each pressure by 0.97, 1 or 1.03 while holding the inverse calibration fixed. All nine combinations preserved the two signs at 0.60. The smaller difference ranged from $-0.191$ to $-0.043$. These imposed changes are sensitivity tests, with no claim that they bound the uncertainty of the refractivity at high density.

In a separate calculation we added independent Gaussian noise to each pixel of each phase exposure. At each standard deviation, 0.01 or 0.03 of the unit incident intensity, all 120 simulated sequences retained the signs at 0.60 (Supplementary Fig.~\hyperlink{figureS7}{7d}). At 3\% the differences ranged from $-0.13045$ to $-0.10713$ without capillarity and from $+0.74014$ to $+0.76524$ with it. Readings at 0.65 and 0.70 reuse these sequences. We used the known axis and centre and averaged four quadrants. Noise and calibration were tested separately. The test omits time offsets between channels, correlated noise, window aberrations, scattering by thermal fluctuations and departures from axial symmetry.

\subsection*{Changing the experimental scale}
The optical sensitivity tests hold the dynamics fixed. They do not test changes in $\kappa$. The calculation uses the 20\mmu{} core at zero gravity. Rescaling a density field changes the accumulated phase at fixed wavelength and the number of pixels across the layer. The hydrodynamic similarity therefore gives no corresponding guarantee for the reconstructed ordering. Settling along the symmetry axis can preserve axial symmetry while breaking reflection symmetry about the equatorial plane. In that case the upper and lower halves must be processed separately, with the centre tracked independently. A single side view would require further assumptions if axial symmetry were lost.
\clearpage\textsize\pdfbookmark[2]{Projection and frame selection}{subSupplementaryNote12continuedProjectionandframeselection}
\section*{Supplementary Note 12 continued. Projection and frame selection}
A shift of the half-height contour need not change its aspect ratio. Consider similar, concentric spheroids with refractive-index excess $\eta(r,z)=f(r^2/R^2+z^2/Z^2)$. Looking perpendicular to the symmetry axis, set $u=x^2/R^2+z^2/Z^2$ and $y=R\xi$ along the line of sight. Then
\[
 W(x,z)=\int_{-\infty}^{\infty} f(u+y^2/R^2)\,\dd y
       =R\int_{-\infty}^{\infty} f(u+\xi^2)\,\dd\xi .
\]
Each regular projected contour has aspect ratio $Z/R$. When successive layers have different aspect ratios, the axial and transverse intercepts need not shift in proportion.

In the simulated controls, straight-ray projection alone changes the sign of $\Delta A$ from $-0.167$ to $+0.064$ (Supplementary Fig.~\hyperlink{figureS7}{7a}). Here we use the same interpolation weights for all readouts of each trajectory. At the optically selected times, the local contrasts are about 0.625 at 8~MPa and 0.614 at 15~MPa. Sampling instead at $c_0=0.60$ gives $-0.129$ (Fig.~4d).

At fixed times the nine control values of $\Delta A$ range from $-0.121$ to $-0.115$ (Supplementary Fig.~\hyperlink{figureS7}{7b}). At matched $\hat c_0=0.60$, equal factors shift both sampling times in the same direction and give $\Delta A$ between $-0.121$ and $-0.113$. Opposite $3\%$ changes give $-0.191$ and $-0.043$. A uniform gain cancels in the half-height condition but shifts the time to reach a fixed fraction of the independently known initial density excess.
\paperfigure{%
  \hypertarget{figureS7}{}%
  \includegraphics[width=180mm]{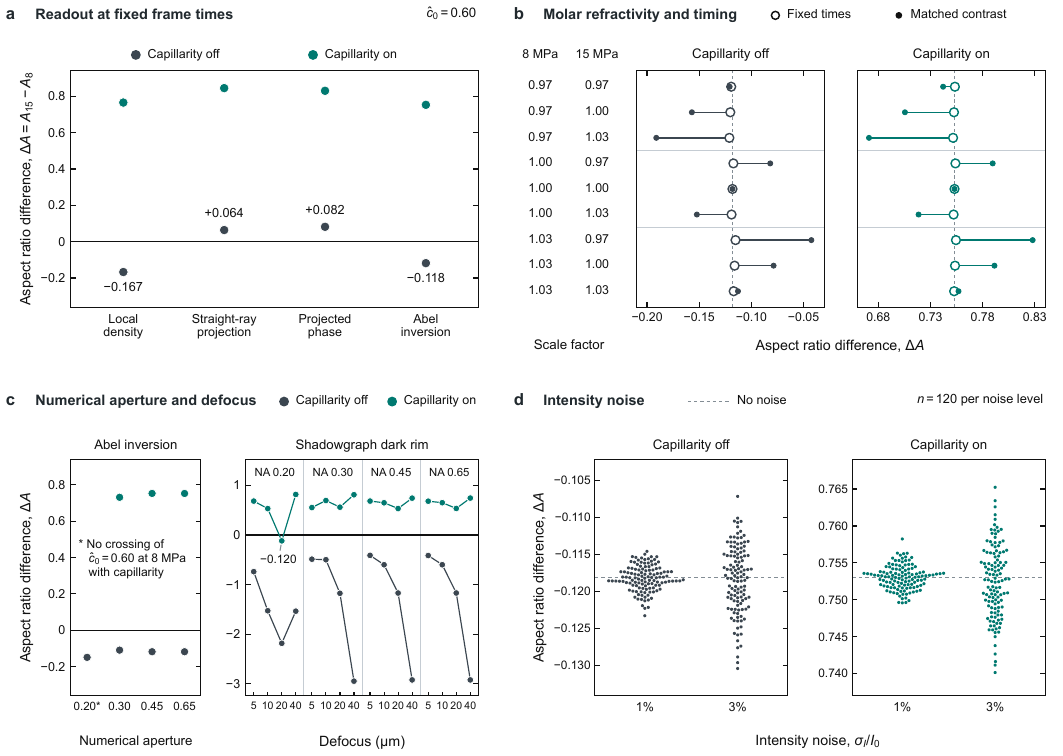}%
}{%
\textbf{Supplementary Fig. 7 \textbar\enspace Sensitivity of the optical shape ordering in simulated \CO{} cores.}
As in Fig.~4, $\Delta A=A_{15}-A_8$. Grey and teal denote calculations without and with capillarity, respectively.
\bpanel{a} Each trajectory uses one frame pair and one set of interpolation weights at $\hat c_0=0.60$ for all four readouts. The two projections use the half-height of the straight-ray optical path excess and of the filtered phase from wave propagation.
\bpanel{b} Factors multiply the forward molar refractivity at each pressure. The inverse calibration is fixed. Linked symbols compare the reference times (open) with times selected anew at $\hat c_0=0.60$ (filled). Vertical dashed lines mark the unperturbed values.
\bpanel{c} Left, each numerical aperture (NA) uses its own reconstruction. The asterisk marks a missing result due to unreliable phase unwrapping. Right, we read the dark rim at the reference reconstruction times. Each NA has its own logarithmic defocus axis. Lines join the four samples. The vertical scales differ.
\bpanel{d} Each noise level gives 120 paired sequences at $\hat c_0=0.60$. We added independent Gaussian noise of standard deviation $\sigma_I$ to each pixel of each phase exposure, with incident intensity $I_0$. Horizontal offsets separate points. Dashed lines show noise-free values.%
}
\clearpage\textsize\pdfbookmark[1]{Note 13. Instantaneous stretching work}{note13}
\section*{Supplementary Note 13. Instantaneous stretching work}

A conducting layer produces entropy even at rest. Its capillary stress can nevertheless exchange energy with the flow without a separate contribution to entropy production. We first establish this statement for the square-gradient model in Methods and then distinguish a virtual stretch from a change between stationary profiles.

\subsection*{Energy stored in a density gradient}
Let $\epsilon_b$ and $s$ denote the specific bulk internal energy and entropy. Take a constant $\kappa>0$ and no gradient contribution to the entropy. Write $\boldsymbol g=\nabla\rho$, $\theta=\nabla\cdot\bu$, $\boldsymbol D=[\nabla\bu+(\nabla\bu)^\top]/2$ and $D_t=\partial_t+\bu\cdot\nabla$. With pressure positive in compression, the internal energy density $e$, gradient pressure $\PP_K$ and interstitial work flux $\boldsymbol J_K$ are
\begin{equation}
 \begin{aligned}
 e&=\rho\epsilon_b+e_K,\qquad e_K=\tfrac12\kappa|\boldsymbol g|^2,\\
 \PP_K&=-(\kappa\rho\nabla^2\rho+e_K)\I+\kappa\boldsymbol g\otimes\boldsymbol g,\qquad
 \boldsymbol J_K=\kappa\rho\theta\boldsymbol g .
 \end{aligned}
 \label{eq:s13fields}
\end{equation}
Mass conservation gives $D_t\rho=-\rho\theta$, so that
$D_t\boldsymbol g=-\rho\nabla\theta-\theta\boldsymbol g-(\nabla\bu)^\top\boldsymbol g$.
Multiplying by $\kappa\boldsymbol g$ and applying the product rule gives
\begin{align*}
 \partial_t e_K+\nabla\cdot(e_K\bu)
 &=-\kappa\rho\boldsymbol g\cdot\nabla\theta-e_K\theta
       -\kappa(\boldsymbol g\otimes\boldsymbol g):\boldsymbol D,\\
 \nabla\cdot\boldsymbol J_K
 &=\kappa\rho\boldsymbol g\cdot\nabla\theta+2e_K\theta+\kappa\rho\theta\nabla^2\rho .
\end{align*}
Adding these two identities gives the local power balance
\begin{equation}
 \partial_t e_K+\nabla\cdot(e_K\bu+\boldsymbol J_K)=-\PP_K:\boldsymbol D .
 \label{eq:s13power}
\end{equation}

\subsection*{Entropy production during heat conduction}
For bulk pressure $p_b$, viscous stress $\boldsymbol\tau$ and heat flux $\boldsymbol q=-\lambda\nabla T$, the internal energy balance in the absence of external heat sources reads
\begin{equation}
 \partial_t e+\nabla\cdot(e\bu+\boldsymbol J_K+\boldsymbol q)
 =-p_b\theta-\PP_K:\boldsymbol D+\boldsymbol\tau:\boldsymbol D .
 \label{eq:s13first}
\end{equation}
Subtracting equation~(\ref{eq:s13power}) and using $T\,\dd s=\dd\epsilon_b+p_b\,\dd(1/\rho)$ yields
$\rho T D_ts=\boldsymbol\tau:\boldsymbol D-\nabla\cdot\boldsymbol q$. Hence
\begin{equation}
 \partial_t(\rho s)+\nabla\cdot(\rho s\bu+\boldsymbol q/T)
 =\frac{\boldsymbol\tau:\boldsymbol D}{T}
   +\frac{\lambda|\nabla T|^2}{T^2} .
 \label{eq:s13entropy}
\end{equation}
For a Newtonian fluid with non-negative shear and bulk viscosities, both terms are non-negative. The gradient stress contributes to stored energy and its transport. It can change dissipation indirectly by altering the velocity and temperature fields.

\subsection*{Reversal of the deformation rate}
As a local check, take a planar profile and an instantaneous, volume-preserving rate of strain $\boldsymbol D=\dot\gamma\,\mathrm{diag}(1/2,1/2,-1)$. For shear viscosity $\mu$, equations~(\ref{eq:s13fields}) and~(\ref{eq:s13power}) give
\[
 -\PP_K:\boldsymbol D=\kappa(\partial_z\rho)^2\dot\gamma,\qquad
 \boldsymbol\tau:\boldsymbol D=3\mu\dot\gamma^2 .
\]
At fixed fields, reversing $\dot\gamma$ reverses the gradient power and leaves viscous dissipation unchanged. Equation~(\ref{eq:s13power}) identifies the energy stored or released. The sign change of the power alone would not establish reversibility.

For a motionless planar layer of area $A$ with cold and hot wall temperatures $T_C<T_H$, the heat flux magnitude $J$ is constant in steady conduction. Integration gives $\dot S_{\rm gen}/A=J(1/T_C-1/T_H)>0$. Entropy leaves through the boundaries at the same net rate. Reversibility here refers only to the capillary contribution in equation~(\ref{eq:s13power}). It does not imply that a physical cycle of the layer and its reservoirs is reversible.

\clearpage\textsize\pdfbookmark[2]{Two area derivatives}{subSupplementaryNote13continuedTwoareaderivatives}
\section*{Supplementary Note 13 continued. Two area derivatives}
\subsection*{An instantaneous virtual stretch}
At a fixed time, let $(x,y,z)\mapsto(e^{\gamma/2}x,e^{\gamma/2}y,e^{-\gamma}z)$ carry each fluid element with its volume and temperature unchanged. The area becomes $Ae^\gamma$ and the thickness becomes $He^{-\gamma}$. For a planar profile the normal derivative of the density gains a factor $e^\gamma$. The bulk energy stays fixed, and the gradient energy becomes $E_K(\gamma)=e^{2\gamma}E_K(0)$. Thus the reversible work done on the fluid per added area is
\begin{equation}
 \Gamma_{\rm inst}=\frac{1}{A}\left.\frac{\dd E_K}{\dd\gamma}\right|_0
 =\frac{2E_K(0)}{A}=\kappa\int_{-H/2}^{H/2}(\partial_z\rho)^2\,\dd z
 =\int_{-H/2}^{H/2}(P_N-P_T)_{\rm rev}\,\dd z .
 \label{eq:s13inst}
\end{equation}
The last equality follows from equation~(\ref{eq:s13fields}). This is a directional derivative at the current state. The deformed profile need not solve the stationary equations. Supplementary Note~\notelink{3} describes the corresponding configurational estimator and the separate kinetic contribution in molecular simulations.

\subsection*{Recomputing a steady layer at each area}
Now fix the mass, volume $V=AH$ and both wall temperatures. Take neutral walls with $\partial_z\rho=0$ and no surface energy. At every area solve the planar boundary-value problem in Methods again, allowing the normal pressure to adjust. Let $\Gamma(H)$ denote equation~(\ref{eq:s13inst}) at that steady profile. The gradient energy along this family is $E_K^{\rm ss}(A)=A\Gamma(V/A)/2$. Consequently
\begin{equation}
 \frac{\dd E_K^{\rm ss}}{\dd A}
 =\frac12\left[\Gamma(H)-H\partial_H\Gamma(H)\right]
 =\Gamma(H)-\frac{\kappa}{2}\mathcal I'(H),\qquad
 \mathcal I(H)=\int_{-1/2}^{1/2}(\partial_\eta\widehat\rho_H)^2\,\dd\eta .
 \label{eq:s13family}
\end{equation}
Here $\eta=z/H$, $\widehat\rho_H(\eta)=\rho^{\rm ss}(H\eta;H)$ and $\Gamma(H)=\kappa\mathcal I(H)/H$. The term $-\kappa\mathcal I'(H)/2$ accounts for changes of the profile in scaled coordinates. A virtual stretch leaves that profile unchanged.

\subsection*{Opposite signs in the weak-drive limit}
On the smooth branch at fixed mean density and mean wall temperature, set $\Delta T=T_H-T_C$, $x=H/\ell_K$ and $\rho_T=(\partial\rho/\partial T)_{p,*}$. The recovery length $\ell_K=[\kappa\rho_*/(\partial p_b/\partial\rho)_{T,*}]^{1/2}$ is evaluated at the common reference state. The leading solution in Methods gives
\begin{equation}
 \partial_z\rho^{\rm ss}=\frac{\rho_T\Delta T}{H}
 \left[1-\frac{\cosh(z/\ell_K)}{\cosh(x/2)}\right]+O(\Delta T^2),\qquad
 \mathcal I(H)=\rho_T^2\Delta T^2\,\Phi(x)+O(\Delta T^4).
 \label{eq:s13profile}
\end{equation}
Reflection symmetry removes the cubic term. Differentiating at fixed wall temperatures on the smooth branch and then taking the weak-drive limit at fixed $H$ gives, for $\rho_T\ne0$,
\begin{equation}
 \lim_{\Delta T\to0}\frac{\dd E_K^{\rm ss}/\dd A}{\Gamma(H)}
 =1-\frac{x\Phi'(x)}{2\Phi(x)},\qquad
 \Phi(x)=1-\frac3x\tanh(x/2)+\frac12\operatorname{sech}^2(x/2).
 \label{eq:s13ratio}
\end{equation}
For $x\gg1$, $\Phi\to1$ and the ratio tends to $1$. For $x\ll1$, $\Phi(x)\sim x^4/120$, so that $\Gamma\propto H^3$ and $E_K^{\rm ss}\propto A^{-2}$ at fixed volume. The ratio therefore tends to $-1$.

Taking the weak-drive limit first, $\Gamma/\Delta T^2$ approaches $p_T^2 H^3/(120\kappa\rho_*^2)$ as $p_\rho\to0^+$ when the other parameters have regular, nonzero limits. This finite-gap prediction assumes the square-gradient model.

At $x=6.43141$ (Fig.~1c) the ratio is $0.596$, whereas at $x=1$ it is $-0.816$. In the latter case and for sufficiently weak non-zero drive, an instantaneous stretch costs work even though the gradient energy decreases along the steady branch. As the layer readjusts, changes in bulk energy and heat exchange with the reservoirs also enter the energy balance. A negative slope of the stored gradient energy along this branch does not imply a negative tension.
\end{document}